# Where Do Configurations Become Sufficient? Estimating Configurational Sufficiency Frontiers With SuF-QCA

Yuki Toyoda
Graduate School of Innovation Management, Hosei University, Tokyo, Japan
yuki.toyoda.ds@hosei.ac.jp · ORCID: 0009-0007-4477-1383

## Abstract

Organizational researchers increasingly apply fuzzy-set qualitative comparative analysis (fsQCA) to large-N data. This method fixes calibration anchors and a consistency cutoff before analysis; with continuous, error-prone conditions, small changes in these settings can alter the solution. Robustness protocols, threshold sweeps, permutation tests, and analyses of sufficiency in degree each address part of this problem; however, none estimates the level at which a combination of conditions becomes sufficient. We define this level as an estimand, the configurational sufficiency frontier, and propose Sufficiency Frontier QCA (SuF-QCA), a data-driven threshold estimation procedure complementing fsQCA. For each product term, SuF-QCA lowers one rank threshold shared by its conditions until the share of exceptions first exceeds a chosen q, selects terms using a permutation test that includes this search, and reports raw-scale thresholds in QCA form. In simulations, it recovered the true structure more often than fsQCA (77% vs. 25%; 43% vs. 10% with measurement error) and reported terms in 2.5% of null datasets at $N = 300$. A reanalysis of Global Entrepreneurship Monitor data from a published fsQCA study separates resampling-stable from unstable terms.

## 1. Introduction

Configurational reasoning, the idea that combinations of conditions jointly produce outcomes, has spread through organizational research, and qualitative comparative analysis (QCA) is its primary analytical tool (Fiss, 2011; Furnari et al., 2021; Misangyi et al., 2017). Ragin (1987) systematized the method and Ragin (2006) introduced consistency and coverage measures (see Schneider & Wagemann, 2010). Since Greckhamer et al. (2008) used 2,841 business units to show that QCA can serve large-N organizational data, applications have moved to survey scales, financial ratios, and institutional indicators measured on continuous scales.

Organizational researchers often investigate not only which combinations of conditions are sufficient for an outcome but also how high those conditions need to be. Above what board independence and ownership concentration levels, for example, does high performance hold in at least nine of ten firms? This study investigates the level at which a combination of conditions becomes sufficient and how that level can be estimated from data when theory supplies no anchors for the conditions.

Fuzzy-set QCA (fsQCA), the standard tool for such data, answers this question only indirectly. Researchers must make two decisions before the analysis begins: the calibration anchors that turn raw values into membership scores and the consistency cutoff (often called the consistency threshold) that assigns the outcome to truth table rows. Greckhamer et al. (2018) recommend grounding anchors in theory; however, in large-N organizational data, many conditions have no anchor that theory or experts can supply. Small shifts in the anchors or the consistency cutoff can then change which rows count as sufficient and therefore which product terms enter the solution (Krogslund et al., 2015; Thiem et al., 2016). The measurement error inherent in survey scales amplifies this instability (Cooper & Glaesser, 2016; Hug, 2013).

Several lines of work have addressed this problem: systematic robustness protocols (Oana & Schneider, 2024), threshold sweeps (ThS-QCA; Toyoda, 2026), machine-learning searches for cut points (Huang, 2025), permutation tests of consistency (Braumoeller, 2015), and boundary analyses of necessity and sufficiency for single conditions (necessary condition analysis [NCA], Dul, 2016; sufficient condition analysis [SCA], Chan, 2026). Each answers part of the problem (Section 2.3).

However, no study estimates the level at which a combination becomes sufficient. Existing approaches vary prespecified settings, optimize coverage, test consistency without accounting for threshold search, or estimate boundaries for individual conditions. What is missing is a method that estimates this boundary for combinations, calibrates the chance created by the search, and remains within the configurational logic of QCA.

This study proposes Sufficiency Frontier QCA (SuF-QCA) to fill this gap. SuF-QCA is a data-driven threshold-estimation procedure designed to complement fsQCA, and its estimand is the configurational sufficiency frontier. Throughout, threshold refers only to this estimated boundary, reported on the raw scale of each condition. It is not a calibration anchor of fsQCA, a cut point that dichotomizes a condition for csQCA, or a consistency cutoff such as .80; SM Table S0.1 contrasts these settings. For each candidate product term, cases are added in order from the highest levels of the conditions in the term (the lowest levels for negated literals). The frontier is the boundary down to which the share of exceptions, cases without the outcome, stays at or below $q$. The boundary is one rank threshold shared by all conditions in the term; therefore, the frontier follows common ranks rather than allowing a separate threshold per condition. Whereas fsQCA first fixes the boundary and then measures consistency, SuF-QCA first fixes the exception tolerance $q$, the tolerated share of exceptions, and then estimates the boundary. Because an exception share of at most $q$ equals a crisp consistency of at least $1 - q$, $q = 0.20$ corresponds to the .80 consistency benchmark of Greckhamer et al. (2018) applied to a crisp sufficiency region. Selected terms pass a permutation test that includes the threshold search and are reported using raw-scale thresholds, for example “opportunity perception of at least 39.5% and entrepreneurial intention of at least 18.8%.” A diagnostic step before the estimation checks correlated conditions and limited diversity.

SuF-QCA does not replace fsQCA. When theory or substantive knowledge supplies anchors, fsQCA following Greckhamer et al. (2018) remains appropriate. SuF-QCA is a tool for analyzing continuous data without theoretical anchors; when anchors exist, it can serve as a robustness check of how extensively the conclusions depend on the placement of boundaries.

This study makes three main contributions to the literature. First, it defines the configurational sufficiency frontier as an estimand and presents SuF-QCA as a procedure for estimating and testing it. Second, it provides evidence from logic, implementation, and simulation that SuF-QCA is reliable, valid, and useful. Under specified conditions, SuF-QCA agrees with crisp-set QCA (csQCA) for binary data and with the SCA (CE-FDH) boundary for a single condition when $q = 0$. The implementation agrees with existing R packages. In simulations using a wide range of data conditions, SuF-QCA recovered the true product terms more often than fsQCA (76.7% vs. 24.9% in the core design) and reported terms in 2.5% of datasets with $N = 300$ in which conditions and outcome were unrelated. We also report where SuF-QCA does not outperform fsQCA. Third, using country-level data from the Global Entrepreneurship Monitor (GEM), we walk through the procedure from diagnosis to reporting and show what adding SuF-QCA to the standard fsQCA workflow contributes; a second example applies it to daily data on garment-factory teams.

In the terms of Köhler et al. (2026), this study proposes a new method. Its scope is any organizational study that uses QCA with continuous conditions and asks from which level an outcome holds with few exceptions; the GEM data only illustrate the method.

# 2. Challenges and Prior Approaches

## 2.1 Foundation: QCA in Large-N Organizational Research

Greckhamer et al. (2008) set boundaries using cues from data distribution alongside theory and supplemented sufficiency judgments with significance tests and split-sample checks. Greckhamer et al. (2018) consolidated best practices: calibration grounded in theory and substantive knowledge, a consistency benchmark of .80 or higher, guidance on PRI and frequency cutoffs, and robustness checks (see also Schneider & Wagemann, 2010). SuF-QCA builds on this foundation: it systematizes, term-by-term, the use of boundary information from the data and the test against chance, and it inherits the consistency benchmark through q.

## 2.2 Six Challenges with Continuous Data

Researchers applying QCA to large-N data with continuous conditions face six challenges during the analysis stages (C1 to C6). No challenge reflects an error in a particular study; they all emerge from fixing anchors and cutoffs in advance. Supplementary Material (SM) S10 provides numerical details and typical research settings; the numbers reported below come from Sections 4 and 5.

### *C1: Where to Place the Boundary*

Without a theoretical benchmark, researchers use sample quantiles, which places the crossover near the sample center. If the true boundary lies elsewhere, cases are systematically misassigned to truth table rows: fsQCA with percentile anchors recovered the true product terms in approximately half of the simulated datasets when the true boundary was at the mean of the distribution, but in none when it lay half a standard deviation above it.

### *C2: Where to Place the Consistency Cutoff*

With continuous data, the consistency (Ragin, 2006) of many rows clusters near the cutoff; therefore, small differences in the cutoff or the sample change which rows pass. In a reanalysis of the GEM country-level data of Beynon et al. (2020), the solution for high entrepreneurial activity depended on two rows that only narrowly cleared the cutoff, and the published set of rows passed in only 10% of country-level bootstrap resamples (Section 5.1).

### *C3: Measurement Error*

When an error shifts cases across an anchor, both row assignment and consistency change (Cooper & Glaesser, 2016; Hug, 2013). An error equivalent to a reliability of 0.80 lowered the exact recovery rate of fsQCA from 24.9% to 9.8%.

### ***C4: Leakage of Degree Information***

Cases outside a row enter its fsQCA consistency through partial memberships (Braumoeller, 2017; Haesebrouck, 2015; Rohlfing, 2020; Rutten, 2026; Veri, 2019). In the simulated five-condition truth tables, cases belonging to a row contributed less than one-fifth of the denominator of its consistency; therefore, even true rows sometimes fell short of .80. In the GEM data, a single condition appeared only split across three longer terms (Section 5.3).

### ***C5: Chance Solutions***

The more cut points, boundaries, and terms are searched, the more likely some terms appear sufficient even in unrelated data (Arel-Bundock, 2022; Braumoeller, 2015; Lucas & Szatrowski, 2014; Marx & Dușa, 2011). When the outcome is common, consistency can be high even for unrelated conditions (Glaesser, 2026). We call the share of datasets with no relation between conditions and outcome in which a method reports any term the global-null false-positive rate (false-positive rate for short); it estimates the family-wise error rate under the complete null and differs from the false discovery rate of multiple testing. In small samples, it was high for both fsQCA and csQCA. A simple data-driven baseline that chose, for each condition, the cut point minimizing truth table contradictions before running csQCA (CM-csQCA, constructed for this comparison) reported terms in most null datasets, even at $N = 300$ (Section 4). Therefore, data-driven boundaries require a calibration of chance that includes the search.

### ***C6: Correlated Conditions and Limited Diversity***

Strong correlation between the conditions skews the observed configurations. This makes limited diversity (Glaesser, 2023; Thiem, 2022) more likely, as well as model ambiguity, in which product terms with similar explanatory power compete (Baumgartner & Thiem, 2017). Exact recovery falls for every method as the correlation increases (Section 4.3). This challenge is common to all QCA, and a realistic response is to check it before the analysis and disclose substitutable terms.

## 2.3 Prior Approaches

Five lines of work have addressed these challenges (SM S10 provides the details). The first two describe how results depend on settings. *Robustness checks* examine the stability of conclusions when calibration anchors and consistency cutoffs vary (Cooper & Glaesser, 2016; Gibson & Vann, 2025; Parkkinen & Baumgartner, 2023; Skaaning, 2011). Oana and Schneider (2024) turned this into a systematic protocol that reports a robust core (implemented in Oana & Schneider, 2018). *Threshold sweeps* (Toyoda, 2026) describe the mapping from threshold settings to solutions across the entire threshold space; they are not meant to select a particular threshold.

The next two take boundaries or chance levels from the data. *Data-driven cut points* are chosen in mlQCA (Huang, 2025) with gradient boosting to increase solution coverage. *Statistical tests* assess the chance level of consistency by permutation (Braumoeller, 2015; Rohlfing, 2018).

The fifth method directly estimates the boundaries. *Sufficiency and necessity in degree*, as analyzed by NCA (Dul, 2016) and SCA (Chan, 2026), estimate the level at which a condition becomes necessary or sufficient from the boundary of a scatter plot. Both treat one condition at a time. The link to configurations is listed as an open question by Chan (2026, Chapter 18). Measuring sufficiency by a floor is therefore not new in itself. Outside QCA, bump hunting (PRIM; Friedman & Fisher, 1999) also searches data for multivariate regions with high average outcomes. SuF-QCA differs in its estimand, a sufficiency frontier defined by a tolerated share of exceptions, and in reporting it in QCA form.

Two other methods are close alternatives for QCA users: fuzzy-set coincidence analysis (fsCNA; Baumgartner & Ambühl, 2020) and Bayesian rule sets (BRS; Chiu & Xu, 2023) (Table 1; on QCA and CNA, see Dușa, 2026). fsCNA improves the search for a causal structure after calibration and BRS improves the selection of predictive rules outside the QCA framework. By contrast, SuF-QCA adds estimation and testing to the stage of placing boundaries within QCA. As fsCNA presupposes a calibrated input, we did not include it in the simulations; we compared BRS in the core design (Section 4).

**Table 1**

*SuF-QCA and the Two Closest Alternatives*

| Aspect | fsCNA (Baumgartner & Ambühl, 2020) | BRS (Chiu & Xu, 2023) | SuF-QCA (this article) |
|---|---|---|---|
| Aim | Search for causal structure (INUS conditions) | Select a rule set that predicts the outcome | Estimate the configurational sufficiency frontier |
| Continuous conditions and boundaries | Requires calibrated scores; boundaries set by the researcher | Binarized into intervals in advance | Converted to ranks; boundary estimated per term and reported on the raw scale |
| Conjunction and equifinality | Yes | Yes (disjunction of rules) | Yes |
| Exceptions | Consistency and coverage cutoffs | Prior and likelihood | Exception tolerance $q$ (consistency cutoff $1 - q$) |
| Chance findings | Cutoffs and search settings | Regularization by the prior | Permutation test that includes the threshold search |
| Logical remainders and Boolean minimization | Own search procedure | Not used | Used in an auxiliary step |

## 2.4 What Remains

Prior approaches reveal dependence on boundaries (C1, C2), curb chance results (C5), and show that boundaries and cut points can be obtained from data. Still missing is a method that estimates the boundary at which a combination becomes sufficient, calibrates the chance created by that search, and reports the result within QCA’s configurational logic of conjunction, equifinality, and Boolean minimization. Section 3 presents SuF-QCA as such a method.

# 3. Sufficiency Frontier QCA

Notation is presented in Box 1, and formal definitions, the algorithm, and proofs are in SM S1 and S2.

## 3.1 Logic

fsQCA and SuF-QCA differ in what is fixed first and what is learned from the data. In fsQCA, the researcher fixes the boundaries using anchors, measures the consistency of each configuration, and compares it with a consistency cutoff. SuF-QCA reverses this order: the researcher first fixes the exception tolerance $q$, and the boundary is estimated from the data.

Figure 1 illustrates this for a product term $A \cdot B$. In a scatter plot of A against B, the sufficiency region of $A \cdot B$ is the upper-right area in which both A and B exceed some level. SuF-QCA lowers the lower edge of this area stepwise from the upper-right corner and stops immediately before the share of exceptions among the cases inside first exceeds $q$. The stopping point is the threshold $t^*$ of $A \cdot B$, and the area above it is its sufficiency region. Even if the share falls back below $q$ when the edge is lowered further, the region is not extended. Thus, the region contains only the range in which sufficiency holds without interruption from the top (SM S2.1, S2.7). As the boundary is one rank threshold shared by A and B, the threshold of $t^* = 0.56$ in this simulated illustration means that a case must be roughly in the sample’s top 44% in both conditions. On the raw scales, the same rank corresponds to different values for A and B, which SuF-QCA reports (in the GEM data of Section 5, for example, “opportunity perception of at least 39.5% and intention of at least 18.8%”). SuF-QCA does not search separate thresholds per condition (see Section 3.3). The population estimand is defined in the same way, with the exception rate $P(Y < y_c \mid \text{term score} \geq t)$, and $t^*$ is its sample estimate (SM S2.1).

Here, $q$ plays the role of the consistency benchmark. An exception share of at most $q$ within the region is the same as a consistency of at least $1 - q$ when membership in the region and the outcome are treated as binary (property P3, SM S2). Fuzzy-set consistency is computed differently; therefore, the correspondence is approximate.

## 3.2 Steps

SuF-QCA has six steps (SM S1), each addressing a challenge in Section 2.

### *Step 0: Diagnose Before Estimation (C6)*

Check correlations between conditions, limited diversity, and presence of substitutable terms with similar explanatory power (Section 3.3).

**Figure 1**

*The Configurational Sufficiency Frontier*

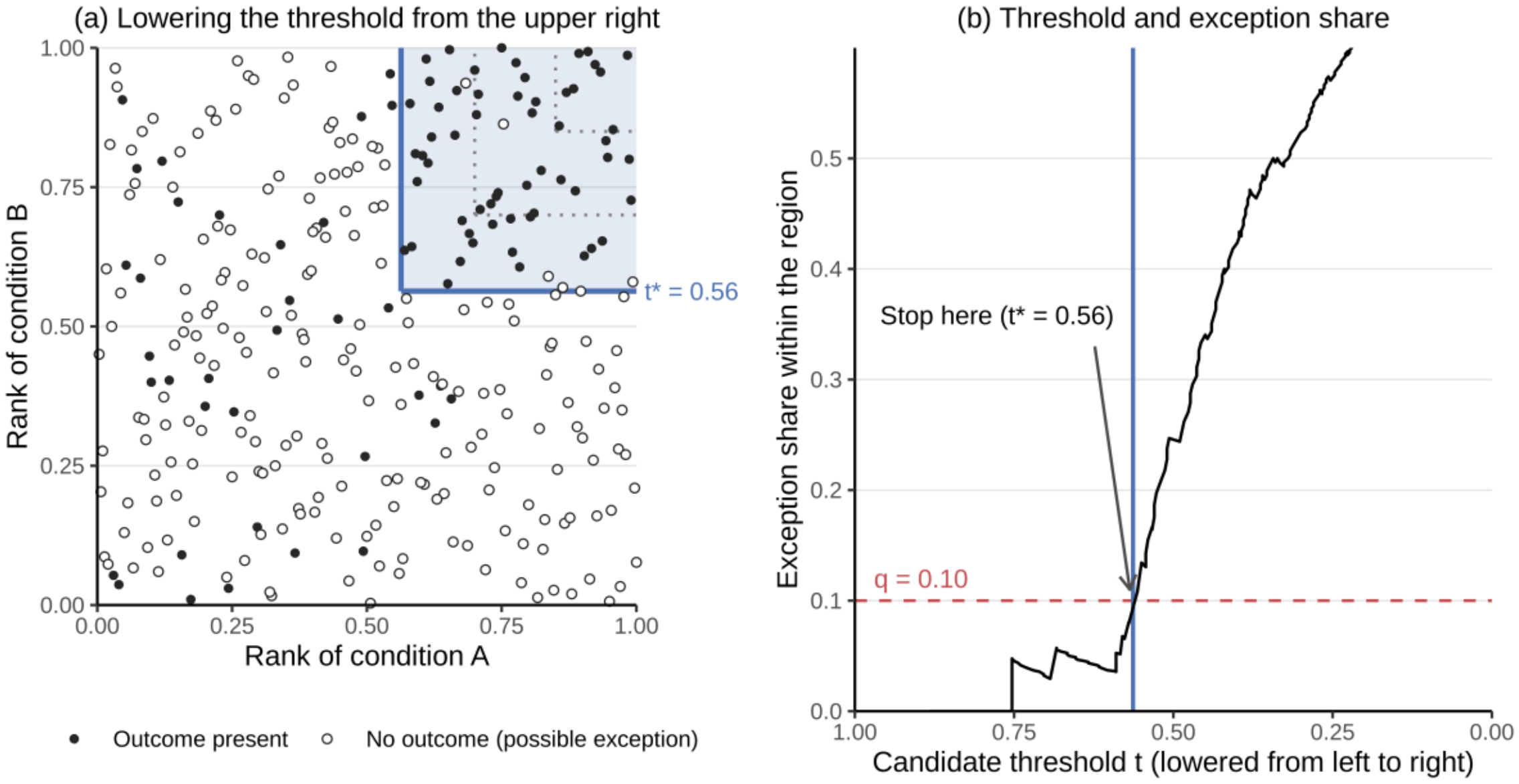

*Note.* Simulated illustration ($N = 300$, $q = 0.10$). (a) Filled circles represent cases with outcomes, and open circles represent cases without outcomes. Dotted lines are intermediate candidate boundaries, the solid line is the estimated threshold $t^* = 0.56$ (the same value as in panel b), and the shaded area is the sufficiency region of A·B. (b) Share of exceptions within the region as the boundary is lowered (from left to right in the panel); $t^*$ is the last position before the share first exceeds $q$ (here $t^* = 0.56$, $k^* = 64$ cases in the region, with 6 exceptions).

### *Step 1: Convert to Ranks (C1)*

Convert each condition to its within-sample rank, scaled between 0 and 1; negated literals use reversed ranks. No calibration anchors are set. As only ranks are used, strictly increasing transformations of a condition (such as taking logarithms) do not change the result (property P4). A case shows the outcome when its value is at or above the level $y_c$ set by the researcher; $y_c$ should be a theoretically meaningful level that defaults to the median. Ranks are a computational device, not a calibration: unlike percentile anchors, which place the crossover at the sample center before the analysis, ranks allow the position of the boundary to be estimated. The result is a threshold on the raw scale; it depends on the composition of the sample, and the researcher should check it against theory and case knowledge.

### *Step 2: Estimate Thresholds (C1, C2, and C4)*

For every candidate product term of up to three literals, we estimate the threshold $t^*$ and sufficiency region, as in Section 3.1. The score of a term is the minimum rank of its literals. The region is the set of cases whose score is at least $t^*$, and $k^*$ denotes its size. To keep the exception share stable, judgment begins only when the region reaches a minimum size (by default, the larger of 5 and 2% of N). As each term is judged only by the cases inside its region, partial memberships of cases outside the region cannot enter the judgment; therefore, the leakage of C4 does not arise.

### *Step 3: Select and Test (C5)*

Many candidate terms may appear sufficient only by chance; therefore, Step 3 retains a term only if a region of its size would be unlikely in unrelated data. It has three parts (SM S1.2).

**Test**. The outcome is permuted across cases, the threshold search in Step 2 is repeated for all candidates, and the maximum $k^*$ value is recorded. Terms whose corrected permutation p value, (1 + number of null maxima at least as large as $k^*$)/(B + 1), is at most .05 are retained (max-T permutation test; Dudoit et al., 2003; Meinshausen et al., 2011). As the null distribution includes the search over thresholds and terms, the chance created by that search is taken into account. In panels, whole outcome series are swapped between units with equal numbers of observations, or outcomes are permuted within strata such as years or teams; the choice depends on which observations are considered exchangeable (SM S1.2).

**Removal of Redundant Terms.** A retained term is dropped if a shorter subterm is retained and covers nearly the same positive cases (95% overlap).

**Sequential Cover.** Terms are added in order of the positive cases they newly cover, preferring the term with the fewest literals among those within 80% of the best (parsimony). A term is added only if its new coverage passes the same permutation test among cases that have not yet been covered.

**Limits of the Test.** For unrelated conditions and outcomes and exchangeable cases under the permutation scheme, the test maintains the probability of reporting any term (the family-wise error rate under the complete null) near the nominal level (SM S2.6). The test does not guarantee that the population exception rate is at most q, causal sufficiency, or protection against selecting wrong terms when some conditions are related to the outcome, and the tests within the sequential cover have no separate guarantee.

### *Step 4: Truth Table and Boolean Minimization (Auxiliary)*

The thresholds of the selected terms are transformed into one cut point per condition, the conditions are binarized, and a truth table is minimized with logical remainders. This presents the result in the standard QCA solution format and allows for counterfactual reasoning. As the terms in Steps 2 and 3 recovered the true structure better (Section 4), we treat them as the main result.

### *Step 5: Check Robustness (C3)*

The analysis is repeated using bootstrap resamples (Efron, 1979; by unit for panels) and data with added measurement error. The report gives the share of resamples in which each term is selected and, for those resamples, the distribution of its raw-scale threshold (median and interquartile range). Both describe the stability of the selection and thresholds; they are not substitutes for the test or confidence intervals.

For each selected term, the report presents the raw-scale threshold, $k^*$, exception rate (one minus consistency), coverage, permutation $p$ value, and bootstrap selection rate. The constraint $q$ applies to each selected term. Because terms can share positive cases while their exceptions differ, the exception rate of the union of selected terms can exceed $q$; when the whole solution is interpreted, its exception rate should be computed separately.

**Box 1. Notation**

| Symbol or term | Meaning |
| --- | --- |
| Product term $T$ | Conjunction of literals (conditions or their negations) |
| Term score | Minimum of the 0-1 ranks of the literals (reversed ranks for negations) |
| $y_c$ | Level at or above which a case shows the outcome (default: median) |
| $q$ | Exception tolerance: tolerated share of exceptions in the region; corresponds to a consistency cutoff of $1 - q$ (default 0.10) |
| Threshold $t^*$ | Lowest score down to which the exception share stays at or below $q$ when cases are added from the top (the search stops at the first violation); reported on the raw scale |
| Sufficiency region, $k^*$ | Cases with a term score of at least $t^*$, and their number |
| Exception rate, coverage | Share of region cases without the outcome; share of outcome cases in the region |
| Configurational sufficiency frontier | The set of population thresholds for the candidate terms; the estimand of SuF-QCA, estimated by the sample thresholds $t^*$ |

## 3.3 Pre-Analysis Diagnostic and Analytic Choices

### *Role of Step 0*

Correlated conditions and limited diversity are problems of QCA in general, not specific to SuF-QCA (C6). In fsQCA, they appear only after analysis as empty rows or multiple minimal solutions; SuF-QCA computes all candidates simultaneously and can show beforehand that similar terms compete.

The diagnostic issues three warnings: strongly correlated pairs of conditions, median-split truth tables with many sparsely populated rows, and terms with strongly overlapping regions and similar $k^*$ or a best term that changes across bootstrap resamples (cutoffs in SM S1). The correlation and substitution warnings flag hard settings in the simulations without predicting failure by themselves (Section 4, SM S6); therefore, Step 0 is a descriptive tool and not a test.

### *Analytic Choices*

The most important parameter is the exception tolerance $q$. The default is 0.10 (consistency .90); researchers should choose a value between 0.05 and 0.20 before the analysis according to the strictness their theory requires and report results for other values as sensitivity analyses. Trying several values of $q$ or $y_c$ and keeping the most convenient result voids the guarantee of the test.

### *Design Assumption*

Within a product term, SuF-QCA uses one common rank threshold for all conditions. This assumption simplifies computation and facilitates multiplicity correction; however, it is a disadvantage when the true boundaries of the conditions in a term lie at different ranks, for example when a plain and a negated condition share an off-center boundary (Section 6.1; SM S5.13).

# 4. Reliability, Validity, and Usefulness

We ask whether SuF-QCA computes correctly and agrees with existing methods (reliability, 4.1), whether it recovers true structures without reporting nonexistent ones (validity, 4.2), and what it adds (usefulness, 4.3). Details are provided in SM S2–S6.

## 4.1 Reliability

### *Relation to Existing Methods*

SuF-QCA includes existing methods as special cases. With binary conditions and outcomes, cases that satisfy all literals of a term form the tied block with the highest score. As long as this block reaches the minimum number of cases, SuF-QCA judges the term as sufficient exactly when its csQCA consistency is at least $1 - q$ (properties P1 and P3). Under the default procedure, if at least one term is selected, the Step 4 solution also equals that of csQCA with a consistency cutoff of $1 - 2q$ (.80 by default). For one condition and $q = 0$, the sufficiency region equals the set of observed cases delimited by the SCA boundary, provided that the exception-free upper set has at least the minimum number of cases (P2). Strictly increasing transformations of conditions leave estimation and selection unchanged (P4); by contrast, under exponential, cubic, and normal-distribution transformations, the fsQCA solution changed in 8% of cases. SM S2 gives exact conditions and proofs. Numerically, term judgments and Step 4 solutions agreed with csQCA in 100% of 200 binary datasets, and sufficiency regions agreed with SCA in 100% of 300 datasets with continuous values and of 300 with tied values.

### *The Test*

The Step 3 test guarantee concerns the case in which all null hypotheses are true (Section 3.2; SM S2.6). In unrelated data with normal conditions, no measurement error, and a central true boundary (100 replications), the share of datasets in which any term was reported was 1%, 1%, and 0% at $N = 100$, 300, and 1,000, respectively, with the test, and 61%, 49%, and 0%, respectively, without it. The corresponding no-test rate in Table 2 (26.1% at $N = 300$) is lower because it averages over distributions, measurement error, and boundary positions; it was 51% in the same setting and lower with an off-center boundary or skewed conditions.

### *Agreement with Existing Packages*

Given the same truth table, Boolean minimization by our implementation matched one of the solutions of the QCA package (version 3.26; Thiem & Dușa, 2013) in 100% of cases. For single conditions, effect sizes matched SCAtools (Chan, 2026) up to numerical error (SM S2.4, S3).

## 4.2 Validity

The simulations answer three questions: whether SuF-QCA recovers the true structure, whether it avoids reporting terms in unrelated data, and whether the estimated thresholds lie where they should be.

### *Simulation Design*

Data with five conditions (A to E) were generated under two true structures, $S1 = A \cdot B + C \cdot {\sim}D$ and $S2 = A \cdot {\sim}B \cdot C + D$; E belongs to neither. The latent membership of each condition changes sharply around its true boundary (logistic, slope 4), and the outcome is formed from these memberships with small noise; measurement error was added to the observed conditions (an error SD of 0.5 corresponds to a reliability of approximately 0.80). Null data were generated by permuting the outcomes. The core design crossed four distributions (normal, uniform, bimodal, and skewed), two sample sizes (300 and 1,000), two measurement error levels, and two positions of the true boundary $\tau$ (0, the mean, called central; and 0.5, half an SD above it, called off-center). Further blocks varied sample size, measurement error, correlation, data-generating process, number and scale of conditions, limited diversity, panel structure, q, and reproducibility (200 replications per cell; SM S4). The design followed that of Baumgartner and Thiem (2020), Rohlfing (2016), and Morris et al. (2019).

The comparison methods were fsQCA (percentile anchors 5/50/95, consistency .80, PRI .50, and parsimonious solution; settings in SM S4), a reference fsQCA with the crossover placed at the true boundary, csQCA with median splits, CM-csQCA, and SCA by condition. BRS (Chiu & Xu, 2023) was compared in the core design (SM S5). mlQCA (Huang, 2025) and PRIM (Friedman & Fisher, 1999) were not included because they target different quantities (Section 2.3). The outcome measures were the exact recovery rate (the reported set of terms equals the true structure), correctness (the solution is nonempty and all reported terms are subterms of true terms; Baumgartner & Thiem, 2020), and false-positive rate in null data.

### *Fairness*

A core design in which the outcome changes sharply around the true boundary may favor SuF-QCA. Therefore, we added data-generating processes in which the outcome changes gradually, consistent with the fuzzy-set view, separately reported the settings with a central boundary, which coincides with the fsQCA crossover in the three symmetric distributions, and included the reference fsQCA. The fsQCA cutoffs, but not the percentile anchors, follow Greckhamer et al. (2018), who recommend anchors grounded in theory. In the core design, all conditions share the same true boundary $\tau$ on the latent scale. Because SuF-QCA orders negated conditions in reverse, plain and negated literals within a term share a common boundary rank only when $\tau$ is at the median. This holds for $\tau = 0$ except in the skewed distribution, where the mean lies at the 69th percentile; with $\tau = 0.5$, the plain and negated literals in C·~D and A·~B·C lie at different ranks (about the 69th and 31st percentiles for normal conditions). Part of the core design therefore already departs from the common rank assumption. Where true boundaries differed across conditions, SuF-QCA still recovered the exact structure in 56% of the datasets (fsQCA 3%, CM-csQCA 37%; extension block, SM S5); Section 6.1 reports a structure that was rarely recovered when these ranks differed.

### *Recovery and False Positives*

In the core design (Table 2; Monte Carlo SE 0.5 to 0.6 points), SuF-QCA recovered the exact structure about three times as often as fsQCA without measurement error and four times as often with error, at similarly low false-positive rates. Without the Step 3 test, the false-positive rate of SuF-QCA increased to 26.1%, and that of CM-csQCA, which selects cut points without a test, reached 77.7%. Data-driven thresholds therefore require a test that includes the search. However, the test alone did not explain this difference. Adding the same type of search-inclusive permutation test lowered false-positive rates to 4.6% for CM-csQCA and 0.4% for fsQCA but left their exact recovery (61.4% and 25.1% without error) and correctness unchanged (SM S5.11 and S5.12). Figure 2 illustrates how recovery and false-positive rates differ across methods and testing settings. The test mainly reduces chance findings, whereas higher recovery comes with moving from fsQCA to SuF-QCA, a change that is not limited to threshold estimation. Without error, exact recovery was 91.7% for SuF-QCA and 49.7% for fsQCA with central true boundaries and 61.7% and 0.0% with off-center boundaries (SM Table S5.1c). With $q = 0.20$, the nominal counterpart of the fsQCA benchmark of .80, SuF-QCA still outperformed fsQCA (66.2% vs. 24.9% without error) but had a false-positive rate of 1.6% at $N = 1,000$ (SM S5.13); $q = 0.10$ remains the default.

**Table 2**

*Results by Method in the Core Design*

| Method | Exact recovery (no error) | Exact recovery (error) | Correctness | False-positive rate ($N = 300$) | False-positive rate ($N = 1,000$) |
| --- | --- | --- | --- | --- | --- |
| SuF-QCA ($q = 0.10$) | .767 | .426 | .869 | .025 | .002 |
| SuF-QCA ($q = 0.05$) | .769 | .379 | .848 | .023 | .001 |
| SuF-QCA ($q = 0.20$) | .662 | .506 | .892 | .026 | .016 |
| SuF-QCA ($q = 0.10$, no test) | .747 | .449 | .812 | .261 | .002 |
| SuF-QCA ($q = 0.10$, Step 4) | .501 | .315 | .712 | .025 | .002 |
| fsQCA | .249 | .098 | .241 | .044 | .001 |
| fsQCA (crossover at true boundary; reference) | .356 | .098 | .291 | .046 | .001 |
| csQCA | .271 | .008 | .152 | .273 | .001 |
| CM-csQCA | .611 | .034 | .348 | .777 | .118 |
| SCA (by condition) | .000 | .000 | .628 | .141 | .104 |

*Note.* Averages over 4 distributions × 2 sample sizes × 2 threshold positions × structures S1 and S2; 200 replications per cell. “Error” denotes a measurement-error SD of 0.5 (reliability about 0.80). Correctness averages over both error levels. SCA treats one condition at a time and therefore never recovers an exact combinational structure. The $q = 0.20$ row is a sensitivity analysis on the same datasets (SM S5.13).

**Figure 2**

*Exact Recovery and Global-Null False-Positive Rate With and Without the Permutation Test*

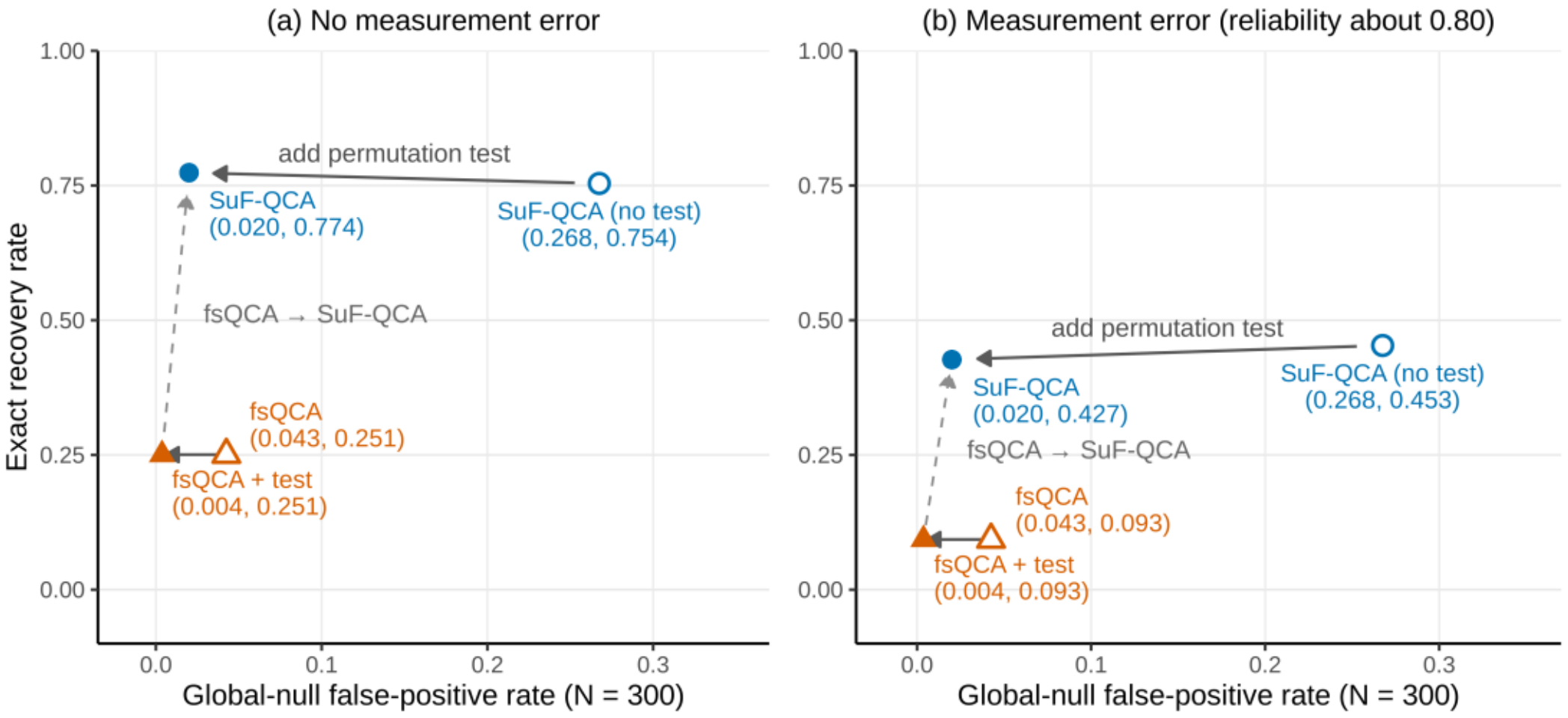

*Note.* Core design: 50 replications (SM Table S5.12). Open markers: without a test; filled markers: with a search-inclusive permutation test. Solid arrows add the test; dashed arrows move from fsQCA to SuF-QCA. The two methods differ by more than threshold estimation and are tested using different statistics; therefore, a vertical comparison does not isolate the effect of threshold estimation. The datasets are those of replications 1 to 50 of the core design, but the permutations were drawn from a separate random stream; hence, values with the test differ slightly from those in Section 4.2.

### *Accuracy of Frontier Estimation*

Exact recovery concerns terms and not where their thresholds lie. Therefore, we compared estimated thresholds with population thresholds computed using the same definition on samples of 200,000 cases (core design, 50 replications; SM S5.10). A threshold was found for 74% to 96% of true terms, depending on N and measurement error. For true terms, raw-scale thresholds deviated by 0.04 to 0.08 SD without measurement error and 0.11 to 0.18 SD with error, and the Jaccard similarity between estimated and population regions was 0.89 to 0.93 and 0.77 to 0.84, respectively. In new samples, the exception rate inside estimated regions averaged approximately 0.10, but exceeded 0.12 in 20% to 32% of the datasets. As the search stops before the in-sample share first exceeds q, the in-sample exception rate is selected to be at most q and is optimistic; this is not a guarantee for new cases (see also the GEM holdout in Section 5.4). Therefore, the thresholds should be reported along with their uncertainty.

### *Sensitivity to Data Characteristics*

**Settings Favorable to fsQCA.** With a central true boundary and normal conditions, across sample sizes from 100 to 2,000, the gap was largest at the few hundred cases common in organizational research (99% vs. 66% at $N = 300$; SM S5).

**Strengths and Weaknesses by Data Type.** Without error, exact recovery was 98%, 91%, 82%, and 35% for the bimodal, uniform, normal, and skewed distributions, respectively. In the extension blocks, it ranged from 18% (eight conditions) to 56% (true boundaries differing across conditions), compared with 0% to 3% for fsQCA, with false-positive rates of 0% to 5% (SM S5).

**q and the Unit of Inference.** With the test, false-positive rates remained between 1.3% and 2.5% for q from 0.025 to 0.20 (SM S5): the choice of q changes the strictness of recovery but not the control of chance findings. In panels (60 units × 10 periods) with an intraclass correlation of 0.8, the false-positive rate was 36.5% with ordinary permutation and 5.0% with unit-level permutation at the cost of lower recovery without intraclass correlation (71% vs. 43%).

### *Prediction versus Structure Recovery*

For the same 50 replications, BRS reached a balanced accuracy similar to SuF-QCA (.827 vs. .821); however, its exact recovery was 54.7% without error (SuF-QCA 77.4%) and 8.5% with error (42.8%), and it reported at least one rule in every null dataset (SuF-QCA 1.6% at $N = 300$). This difference reflects different aims (Shmueli, 2010): BRS selects rules that predict well without testing for chance rules, whereas SuF-QCA aims to identify sufficient combinations correctly.

## 4.3 Usefulness

### *Conclusions Survive Resampling*

In 20 bootstrap resamples of each dataset, the terms selected in the original data were selected again at a rate of 0.84 for SuF-QCA (0.81 with error), 0.37 for CM-csQCA (0.12), 0.34 for csQCA, and 0.26 for fsQCA (0.22).

### *Few False Solutions in Small Samples*

At $N = 100$, the false-positive rate was 1.8% for SuF-QCA, 58% for fsQCA, and 95% for csQCA (C5) because the permutation critical value adapts to sample size.

### *Warnings Before the Analysis*

Figure 3 shows that SuF-QCA helps the most when the outcome changes sharply around a boundary, whereas with a gradual change, fsQCA maintains its own strengths. Correlated conditions make recovery difficult for all methods. With sharp or moderate boundaries (slopes 4 and 2), SuF-QCA had the highest exact recovery, up to a correlation of 0.55, but at 0.70 and under the graded process (slope 1), it performed similarly to the other methods (Section 6). The false-positive rate was 1%–3% in all settings. The correlation warning in Step 0 flags these hard settings in advance (exact recovery of 30% without and 2% with a warning), although it adds no information beyond the correlation itself. The substitution warning flags the form of failure; in hard settings, terms outside the true structure were reported in 15% of the datasets without and 53% with the warning (SM S6).

**Figure 3**

*Exact Recovery (Top) and False-Positive Rate (Bottom) by Correlation Between Conditions and Data-Generating Process*

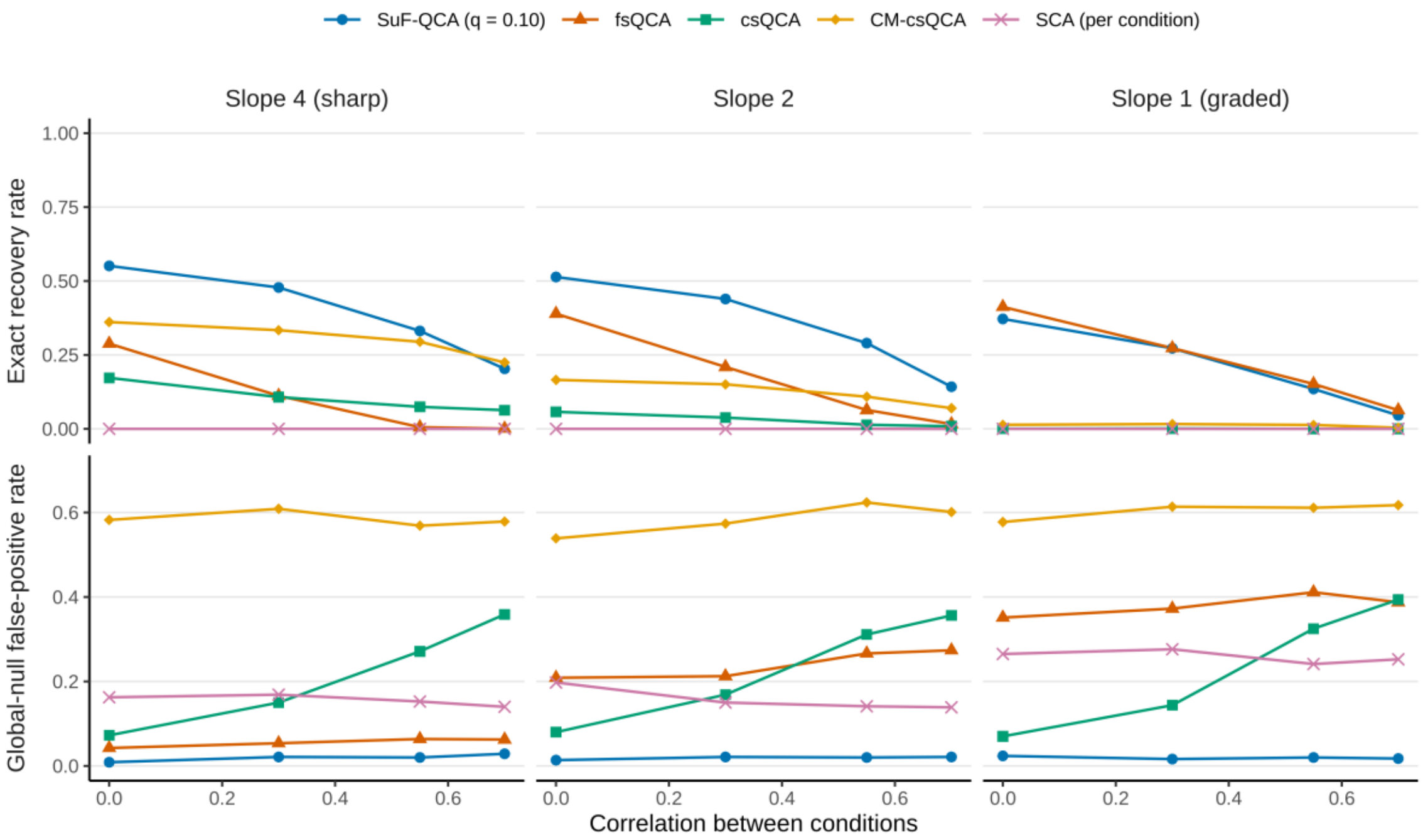

*Note.* $N = 500$; normal distribution; averages over measurement error and position of the true boundary; 200 replications per cell. The slope describes how sharply the outcome changes around the true boundary, and slope 1 is a graded process.

### ***Steps 2 and 3 Give the Main Result***

In almost every block, the solution after Step 4 recovered the true structure less well than the terms of Steps 2 and 3 (core design: 50.1% vs. 76.7%; reproducibility under resampling 0.63 vs. 0.84); in the few exceptions Step 4 was higher by at most 1.3 points (SM Table S5.5). Collapsing term-specific thresholds into one cut point per condition presumably loses information.

# 5. Using SuF-QCA: From Step 0 to Reporting With GEM Data

Starting from a published fsQCA study, we follow the steps in order. The country-level GEM indicators analyzed by Beynon et al. (2020) (Global Entrepreneurship Monitor, n.d.) are continuous without obvious anchors, form a panel, and contain correlated conditions. The example makes no substantive claim about entrepreneurship.

## 5.1 Data and the fsQCA Starting Point

Following Beynon et al. (2020), we built a panel of 108 countries and 639 country-years from 2007 to 2017 (Beynon et al. report 638) using GEM Adult Population Survey indicators. The conditions are the shares of adults perceiving opportunities (O), perceiving capabilities (C), reporting fear of failure (F), and intending to start a business (I). The outcome is the rate of total early-stage entrepreneurial activity (TEA). Data from 2018 to 2022 were held out to check the results.

We first reproduced the fsQCA analysis, which is the researcher’s starting point: direct calibration with anchors at the 5th, 50th, and 95th percentiles, a frequency cutoff of 10, and a consistency cutoff of 0.912. For low TEA, the four published terms (~O·~I, ~C·~I, ~O·~C, F·~I) were reproduced from the same set of rows. For high TEA, the published terms had nearly the same consistency and coverage; however, the solution derived from the truth table added C·I. As noted in Section 2 (C2), this depends on two rows with consistencies of 0.920 and 0.916, just above the cutoff of 0.912; in a country-level bootstrap, the published set of rows passed in only 10% of the resamples. Thus, the researcher faces the question of how firm the conclusion is for high TEA (SM S7).

## 5.2 Step 0: Diagnose Before Estimation

For high TEA, two warnings were issued. The correlation warning concerned capability perception and intention (rank correlation: 0.69; O and C: 0.54; O and I: 0.50). The substitution warning concerned O·I, C·I, and O·C, which had sufficiency regions of similar size that overlapped strongly. In country-level bootstrap resamples, the term with the largest region changed often (O·C·I led in 43%, O·I in 18%). For low TEA, a correlation warning was issued but not a substitution warning, and ~I was the best in 80% of the resamples.

## 5.3 Steps 1 to 4: Estimate Thresholds and Select Terms

The outcome level was the median TEA (9.6%), the position of the fsQCA crossover, and q was 0.10 (consistency .90); low TEA was analyzed with the sign of TEA reversed. The Step 3 test used $B = 200$ country-level permutations (100 for the sequential cover).

### *Low TEA*

SuF-QCA selected a single term, ~I: country-years in which at most 15.4% of adults intend to start a business. The region contained 237 country-years, with an exception rate of 0.097 and coverage of 0.67. In fsQCA, ~I alone had a consistency of 0.866, below the cutoff, and appeared only split across ~O·~I, ~C·~I, and F·~I. This is consistent with the leakage described in C4, although the boundary (the lowest 37% of country-years rather than the median) and the benchmark (.90 rather than .912) also differ; SuF-QCA reports ~I as one term that is interpretable on the raw scale.

### *High TEA*

SuF-QCA selected O·I: opportunity perception of at least 39.5% and intention of at least 18.8%. The region contained 238 country-years, with an exception rate of 0.097 and coverage of 0.67. This is the same core as the O·I at the center of the fsQCA parsimonious solution, now with explicit thresholds. Figure 4 shows both results on the raw scales.

**Figure 4**

*Estimated Thresholds in the GEM Data ($q = 0.10$)*

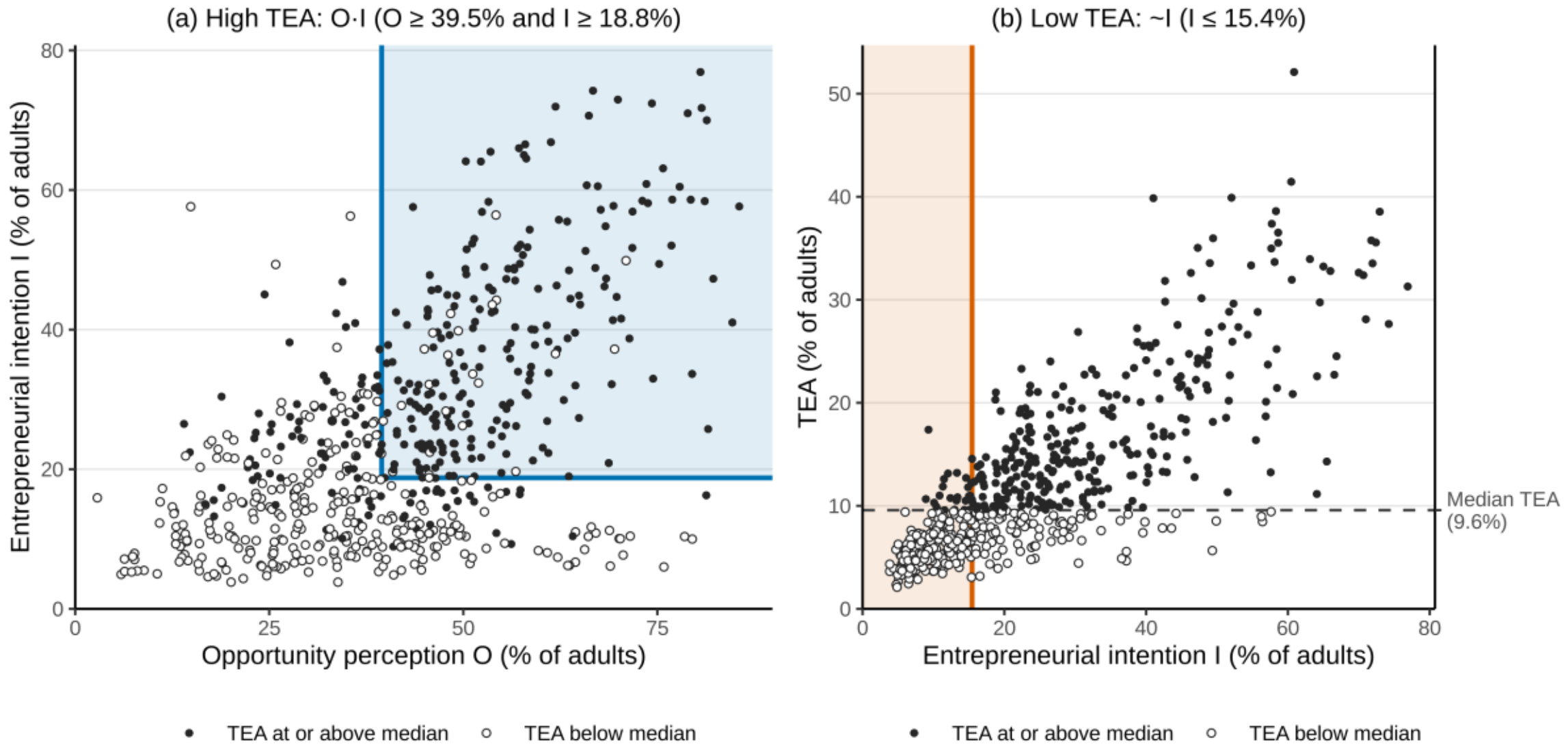

*Note.* 2007 to 2017, 639 country-years. Filled circles: TEA at or above the median (9.6%); open circles: below the median. (a) Shaded: sufficiency region of O·I for high TEA. (b) Shaded: region of ~I for low TEA in which more than 90% of country-years have TEA below the median.

### *Panel Inference*

As observations of the same country are not independent, the test at Step 3 and at every stage of the cover used country-level permutation, which swaps the entire TEA series between countries with the same number of observations. This maintains within-country serial dependence and assumes that countries are exchangeable. Common-year shocks are not represented, and because the panel is unbalanced, the swapped series need not cover the same calendar years (SM S7). The critical values (in cases in the region) were 31 for high and 44 for low TEA, compared with 13 under independent permutation. The selected terms ($k^*$ of 238 and 237) exceeded this widely, and an independent permutation selected the same terms.

### *Step 4 Solution*

Binarizing the conditions at the selected thresholds and minimizing the truth table gave O·I for high and ~I for low TEA, the same as Steps 2 and 3.

## 5.4 Step 5: Check Robustness and Report

### *Stability Under Resampling*

~I was selected in 99% of the country-level bootstrap resamples and in all runs with added survey sampling error (threshold IQR 14.9%–16.6%). With larger error, equivalent to reliabilities of .90 and .80, its selection rate fell to 54% and 22%, mostly in favor of ~C·~I (SM S7.6). O·I was selected in 37% of bootstrap resamples (threshold IQR 37.7% to 39.4% for O and 16.8% to 18.8% for I; the original 39.5% for O lies at the 77th percentile; this distribution covers only resamples in which O·I was selected) and in 56% of runs with sampling error; C, C·I, or I replaced it in most of the rest, matching the Step 0 substitution warning. These selection rates reuse the critical value of the original data, but redoing the country-level test in every resample left them almost unchanged (SM S7.6). Two separate sensitivity analyses point the same way: lowering q to 0.05 (SM Table S7.1) and, in a different analysis, raising $y_c$ to the 60th percentile of TEA (SM Table S7.1b) each replaced O·I with C·I for high TEA, whereas ~I remained for low TEA in both. SuF-QCA makes visible the fragility that fsQCA hides in two rows near the consistency cutoff.

### *Generalization Over Time*

Applying the training-period ranks and thresholds to the holdout years, the exception rate of O·I was 0.145 for 2018 to 2020 and 0.137 for 2021 to 2022, above $q = 0.10$ in both periods. For ~I it was 0.079 in 2018 to 2020 but 0.214 in 2021 to 2022. Because ~I does not use O, C, or F, whose question wording changed in 2021, this deterioration is not explained by the change of scale. As noted in Section 4.2, the in-sample exception rates are optimistic and the estimated thresholds summarize the relationship in the training period; they need not generalize to later periods.

The low-TEA threshold is thus stable under resampling within the training period but may shift over time, and the high-TEA core shared with fsQCA (O·I) is hard to distinguish from substitutes involving capability perception. Table 3 compares the standard fsQCA procedure and SuF-QCA.

**Table 3**

*What the Standard fsQCA Procedure and SuF-QCA Give for the GEM Data*

| User’s question | Standard fsQCA procedure | Adding SuF-QCA (GEM results) |
| --- | --- | --- |
| Where should the boundary be? | Set by the researcher from theory or the distribution (here the 5th, 50th, and 95th percentiles) | Estimated threshold on the raw scale (low TEA: I ≤ 15.4%) |
| How certain is the boundary? | Compare results across anchors | Selection rates and bootstrap distribution of the threshold (~I: country bootstrap 99%, sampling error 100%; threshold IQR 14.9% to 16.6%) |
| Could the result be chance? | Judged by consistency and related benchmarks | Permutation p value including the threshold search; country-level permutation for panels (critical value 31 to 44, against 13 under independence) |
| How many paths? | Four terms for low TEA | One term, ~I (split across three terms in fsQCA) |
| Are there similar explanations? | Solution changes with rows near the consistency cutoff (0.916 to 0.920 vs. 0.912) | Substitution between O·I and C·I shown before the analysis and disclosed with selection rates |
| Does it hold in new data? | Usually not examined | Holdout exception rates (O·I: 0.145, 0.137; ~I: 0.079, 0.214), showing limits of generalization |
| How can it be stated in practice? | In terms of set membership | “Below (above) this level of this indicator, at most q of the observed cases lacked the outcome” |

## 5.5 When to Use SuF-QCA

SM Figure S6 adds decisions on threshold estimation to the QCA research design (Thomann & Maggetti, 2020). If theoretical anchors are available, fsQCA following Greckhamer et al. (2018) is appropriate, and SuF-QCA serves as a robustness check. Otherwise, the analysis starts with Step 0, narrows conditions or discloses substitutes when warned, chooses q by the strictness the theory requires, and chooses a permutation scheme that matches the dependence in the data, together with a cluster bootstrap (SM S1.2).

SM Table S9.2 lists the items we recommend reporting beyond those required for fsQCA (Greckhamer et al., 2018), such as q and its rationale, the permutation unit, and threshold distributions. The R implementation (four calls for the whole workflow; SM S9.3) and a script that reproduces all results are described in SM S9.

## 5.6 A Second Example: Productivity of Garment Teams

To demonstrate the steps within organizations, we analyzed daily data on garment factory teams without substantive claims.

### *Data and Settings*

The data were records of the sewing department published in the UCI Machine Learning Repository (Imran et al., 2020): 691 team-days of 12 teams. The conditions were incentive (INC), overtime (OT), standard minute value (SMV, task complexity), team size (SIZE), and work-in-progress (WIP), all continuous and without clear anchors. High productivity was actual productivity at or above its median (0.751), and both outcomes were analyzed. The test permuted the outcome within teams, and the bootstrap resampled teams. $q$ was 0.10.

### *Results*

Step 0 issued only a correlation warning (SMV and team size, 0.69). For high productivity (Table 4), a single-condition term, an incentive of at least 56, was selected; it was also selected in all team-level bootstrap resamples and in all runs with added measurement error. For low productivity, an incentive of at most 37 was selected. This term (~INC) was less stable, selected in 44% to 60% of the runs with added measurement error (SM S8). The within-team critical value was 24 for both outcomes, which is far below the $k^*$ values of 212 and 239, respectively. Within-team permutation ignores serial correlation across days, which can lower the critical value; the large margin is reassuring, although sensitivity to serial dependence remains to be assessed.

**Table 4**

*SuF-QCA Results for the Garment-Team Data ($q = 0.10$)*

| Outcome | Selected term | Threshold (raw scale) | $k^*$ | Exception rate | Coverage | Team bootstrap | fsQCA solution |
|---|---|---|---|---|---|---|---|
| High productivity | INC | Incentive ≥ 56 (50 to 60) | 212 | 0.10 | 0.55 | 1.00 | INC |
| Low productivity | ~INC | Incentive ≤ 37 (35 to 37) | 239 | 0.07 | 0.65 | 0.87 | ~INC |

*Note.* $N = 691$ team-days (12 teams). Within-team permutation ($B = 500$), also used in the sequential cover within bootstrap resamples. Values in parentheses are the interquartile ranges of the threshold over the team-level bootstrap resamples in which the term was selected. fsQCA used anchors at the 5th, 50th, and 95th percentiles and a consistency cutoff of .80. Details are presented in SM S8.

### ***Relation to fsQCA***

fsQCA returned the same terms. SuF-QCA adds a raw-scale threshold (an incentive of 56) and team-level uncertainty. As incentives are partly paid as a result of productivity, the example should not be read causally.

# 6. Discussion

## 6.1 Scope: Where SuF-QCA Does Not Win

The simulations showed three settings in which SuF-QCA did not outperform fsQCA or the other methods.

First, when the outcome changes gradually with the level of conditions, SuF-QCA recovers the structure about as well as fsQCA. In the graded setting (slope 1, no correlation), exact recovery was 41.2% for fsQCA and 37.2% for SuF-QCA. In the same setting, however, fsQCA reported terms in 35%–41% of null datasets and SuF-QCA in 2%–3%. Here, we recommend using both and giving more weight to terms that SuF-QCA also supports.

Second, with a correlation of 0.70 between conditions, SuF-QCA fell slightly behind CM-csQCA (20.3% vs. 22.4%, with sharp boundaries), although the false-positive rate for CM-csQCA in the same setting was 58%. Step 0 flags this situation.

Third, SuF-QCA recovers poorly when the true boundaries of the conditions in a term lie at different ranks. For A·B·~C + ~A·D without measurement error, exact recovery was 97% with central boundaries and 100% with off-center boundaries at matching ranks, but 2% when the ranks differed (CM-csQCA: 56% to 75% in all four settings). It was also low (34%) when the ranks matched but the region of A·B·~C held only about 3% of the cases. Thus, a condition that appears plain in one term and negated in another is not in itself the obstacle. Measurement error lowered recovery to 43.5% or less in all settings; in the central setting, recovery of this structure (33.5%) lies between S1 (83.5%) and S2 (21.0%) (SM S5.13).

If the only aim is predictive accuracy, BRS serves equally well (Section 4.2). Recovery was also low for skewed distributions (35% without error), where the true boundaries lay at high ranks (69th and 84th percentiles), and for 5-point Likert scales (20%), where the threshold can move only between blocks of ties.

## 6.2 Implications for Organizational Research

The most direct benefit of SuF-QCA is that thresholds can be stated on the raw scale. A conclusion such as “in the observed country-years where at most about 15% of adults intended to start a business, entrepreneurial activity was low in at least nine of ten cases” answers the practical question of where an outcome holds with few exceptions. It describes the observed data; it is not a causal guarantee.

## 6.3 Limitations and Future Research

*Design.* First, SuF-QCA uses a common rank threshold within a term, and the estimation of separate thresholds per condition is left for future work. Second, q and the outcome level $y_c$ are chosen by the researcher. We offer no data-driven choice; therefore, SuF-QCA removes the need for anchors on the conditions but not on the outcome (for GEM, see SM Table S7.1b). Third, computation grows quickly beyond eight conditions, and recovery declines.

*Diagnosis and inference.* Fourth, unit-level inference in panels curbs chance findings but reduces power. Fifth, Step 0 is descriptive, and its cutoffs remain to be calibrated (SM S6).

*Evidence and future work.* Finally, real-data illustrations are limited to two examples, and a multicondition frontier within organizations remains to be shown. Future studies could link SuF-QCA with NCA and model threshold uncertainty.

## 6.4 Conclusion

Without theoretical anchors, SuF-QCA estimates the configurational sufficiency frontier from the data, controls the chance created by the search, and reports thresholds on the raw scale. It complements fsQCA and offers a way to conduct the robustness checks called for by Greckhamer et al. (2018).

## Preregistration Statement

This methodological study was not preregistered.

## Code, Materials, and Data Availability Statement

The R code that reproduces all results (a single script, sufqca_replication.R, with a step-by-step runner) will be deposited in a public repository upon journal publication. The GEM Adult Population Survey data are available from the Global Entrepreneurship Monitor and are not redistributed with the code. The garment-team data are available from the UCI Machine Learning Repository (Imran et al., 2020).

## Acknowledgements

The author thanks Editage (www.editage.jp) for English language editing.

## Declaration of Conflicting Interests

The author declared no potential conflicts of interest with respect to the research, authorship, and/or publication of this article.

## Funding

This work was supported by the Japan Society for the Promotion of Science (JSPS) KAKENHI Grant Number JP26K05195.

## Declaration of Generative AI Use

During the preparation of this manuscript, the author used Claude (Anthropic; Claude Opus models) to translate the author’s Japanese draft into English, edit the text, review drafts and suggest revisions and additional simulations, and write and check parts of the R programs. The author designed the study, checked all text, and verified the computations as described in SM S3, S4, and S9. The author takes full responsibility for the content of the publication.

# Online Supplement

# Where Do Configurations Become Sufficient? Estimating Configurational Sufficiency Frontiers With SuF-QCA

Preprint, December 2026.

Contents: S0 Overview of the Evidence; S1 Notation, Definitions, and Algorithm; S2 Formal Properties and Proofs; S3 Comparison With Existing Packages; S4 Simulation Design; S5 Full Simulation Results; S6 Validation of the Step 0 Diagnostic; S7 Details of the GEM Analysis; S8 Second Example: Productivity of Garment Teams; S9 Running SuF-QCA in R; S10 Challenges and Prior Work in Detail. Section numbers without S refer to the main text.

## S0 Overview of the Evidence

**How to use this supplement.** Readers who want to check the main claims need only Table S0.1 (terms), S1 (algorithm), S2.1 (estimand), the core simulation results in Tables S5.1 to S5.1c, and S7 (GEM analysis). The remaining sections are reference material for specific questions: proofs (S2.2 to S2.7), implementation checks (S3 and S4), further simulations (S5.2 to S5.13), Step 0 diagnostics (S6), the garment data (S8), replication (S9), and related work (S10). Table S0.2 maps each question to the main text and the supplement.

**Table S0.1**

*Settings Often Called “Thresholds” in QCA*

| Term in this article | What it decides | Who sets it |
| --- | --- | --- |
| Calibration anchors (fsQCA; full non-membership, crossover, full membership) | How raw values are turned into membership scores | The researcher, before the analysis (from theory, substantive knowledge, or the sample distribution) |
| Cut point (csQCA; CM-csQCA; Step 4 of SuF-QCA) | Where a condition is dichotomized into 0 and 1 | The researcher before the analysis (csQCA), or derived from the data (CM-csQCA; Step 4 from $t^*$) |
| Consistency cutoff (e.g., .80; also PRI and frequency cutoffs) | Which truth table rows count as sufficient | The researcher, before the analysis |
| Exception tolerance $q$ (SuF-QCA) | How large a share of exceptions a sufficiency region may contain (corresponds to a consistency cutoff of $1 - q$) | The researcher, before the analysis (default 0.10; other values as sensitivity analyses) |
| Threshold $t^*$ on the configurational sufficiency frontier (SuF-QCA) | From which level of the conditions in a term the outcome holds with at most $q$ exceptions; reported on the raw scale | Estimated from the data for each term, given $q$ and $y_c$, and tested with a permutation test that includes the search |

**Table S0.2**

*Overview of the Evidence*

| Angle | Question | Method | Main text | SM |
|---|---|---|---|---|
| Logic | Is SuF-QCA consistent with existing methods? | Agreement with csQCA and SCA, correspondence of q and consistency, invariance to monotone transformations, scope of the test’s guarantee | 4.1 | S2 |
| Implementation | Is the computation correct? | Comparison with the QCA package and SCAtools | 4.1 | S3 |
| Recovery | Does it recover the true structure? | Exact recovery, correctness | 4.2 | S5 |
| Chance | Does it avoid reporting terms in unrelated data? | Global-null false-positive rate, sensitivity to q | 4.2 | S5 |
| Measurement error | Does it withstand survey error? | Five reliability levels from 1 to 0.5 | 2.2, 4.2 | S5 |
| Shape of the data | Does it depend on distribution, N, scale, number of conditions? | Four distributions, N from 100 to 2,000, Likert scales, 4 to 8 conditions | 4.2 | S5 |
| Hard structures | Correlation, graded processes, limited diversity, mixed directions | Correlation × slope, extension blocks | 4.3, 6.1 | S5 |
| Dependence | Is inference inflated in panels? | Intraclass correlation 0 to 0.8, permutation unit | 4.2 | S5 |
| Stability | Do resamples give the same conclusion? | Bootstrap reproducibility | 4.3 | S5 |
| Diagnostic | What does Step 0 indicate? | Warnings versus success and form of failure (3,200 data sets) | 3.3, 4.3 | S6 |
| Real data | What changes in a published study? | GEM replication, SuF-QCA, holdout, country-level inference | 5 | S7 |
| Other organizational data | Does it work with other organizational data? | Daily data on garment teams | 5.6 | S8 |
| Reproducibility | Can third parties reproduce the results? | One R script (sufqca_replication.R) and instructions | 5.5 | S9 |

# S1 Notation, Definitions, and Algorithm

## S1.1 Notation

Table S1.0 lists the notation.

**Table S1.0**

*Notation*

| Symbol | Meaning |
| --- | --- |
| $N, i$ | Number of cases and case index |
| $X_j$ ($j = 1, …, k$) | Conditions (continuous, ordinal, or binary) |
| $Y, y_c$ | Outcome and the level at or above which the outcome is present (default: median) |
| $e_i = 1\{Y_i < y_c\}$ | Exception indicator |
| $r_{ij}, \bar{r}_{ij}$ | Rank of condition j (mid-rank/N) and negated rank ($(N + 1)/N − r_{ij}$) |
| $T, m_T(i)$ | Product term (set of literals) and membership (minimum rank of its literals) |
| $q$ | Tolerated share of exceptions in the sufficiency region (consistency $1 − q$) |
| $n_{min}$ | Minimum number of cases in a region (default $\max(5, \lceil 0.02N \rceil)$) |
| $k^*, t^*$ | Number of cases in the region and threshold on the rank scale |
| $S_T = \{i : m_T(i) \geq t^*\}$ | Sufficiency region of term T |
| $B, \alpha$ | Number of permutations (default 200) and significance level (default .05) |
| B_seq, min_gain | Permutations in the sequential cover (default 100) and minimum new coverage (default $\max(3, \lceil 0.01N \rceil)$) |

Details of the definitions (ties, candidate positions) are in S2.1.

## S1.2 Steps

**Step 0 (diagnostic).** Three points are checked before estimation. (1) Correlated conditions: pairs with an absolute rank correlation of at least 0.5, or with fewer than 15% of cases in a quadrant where only one of the two is high after median splits. (2) Limited diversity: whether more than 25% of the rows of the median-split truth table fall below the frequency cutoff. (3) Substitutable terms: whether another term has a $k^*$ of at least 70% of the best term’s $k^*$ and a region overlap (Jaccard coefficient) of at least 0.5. In addition, the share of bootstrap resamples (default 200; by unit for panels) in which the best term is the same is reported, with a warning below 0.7. No permutation test is used, so the step takes seconds. S6 evaluates the cutoffs.

**Step 1 (ranks).** Each condition is converted to mid-rank/N; negated literals use $(N + 1)/N − r$.

**Step 2 (threshold search).** For every candidate term T of length 1 to 3 (default), cases are sorted by decreasing $m_T$. Candidate positions are the ends of tied blocks at or beyond $n_{min}$ cases, and the exception share is checked from the top. The search stops just before the first candidate at which the share exceeds q; the number of cases up to that point is $k^*$ and the membership there is $t^*$. The region is not extended even if the share returns to q or below at later candidates (S2.1). Terms with $k^* > 0$ are called sufficient.

**Step 3 (test and selection).** (a) Max-T permutation test: the outcome is permuted B times, Step 2 is repeated for all candidates each time, and the maximum $k^*$ is recorded. Terms with a permutation p value $p = (1 + \#\{\text{null maxima} \geq k^*\})/(B + 1) \leq \alpha$ are retained. This is equivalent to taking as critical value the $(m + 1)$th largest null maximum, with $m = \lfloor \alpha(B + 1) \rfloor − 1$ (for $B = 200$ and $\alpha = .05$, $m = 9$, the 191st smallest value), and requiring $k^*$ to exceed it strictly (S2.6). For panels, permutation is done by unit (cluster: whole outcome series, kept in time order, are swapped between units; in unbalanced panels only between units with the same number of observations, and a unit whose number of observations no other unit shares keeps its own series) or within strata (e.g., within years or teams). The same scheme is used at every stage of the sequential cover (c), where the outcomes of already covered cases are held fixed (for unit-level permutation this is an approximation, because uncovered cases can receive outcomes from covered cases of another unit). The two schemes rest on different exchangeability assumptions: unit-level permutation assumes that whole series are exchangeable across units and preserves within-unit dependence but not common period shocks; within-stratum permutation assumes exchangeability within each stratum and preserves stratum effects but not within-unit dependence. (b) Dominance pruning (applied once to the set of retained terms): a retained term T is removed if a term S formed by a proper subset of T’s literals is also retained and S’s region contains at least 95% of the positive cases ($Y \geq y_c$) in T’s region. (c) Sequential cover: the candidate is the term that newly covers the most uncovered positive cases; among candidates whose new coverage is at least 80% of the maximum, the one with the fewest literals is chosen. Whether it is adopted is decided by comparing its new coverage with the null distribution of the maximum new coverage obtained by permuting the outcome B_seq times among the cases not yet covered and repeating Step 2, using the same corrected p-value rule. The cover stops when new coverage falls below min_gain or the test fails. (d) Trimming: selected terms whose unique coverage (positive cases no other selected term covers) is below min_gain are removed.

**Step 4 (truth table and Boolean minimization, auxiliary).** One cut point per condition is formed from the thresholds of the selected terms ($t^* - \varepsilon$ from plain literals and $(N + 1)/N - t^* + \varepsilon$ from negated literals, $\varepsilon = 10^{-9}$; several values for the same condition are averaged, and conditions in no selected term use 0.5). Cases whose rank exceeds the cut point are coded 1, a truth table is formed, and rows with at least the frequency cutoff of cases (default $\max(2, \lceil 0.01N \rceil)$) are judged sufficient if their exception share is at most $tt_q$ (default $2q$). Boolean minimization with logical remainders gives the parsimonious solution. If no term is selected, Step 4 is not run.

**Step 5 (robustness).** (a) Bootstrap (default 100 resamples, 200 for the real data in this article; by unit for panels): Steps 2 and 3 are repeated with the critical value of the original data, and the share of resamples in which each term is selected is reported, together with the distribution of its raw-scale threshold in those resamples. (b) Measurement-error injection: error equivalent to reliabilities of 0.9 and 0.8 (SD of the condition $\times \sqrt{(1/\text{reliability} - 1)}$) is added to the conditions (default 50 runs). For GEM, error based on the sampling error of the Adult Population Survey (sample size about 2,000, design effect 1.5) was also used (S7).

**Scope of inference.** The max-T test of Step 3 shows whether a region this large could arise by chance when conditions and outcome are unrelated and cases are exchangeable under the permutation scheme. It does not guarantee that the population exception rate is at most $q$, nor causal sufficiency. The tests at each stage of the sequential cover follow a data-driven selection and have no independent guarantee, and terms that newly appear in the Boolean minimization of Step 4 are not tested individually. When several values of $q$ or $y_c$ are tried and one result is chosen, the guarantee for a fixed setting no longer holds as such; results for other settings should be reported as sensitivity analyses. The Step 5 bootstrap reuses the original critical value and describes selection frequencies; it is not a substitute for the test.

**Raw-scale thresholds.** For each literal of a term, the minimum value of the condition within the region (the maximum for negated literals) is reported as the raw-scale threshold.

## S1.3 Computation

With k conditions and terms of length at most L, the number of candidate terms is $\Sigma_{l=1}^{L} C(k, l)\, 2^{l}$ (130 for $k = 5$ and $L = 3$). Step 2 sorts the cases for each term and takes cumulative sums, so it is $O(M N \log N)$, where M is the number of candidates. Because the sort order does not depend on the outcome, the permutation test computes it once and recomputes only the cumulative sums. In the main simulations (k = 5, B = 200, B_seq = 100), one estimation took 1.0 s on average on one core at N = 300 and 3.1 s at N = 1,000.

## S1.4 Analytic Choices

Table S1.1 lists the analytic choices and their defaults.

**Table S1.1**

*Analytic Choices*

| Choice | Default | Range | When to change |
| --- | --- | --- | --- |
| q (tolerated exception share) | 0.10 | 0.05 to 0.20 (consistency .95 to .80) | Match the strictness required by theory; always report sensitivity |
| Maximum term length | 3 | 2 to 4 | Depending on the number of conditions and N |
| Unit of inference | Independent | By unit (cluster), within strata | Panels, nested data |
| Outcome level $y_c$ | Median | Theoretical level, several levels | When the outcome has a meaningful benchmark |
| Step 4 | Used | Not used | When reasoning with logical remainders is not needed |
| Negated literals | Included | Excluded | When theory specifies directions |

# S2 Formal Properties and Proofs

This section states the properties of SuF-QCA as propositions and proves them. The conditions under which they hold were narrowed following an independent mathematical review. P1 is stated with a minimum-size condition and strengthened to agreement up to Step 4 under the default procedure; P2 is stated as agreement of the sets of observed cases; P4 is restricted to strictly increasing transformations; a former property P5 does not hold in general and is not stated as a proposition; and the guarantee of P6 is limited to the family-wise error rate when all null hypotheses are true. Table S2.1 summarizes the properties and their numerical checks.

**Table S2.1**

*Properties and Numerical Checks (task properties of sufqca_replication.R)*

| Property | Content (exact conditions in each subsection) | Numerical check |
|---|---|---|
| P1 Agreement with csQCA | (a) With binary data, the sufficiency judgment for a term with at least $n_{min}$ cases equals csQCA with consistency cutoff $1 - q$. (b, c) Under the default procedure, the regions of selected terms equal the corresponding configurations, and the Step 4 truth table and minimal solutions equal csQCA with consistency cutoff $1 - tt_q$ | 100% of 200 data sets ($n_{min} = 1$, no test) |
| P2 Agreement with SCA | With one condition and $q = 0$, the region equals the set of observed cases delimited by the SCA (CE-FDH) boundary | 100% of 300 data sets each with continuous and tied values |
| P3 q and consistency | Exception share $\leq q \Leftrightarrow$ crisp consistency $\geq 1 - q$; a quantile-based judgment differs only at equality | 100% (all 0.4% differences from the quantile definition occur at equality) |
| P4 Invariance | Strictly increasing transformations of conditions leave Steps 1 to 4 unchanged | SuF-QCA 100%, fsQCA 92%, SCA effect size changed by 0.10 on average |
| (Note) Null acceptance and term length | May depend on length in general (counterexample in S2.6); not a proposition | 0.006 to 0.009 for 1 to 3 literals in the settings examined |
| P6 Family-wise error | If all null hypotheses are true and cases are exchangeable under the permutation scheme, the probability of reporting any term stays near $\alpha$ | With test 1%/1%/0% at N = 100/300/1,000; without 61%/49%/0% |

## S2.1 Notation and Definitions

Consider $N$ cases $i = 1, \ldots, N$, conditions $X_1, \ldots, X_k$, outcome $Y$, and outcome level $y_c$. Case $i$ is an exception if $Y_i < y_c$, written $e_i = 1\{Y_i < y_c\}$.

**Ranks.** The rank of $X_j$ is $r_{ij} = (\text{mid-rank of } X_{ij})/N$. Mid-ranks give tied cases the average of their ranks, so $r_{ij}$ is a strictly increasing function of $X_{ij}$ and equal values receive equal ranks. The rank of the negated literal $\sim X_j$ is $\bar{r}_{ij} = (N + 1)/N - r_{ij}$, which equals the mid-rank of $-X_{ij}$ divided by $N$.

**Membership in a term.** A product term $T$ is a set of literals, and the membership of case $i$ is $m_T(i) = \min_{l \in T} r_{il}$ (with $\bar{r}$ for negated literals).

**Threshold search (Step 2).** Cases are sorted by decreasing $m_T$, and each block of tied values is treated as a unit. Let $U_k$ be the top $k$ cases; $k$ is a candidate if it is the end of a tied block and $k \geq n_{min}$. The exception share at candidate $k$ is $E_T(k) = (1/k) \Sigma e_i$ over $i \in U_k$. $k^*$ is the largest candidate such that $E_T \leq q$ at every candidate up to and including it ($k^* = 0$ if $E_T > q$ at the first candidate). $t^*$ is the $m_T$ value of the $k^*$th case from the top, and the sufficiency region is $S_T = \{i : m_T(i) \geq t^*\}$ (empty, with $t^*$ undefined, if $k^* = 0$).

This $k^*$ is not the largest candidate with an exception share of at most $q$ but the largest candidate up to which the share stays at most $q$ when viewed from the top. With $n_{min} = 5$ and $q = 0.10$, for example, if the order from the top is 5 positive cases, 1 exception, and 4 positive cases, the share at $k = 6$ is $1/6 > 0.10$, so the search stops at $k^* = 5$; the share returns to 0.10 at $k = 10$, but the region is not extended. The estimand of the main text, the configurational sufficiency frontier, is defined in this sense.

**Population estimand.** The definitions above describe the finite-sample algorithm. The quantity it estimates is defined as follows. Let $(X, Y)$ follow a population distribution. For each literal $l$, let $F_l$ be the population mid-distribution function of $X_j$ (of $-X_j$ for a negated literal), $F_l(x) = P(X_j < x) + P(X_j = x)/2$, which is the population counterpart of mid-rank/N. The population term score is $M_T = \min_{l \in T} F_l(X_l)$, and the population exception rate above level $t$ is

$$E_T(t) = P(Y < y_c \mid M_T \geq t).$$

(a) *Minimum region probability.* $E_T(t)$ is considered only for levels with $P(M_T \geq t) \geq \pi_{min}$, where $\pi_{min} > 0$ is the population counterpart of $n_{min}/N$; let $t_0$ be the highest such level. (b) *Ties.* Where $M_T$ has an atom at $t$, the region $\{M_T \geq t\}$ includes the whole atom, as the sample search treats a tied block as a unit. (c) *Frontier.* Call a level $t$ admissible if $t \leq t_0$, $P(M_T \geq t) \geq \pi_{min}$, and $t$ is a support point of $M_T$ (the population counterpart of the ends of tied blocks). The frontier of $T$ is $t_T = \inf A_T$, where $A_T$ is the set of admissible $t$ such that $E_T(s) \leq q$ for every admissible $s$ with $t \leq s \leq t_0$, and the population sufficiency region is the union of $\{M_T \geq t\}$ over $t \in A_T$. This region is $\{M_T \geq t_T\}$ when the infimum is attained (always the case when $M_T$ has finitely many support points, as in any sample, because $A_T$ is then finite) and $\{M_T > t_T\}$ otherwise. The second case arises when $E_T$ stays at or below $q$ for all levels above $t_T$ but an atom at $t_T$ raises it above $q$: the boundary itself is then excluded (Figure S1). (d) *Non-existence.* If $E_T(t_0) > q$, $T$ has no frontier at level $q$ (the counterpart of $k^* = 0$). If $E_T(t) \leq q$ down to the lowest admissible level, the frontier is that level and the region is the whole support. (e) *Crossing.* If $t_T$ lies strictly between the lowest admissible level and $t_0$, admissible levels approach $t_T$ from below, and $E_T$ is continuous at $t_T$, then $E_T(t_T) = q$; if $E_T$ jumps above $q$ at $t_T$ (for example, at an atom), the region ends just above $t_T$ as in (c), and the exception rate in the region can be below $q$. The configurational sufficiency frontier is the set $\{t_T\}$ over the candidate terms.

**Figure S1**

*Frontier With an Atom at the Boundary (Hypothetical Example)*

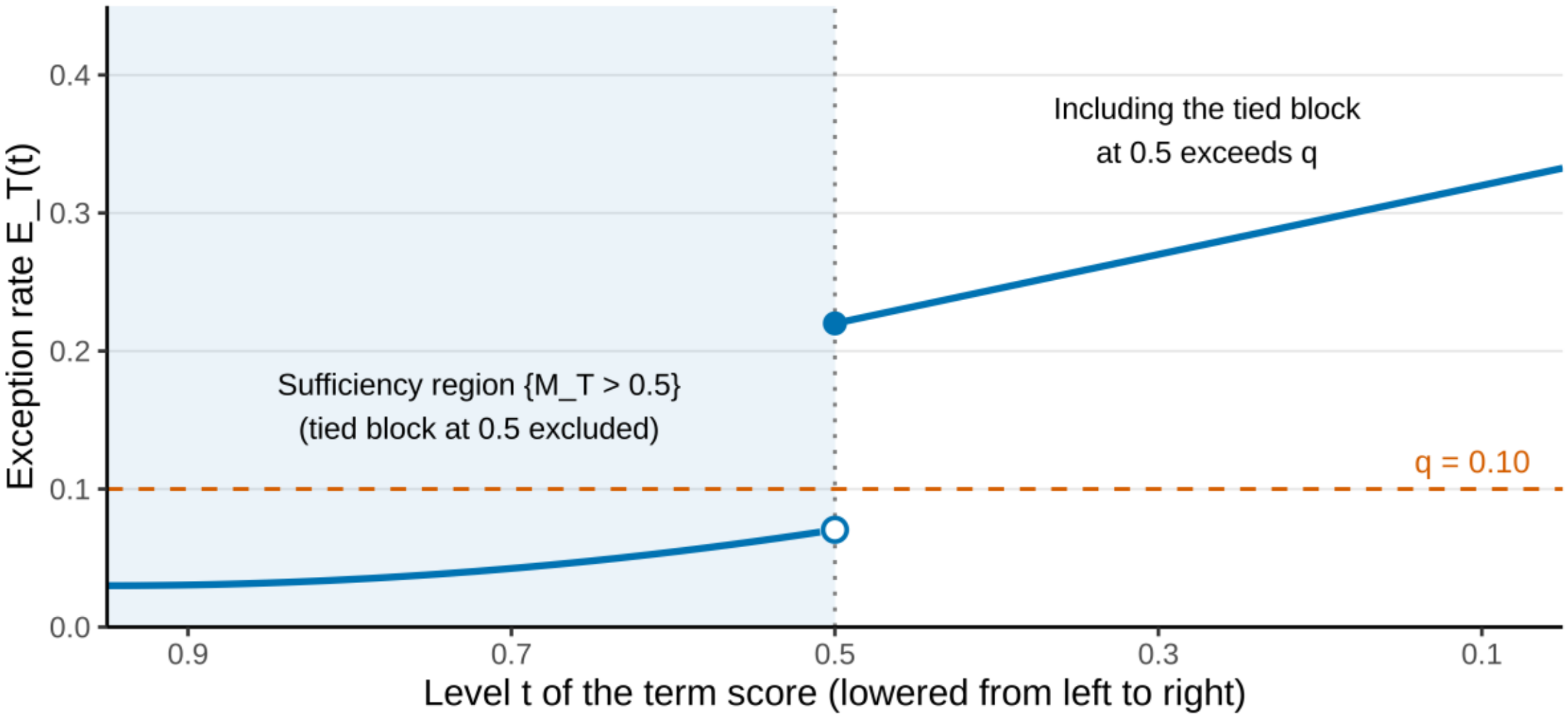

*Note.* The exception rate $E_T(t)$ stays below $q = 0.10$ for every level above 0.5, but including the tied block (atom) at 0.5 raises it to 0.22. The infimum of the admissible levels is 0.5, yet the sufficiency region is $\{M_T > 0.5\}$, which excludes the tied block, just as the sample search stops before a tied block that would exceed $q$.

The sample threshold $t^*$ replaces $F_l$ by mid-ranks and probabilities by sample shares, so it is a plug-in estimate of $t_T$. We do not prove consistency here. Because the stopping rule depends on the first crossing, the estimate is less stable when $E_T$ stays close to $q$ over a range of levels or touches q without crossing it. S5.10 compares $t^*$ with $t_T$ approximated from a sample of 200,000 draws from the data-generating process.

**Step 4.** For each selected term, the plain literal $X_j$ contributes the candidate cut point $c = t^* - \varepsilon$ and the negated literal $\sim X_j$ contributes $c = (N + 1)/N - t^* + \varepsilon$ for condition $j$ ($0 < \varepsilon < 1/(2N)$; $\varepsilon = 10^{-9}$ in the implementation), and the cut point $c_j$ is the mean of the candidates for condition $j$. Conditions in no selected term have $c_j = 0.5$. Cases are binarized as $B_{ij} = 1\{r_{ij} > c_j\}$, a truth table is formed, rows with at least the frequency cutoff of cases are judged sufficient if the number of exceptions is at most $tt_q \times$ (cases in the row), and Boolean minimization gives the parsimonious solution. If no term is selected, Step 4 is not run.

## S2.2 P3: q and Consistency

**Proposition 3.** For a set of cases $S$ with $|S| = n > 0$ and $e$ exceptions: (a) for $0 \le q \le 1$, $e/n \le q \Leftrightarrow (n - e)/n \ge 1 - q$; (b) for $0 < q \le 1$, with the quantile defined by the inverse empirical distribution function $Q(p) = \min\{y : F_S(y) \ge p\}$, $e/n < q \Leftrightarrow Q(q) \ge y_c$. Hence the judgments in (a) and (b) differ only when $e/n = q$.

**Proof.** (a) follows by subtracting both sides of $e/n \le q$ from 1. $(n - e)/n$ is the consistency when the outcome ($Y \ge y_c$) and membership in $S$ are binary, that is, the share of cases in $S$ with the outcome. (b) $F_S(y_c-) = e/n$. $Q(q) \ge y_c$ is equivalent to $F_S(y) < q$ for all $y < y_c$, and because $F_S$ is a right-continuous step function, this is equivalent to $F_S(y_c-) < q$, that is, $e/n < q$. ■

Choosing $q$ is therefore the same as setting the crisp consistency benchmark of the region at $1 - q$; it does not mean that the value equals fuzzy-set consistency. With $n = 10$, $e = 1$, and $q = 0.10$, for example, (a) judges the set sufficient and (b) does not. Computing (b) with R’s quantile() requires type = 1, the inverse empirical distribution; the default type = 7 interpolates, and the equivalence fails. The implementation compares $e$ with $q \times n$ using a tolerance of $10^{-9}$ to avoid floating-point error.

## S2.3 P1: Agreement With csQCA on Binary Data

Let all conditions be binary (0/1) and take both values. Condition $j$ has $n_{0j}$ cases with value 0 and $n_{1j} = N - n_{0j}$ with value 1. $C_T$ denotes the set of cases for which all literals of $T$ are true.

**Lemma 1.** For binary conditions, every case for which a literal is true has a rank above $(N + 1)/(2N)$, and every case for which it is false has a rank below $(N + 1)/(2N)$.

**Proof.** By mid-ranks, cases with $X_j = 0$ have rank $(n_{0j} + 1)/(2N)$ and cases with $X_j = 1$ have rank $(N + n_{0j} + 1)/(2N)$. For the negated literal the ranks are $(N + n_{1j} + 1)/(2N)$ for $X_j = 0$ and $(n_{1j} + 1)/(2N)$ for $X_j = 1$. Since $1 \le n_{0j}, n_{1j} \le N - 1$, true values are at least $(N + 2)/(2N)$ and false values at most $N/(2N)$. ■

**Proposition 1(a) (judgment of a term).** Let $C_T$ be nonempty and $1 \le n_{min} \le |C_T|$. Then the top tied block of $m_T$ is exactly $C_T$, and $k^* \ge |C_T|$ if and only if the consistency of $C_T$ (the share of its cases with the outcome) is at least $1 - q$.

**Proof.** For $i \in C_T$, the rank of each literal equals that literal’s true value, which does not depend on the case. Thus $m_T$ is constant at $c_T$ on $C_T$, and $c_T > (N + 1)/(2N)$ by Lemma 1. For $i \notin C_T$ at least one literal is false, so $m_T(i) < (N + 1)/(2N) < c_T$. Hence $C_T$ is the top tied block, and since $|C_T| \geq n_{min}$, the first candidate is $k = |C_T|$. $k^* \geq |C_T|$ is equivalent to $E_T(|C_T|) \leq q$ at the first candidate, which by Proposition 3(a) is equivalent to a consistency of $C_T$ of at least $1 - q$. ■

Agreement fails when $|C_T| < n_{min}$. Take $N = 10$, $n_{min} = 5$, $q = 0.20$, and a binary condition A with 2 cases at 1 and 8 at 0. If both $A = 1$ cases are positive and all 8 $A = 0$ cases are exceptions, the csQCA consistency of A is 1.00, but the first candidate of SuF-QCA is all 10 cases with an exception share of 0.80, so $k^* = 0$. Conversely, if both $A = 1$ cases are exceptions and all $A = 0$ cases are positive, the csQCA consistency is 0.00, but the exception share of all 10 cases is 0.20, so $k^* = 10$. The minimum size is designed to curb chance sufficiency based on few cases, and this disagreement is its intended consequence. Proposition 1(a) also concerns the judgment of Step 2, not the final selection after the Step 3 test.

**Proposition 1(b) (Step 4 solution: sufficient condition).** Let Step 4 use all conditions in the truth table, with the same frequency cutoff, treatment of logical remainders, and minimization procedure as csQCA. If at least one term is selected in Step 3 and $S_T = C_T$ for all selected terms, the Step 4 truth table equals the csQCA truth table and yields the same set of minimal solutions as csQCA with consistency cutoff $1 - tt_q$ (and the same solution under the same selection rule when several minimal solutions exist).

**Proof.** For a selected term T, $t^* = c_T$. For the candidate cut point $c = c_T - \varepsilon$ from a plain literal $X_j \in T$, cases with $X_j = 1$ have ranks of at least $c_T$, hence above c, and cases with $X_j = 0$ have ranks below $c_T - \varepsilon$ by Lemma 1 ($\varepsilon < 1/(2N)$). For the candidate $c = (N + 1)/N - c_T + \varepsilon$ from a negated literal $\sim X_j \in T$, $c_T \leq$ (true value of $\sim X_j$) $= (N + n_{1j} + 1)/(2N)$ gives $c \geq (n_{0j} + 1)/(2N) + \varepsilon$, so cases with $X_j = 0$ have ranks below c; and $c_T > (N + 1)/(2N)$ gives $c < (N + 1)/(2N) + \varepsilon$, so cases with $X_j = 1$ (rank at least $(N + 2)/(2N)$) lie above c. Every candidate therefore falls in the interval that separates 0 and 1 of condition j, and so does their mean. The cut point 0.5 for conditions in no term also lies in this interval, since $r(X_j = 0) \leq 1/2 < r(X_j = 1)$. Hence $B_{ij} = X_{ij}$ for all i and j, and each row has the same numbers of cases and exceptions as in csQCA. By Proposition 3(a), the row rule “exceptions $\leq tt_q \times$ cases” is equivalent to “row consistency $\geq 1 - tt_q$,” so the input to Boolean minimization is the same as in csQCA. ■

The following lemma and theorem show that the premise $S_T = C_T$ of Proposition 1(b) holds automatically under the default procedure.

**Lemma 2 (binary regions are configurations of subterms).** With binary data and nonempty $S_T$, let $R = \{l \in T : \text{false value of } l < t^*\}$. Then $S_T = C_R$ (all cases if R is empty).

**Proof.** Since $S_T$ is nonempty, the true values of all literals of T are at least $t^*$. A literal whose false value is also at least $t^*$ satisfies $m_T(i) \geq t^*$ whether the case makes it true or false and is no constraint. A literal whose false value is below $t^*$ is satisfied only when the case makes it true. Hence $S_T$ is the set of cases satisfying all literals in R. ■

**Theorem 1 (Proposition 1(c): agreement up to Step 4 under the default procedure).** Let all conditions be binary and take both values, let the family of candidate terms be closed under nonempty subterms (true of the default “all terms of length at most 3”) and contain at least one pair of mutually negated single literals ($X_j$ and $\sim X_j$), let Step 3(a) retain only terms that strictly exceed the common max-T critical value, and let Step 3(b) apply dominance pruning once to the retained set. Then every finally selected term satisfies $S_T = C_T$. Hence, in the setting of Proposition 1(b), if at least one term is selected in Step 3 and Step 4 is run with all conditions, the Step 4 truth table and set of minimal solutions equal those of csQCA with consistency cutoff $1 - tt_q$. If no term is selected, the implementation does not run Step 4, and no agreement is claimed. For example, if condition $A = 1$ for 50 cases of which 41 are positive (consistency .82) and $A = 0$ for 50 cases of which 10 are positive (.20), neither $A$ nor $\sim A$ is sufficient at $q = 0.10$ and Step 4 is not run, whereas csQCA with threshold .80 judges $A$ sufficient.

**Proof.** Suppose a selected term $T$ has $S_T \supsetneq C_T$. By Lemma 2, $S_T = C_R$ with $R$ a proper subset of $T$.

(i) $R$ nonempty. $C_R = S_T$ contains at least $n_{min}$ cases with an exception share of at most $q$. By Lemma 1, $C_R$ is the top tied block of $R$, so by Proposition 1(a), $k^*(R) \geq |C_R| = k^*(T)$. Since $T$ exceeds the critical value, so does $R$, and $R$ is retained. Moreover $S_R \supseteq C_R = S_T$, so $R$’s region contains all positive cases covered by $T$, and dominance pruning removes $T$, a contradiction.

(ii) $R$ empty. Then $S_T$ contains all cases, and the overall exception share is at most $q$. The number of exceptions does not change under permutation, so the overall share is at most $q$ in every permutation. The true sets of the mutually negated single literals $X_j$ and $\sim X_j$ partition all cases, so in every permutation at least one of them has an exception share of at most $q$. If its true set has at least $n_{min}$ cases, it passes the first candidate, and the next candidate (all cases) also has a share of at most $q$, so $k^* = N$; if it has fewer, the first candidate is all cases and again $k^* = N$. Hence the maximum $k^*$ is $N$ in every permutation, and the critical value is $N$. No term strictly exceeds it, so $T$ is not selected, a contradiction.

Therefore all selected terms satisfy $S_T = C_T$, and Proposition 1(b) applies. ■

The implementation applies dominance pruning once to the set of significant terms (function suf_select). If the premises of Theorem 1 fail, for example when negated literals are excluded, the test is not used, or dominance pruning is removed, the proof does not apply as such. A counterexample without dominance pruning: $N = 100$, $q = 0.10$, with $(A, B) = (1, 1)$ for 20 positive cases, $(1, 0)$ for 5 positive cases, $(0, 1)$ for 35 positive cases, and $(0, 0)$ for 40 exceptions. The csQCA solution is $A + B$. The top block of $A \cdot B$ has 20 cases, but adding the next 35 cases brings no exception, so the region of $A \cdot B$ extends to the 55 cases of $B$. If only $A \cdot B$ is passed to Step 4, the cut point for $A$ falls below the rank of $A = 0$ cases, all cases are coded $A = 1$, and $B$ alone becomes sufficient. Under the default procedure $B$ dominates $A \cdot B$, and the problem does not arise. The numerical check (Table S2.1) used no test and $n_{min} = 1$; term judgments and Step 4 solutions agreed with csQCA in all 200 data sets.

## S2.4 P2: Agreement With SCA for a Single Condition

**Proposition 2.** Let there be one condition (plain literal X) and $q = 0$. If there is at least one exception, let $b = \max\{X_i : Y_i < y_c\}$, and if some observed value exceeds b, let $a = \min\{X_i : X_i > b\}$. Let M be the number of cases in the exception-free upper set $\{i : X_i > b\}$. If $M \geq n_{min}$, the SuF-QCA region is $S_X = \{i : X_i \geq a\} = \{i : X_i > b\}$, which equals the set of observed cases delimited by the CE-FDH boundary of SCA. If $0 < M < n_{min}$, or if b is the maximum of X, $S_X$ is empty. If there is no exception, $S_X$ contains all cases.

**Proof.** With $q = 0$, $E_X(k) \leq 0$ at candidate k means that $U_k$ contains no exception. Because the upper sets $U_k$ are nested in k, if $U_k$ contains no exception, neither does any smaller candidate. Hence $k^*$ is the size of the largest exception-free upper set that does not split tied cases (if its size is at least $n_{min}$). The block at value b contains an exception and cannot be included, so $S_X = \{i : X_i > b\} = \{i : X_i \geq a\}$. The CE-FDH boundary treats cases above the maximum exception value b as sufficient, so the partition of observed cases is the same. For negated literals, apply the same argument to $-X$. ■

When positive cases and exceptions share a value, the positive cases at that value are also excluded. With X = 10, 20, 20, 30, 40 and only one of the $X = 20$ cases an exception, SuF-QCA writes $X \geq 30$ and SCA writes $X > 20$, and both treat the two cases 30 and 40 as sufficient. The two methods express the threshold differently (SuF-QCA by the smallest observed value a in the region, SCAtools by the largest exception value b); only the partition of observed cases agrees, and new cases with values between a and b may be treated differently. Proposition 2 concerns the region of Step 2, not the Step 3 test or SCA effect sizes. The CE-FDH here is our implementation (sca_cefdh); the comparison with SCAtools is in S3.

## S2.5 P4: Invariance to Monotone Transformations

**Proposition 4.** Applying a strictly increasing transformation g to a condition $X_j$ leaves the results of Steps 1 to 4 unchanged ($k^*$, $t^*$, exception rates and coverage of all candidates, permutation critical values and p values, selected terms, and the Step 4 solution), provided that the same random sequence is used for permutations and ties in selection are broken deterministically. The raw-scale threshold moves from x to $g(x)$.

**Proof.** Mid-ranks depend only on the order of values and on ties, so $r_{ij}$ is unchanged by strictly increasing transformations. Steps 1 to 4 take only the ranks r and the outcome Y as input, so their output is unchanged. The raw-scale threshold is read back from the ranks as the minimum of $X_j$ in the region, so it becomes $g(x)$. ■

The same holds on the sample for transformations that preserve the order of the distinct observed values, even if they are not strictly monotone globally. Transformations that create new ties (rounding, categorization, ceilings or floors) are excluded. For example, with $N = 10$, $n_{min} =$ 5, $q = 0.10$, $X = 1, \ldots, 10$, the top 5 cases positive and the bottom 5 exceptions, $k^* = 5$. With $g(X) = 1\{X \geq 5\}$, the top tied block has 6 cases including one exception, so the share is $1/6 > 0.10$ and $k^* = 0$.

For a strictly decreasing transformation $h$, the rank of $h(X_j)$ equals the rank of $\sim X_j$, and the negated rank of $h(X_j)$ equals the rank of $X_j$. If both plain and negated literals are candidates, the results of Steps 1 to 3(a) therefore correspond after renaming literals. Selected terms can change, however, when exact ties in the sequential cover are broken by the order of candidates. In Step 4, the cut point $c$ corresponds to $(N + 1)/N - c$ after reversal, but the complement of “$r > c$” is “$r \leq c$,” so the correspondence breaks when the averaged cut point equals an observed rank. The cut point 0.5 for conditions in no term is also not symmetric under reversal (with $N = 5$, a case with rank 0.6 is coded 1 both before and after reversal). We therefore do not claim invariance up to Step 4 for decreasing transformations.

In Step 5, the bootstrap is invariant to increasing transformations when the same resamples are used. Measurement-error injection adds error on the raw scale, so its results can change under nonlinear transformations. Direct calibration in fsQCA interpolates with a logistic function between three anchors on the raw scale, so even with quantile anchors, membership scores between the anchors change under transformation. The SCA effect size is defined as an area on the raw scale and changes as well (Table S2.1).

## S2.6 Properties of the Test: Family-Wise Error (P6) and a Note on Null Acceptance

**Scope of P6.** Fix the condition matrix, and suppose the outcome is unrelated to all conditions and cases are exchangeable under the permutation scheme (complete null hypothesis). Fix also the candidate family, $q$, $n_{min}$, and other settings. In each permutation, the threshold search of Step 2 is repeated for all candidates and the maximum $M_b = \max_T k^*_b(T)$ is recorded. Under the complete null, the observed maximum has the same distribution as one draw from this null distribution (max-T; Dudoit et al., 2003; Meinshausen et al., 2011). Deciding by $p_T = (1 + \#\{b : M_b \geq k^*(T)\})/(B + 1) \leq \alpha$ therefore keeps the probability of wrongly accepting any term in the first test at or below $\alpha$. The max-T method automatically accounts, through the distribution of the maximum, for correlations between terms and for differences in candidate positions across terms.

The acceptance rule of the implementation is exactly this corrected p-value rule (function perm_crit). Earlier computations for this manuscript used the rule “$k^*$ strictly exceeds the $1 - \alpha$ quantile (inverse empirical distribution) of the null maxima,” which equals the uncorrected permutation p value $\#\{b : M_b \geq k^*\}/B \leq \alpha$ and is more lenient at the boundary by one null maximum (with $B = 200$ and $\alpha = .05$ it accepts terms with corrected p values up to $11/201 \approx .055$). All simulation and real-data results in this article were recomputed with the corrected rule; the change in the main measures was at most 1.6 percentage points. The earlier rule can be reproduced with the option perm_rule = “legacy”.

**Steps 3(b) to (d) and Step 4.** Dominance pruning, the sequential cover, and trimming only remove or choose among terms that passed the first test. The finally reported terms are therefore a subset of the terms accepted in the first test, and the family-wise error guarantee under the complete null carries over. The tests at each stage of the sequential cover are conditional on data-dependent choices, and no independent guarantee is claimed for them. Step 4 is not run when no term is selected; when terms are selected, the terms it produces arise from Boolean minimization and are not tested individually. This is another reason why Step 4 is auxiliary.

**What is not guaranteed.** The guarantee concerns the case in which all null hypotheses are true (weak control of the family-wise error rate). Controlling the probability of falsely reporting the remaining terms when only some terms are true (strong control) requires further conditions such as subset pivotality, which we have not shown. The false-positive rate in our simulations is the share of data sets with no relation between conditions and outcome in which any term was reported; it estimates the family-wise error rate under the complete null. False terms in data with a true structure were evaluated by correctness (the share of results in which all reported terms are subterms of true terms).

**Panels and analytic choices.** In panels, permutation that swaps outcome series between units with the same number of observations gives the guarantee above only if series have equal length, time points correspond, and series are exchangeable across units. Permutation within years (strata) requires exchangeability within years. If researchers try several values of $q$ or $y_c$ and report only the significant setting, that choice is not part of the test, which is one reason we recommend reporting sensitivity to $q$.

**Null acceptance and term length (former P5).** An earlier version stated as property P5 that the probability of a term being judged sufficient under the null does not depend on its length. This does not hold in general and is not stated as a proposition. Counterexample: $N = 10$, $n_{min} = 5$, $q = 0.10$, with 6 positive cases and 4 exceptions permuted uniformly. Let the ranks of A and B be in reverse order. The first candidate for A is 5 cases, whereas the membership of $A \cdot B$ forms tied blocks of 2 cases, so its first candidate is 6 cases. In both cases $k^* > 0$ only if the first candidate contains no exception, so $Pr(k^*(A) > 0) = C(6,5)/C(10,5) = 6/252 \approx 0.024$ and $Pr(k^*(A \cdot B) > 0) = C(6,6)/C(10,6) = 1/210 \approx 0.005$, a fivefold difference. If memberships have no ties and candidate positions are the same across terms, the null distribution of $k^*$ is the same for all terms, but memberships of terms formed by minima can have ties even with continuous conditions. The max-T guarantee does not require this equality. The values observed in our simulations (0.006 to 0.009 for 1 to 3 literals) are reported as descriptions of the settings examined.

## S2.7 Stopping Rule: Why the Search Stops at the First Violation, and Comparison With the Largest Region

The threshold $t^*$ is the last position before the exception share first exceeds $q$ when cases are added from the highest scores (S2.1). The share can fall back to $q$ or below after exceeding it, but SuF-QCA does not extend the threshold that far. With $q = 0.10$, for example, if the top 5 cases contain no exception, the 6th is an exception, and the 7th to 10th are positive, the share is 0% at 5 cases, 16.7% at 6, and 10% at 10. A rule that chooses the largest region with a share of at most q (the max-region rule) gives a region of 10 cases; SuF-QCA gives 5.

Stopping at the first violation defines the estimand as the range in which sufficiency holds without interruption from high levels. Under the max-region rule, an interval with clustered exceptions can lie inside the region below the threshold, so sufficiency fails in part of the region. Under both rules the exception share is judged cumulatively over the whole region; neither requires every subregion to have at most q exceptions.

**Comparison in real data.** We compared the rules in the two real data sets with $q = 0.10$ and independent permutation ($B = 200$, same random numbers for both rules; analysis/stoprule/stoprule_compare.R, stoprule_log.txt). Among the candidate terms, $k^*$ differed between the rules for 7 of 14 terms for high TEA in GEM, 10 of 21 for low TEA, 12 of 26 for high garment productivity, and 27 of 37 for low productivity. Where they differed, the max-region rule was larger, with median differences of 11, 19, 64, and 55 cases. The main results did not change. For GEM, both rules selected O·I for high TEA ($k^* = 238$ and 242) and ~I for low TEA (237), to which the max-region rule added ~O·~C (82). For the garment data, both rules selected INC (212) and ~INC (239), and only small additional terms differed between rules. By extending thresholds, the max-region rule tends to let small terms pass the test more easily. In the simulations (S5.10), the max-region rule found thresholds slightly more often with measurement error but had a higher out-of-sample exception rate (0.111 vs. 0.100) and kept the tolerated share less well.

## S3 Comparison With Existing Packages

Versions: R 4.6.1 (Windows 11), QCA 3.26, admisc 0.42, SCAtools 0.5.2 (analysis/gem/R_out/session_versions.txt). The BRS comparison used brs 0.0.0.9007 and reticulate 1.47.0.

The script R/10_crosscheck_packages.R was run on the author’s computer. For Boolean minimization from the same truth table, our solution matched one of the QCA package’s solutions in 100% of cases (96.3% also in the number of terms; the rest chose another of several minimal solutions; 68.3% matched the first solution QCA lists). For single conditions, effect sizes matched SCAtools to within $9 \times 10^{-16}$. Our implementation expresses the threshold as the smallest observed value above which all cases show the outcome ($X \geq x_s$), and SCAtools as the largest value among cases without the outcome (X > that value); the partition of observed cases is the same. The comparison was rerun with the versions above and gave the same results.

## S4 Simulation Design

**Data generation.** There are five conditions (A to E). The latent value $Z_j$ of each condition (variance 1) is drawn from a normal, uniform, bimodal (mixture of two normals centered at ±0.9), or skewed (standardized lognormal) distribution. The latent membership of condition j is $s_j = 1/(1 + \exp(-\text{slope} \times (Z_j - \tau)))$; slope is 4 unless stated otherwise (2 and 1 in the correlation × graded block, 1.5 in the graded extension scenario). A negated literal has membership $1 - s_j$ with the same $\tau$, so its boundary lies at the same latent value but at the reversed rank; the plain and negated literals of a term therefore lie at one common rank only when $\tau$ is the median of $Z_j$ (main Section 4.2). Because every distribution is standardized to mean 0, $\tau = 0$ is the mean. It is also the median in the three symmetric distributions, but it lies at the 69th percentile of the skewed distribution, where $\tau = 0.5$ lies at the 84th. Throughout, central and off-center refer to $\tau = 0$ and $\tau = 0.5$. Terms combine memberships by the minimum and structures by the maximum to form the latent outcome, and the outcome is this value plus normal noise (SD 0.1), truncated to [0, 1]. True structures are $S1 = A \cdot B + C \cdot {\sim}D$, $S2 = A \cdot {\sim}B \cdot C + D$, and $S3 = A \cdot B \cdot {\sim}C + {\sim}A \cdot D$ (extension block and the added blocks ext3_tau0 and ext3_align); E belongs to no structure. Null data are made by permuting the outcome of S1 data (for panels, from a latent variable independent of the conditions). Observed conditions are $X_j = Z_j + \text{error}$ (SD $\sigma$; $\sigma = 0.5$ corresponds to a reliability of about 0.80). Outcome values of 0.5 or more count as the outcome being present.

**Blocks.** 200 replications per cell.

| Block | Design |
| --- | --- |
| core | Structures S1, S2, null × 4 distributions × N 300, 1,000 × error $\sigma$ 0, 0.5 × true boundary $\tau$ 0 (central), 0.5 (off-center) |
| sizeN | Normal, N 100, 2,000, $\sigma$ 0, 0.5, $\tau$ 0.5 (sizeN_tau0: $\tau$ 0) |
| error | Normal and skewed, N 500, $\sigma$ 0, 0.25, 0.5, 0.75, 1 (reliability 1, 0.94, 0.80, 0.64, 0.50), $\tau$ 0.5 |
| corrgrad | Normal, N 500, $\sigma$ 0, 0.5, $\tau$ 0, 0.5, correlation between conditions 0, 0.3, 0.55, 0.70 × slope 4, 2, 1 |
| ext | Normal, N 500, $\sigma$ 0, 0.5, $\tau$ 0.5: base, graded, correlation 0.3 and 0.6, 6 and 8 conditions, 5- and 7-point Likert scales, limited diversity, outcome noise, true boundaries differing by condition, S3 |
| panel | 60 units × 10 periods (N 600), $\sigma$ 0, 0.5, $\tau$ 0.25, intraclass correlation of unit effects 0, 0.5, 0.8; ordinary, within-year, and unit-level permutation (swapping whole outcome series between units) |
| qsens | Normal and skewed, N 300, 1,000, $\sigma$ 0, 0.5, $\tau$ 0.5; q = 0.025, 0.05, 0.10, 0.15, 0.20, with and without test, Step 4 row criterion |
| robust | Normal, N 300, 1,000, $\sigma$ 0, 0.5, $\tau$ 0.5; term selection in the Step 5 bootstrap |
| stability | Normal and skewed, N 300, 1,000, $\sigma$ 0, 0.5, $\tau$ 0.5; bootstrap reproducibility of all methods (20 resamples) |
| properties | Numerical checks of P1 to P6 (S2) |
| ext3_tau0 | S3 with central true boundaries; normal, N 500, $\sigma$ 0, 0.5, $\tau$ 0 (S5.13) |
| ext3_align | S3 with off-center true boundaries by condition (A, B, C, D): matching ranks with a wide region (−0.5, −0.5, 0.5, 0.5) and with a narrow region (0.5, 0.5, −0.5, −0.5); normal, N 500, $\sigma$ 0, 0.5 (S5.13) |
| core_q20 | Core design (same data sets as core) analyzed with q = 0.20, with and without test (S5.13) |

**Methods compared.** (1) fsQCA: direct calibration with anchors at the 5th, 50th, and 95th percentiles; consistency $\geq .80$ and PRI $\geq .50$; frequency cutoff $\max(2, \lceil 0.01N \rceil)$; parsimonious solution. (2) fsQCA with the crossover at the true boundary (end anchors at the 5th and 95th percentiles; reference). (3) csQCA: median splits, consistency $\geq .80$. (4) CM-csQCA: csQCA after choosing, for each condition, the cut point that minimizes truth table contradictions; a baseline constructed for this article (named tpqca in the code), unrelated to threshold-sweep QCA. (5) SCA: CE-FDH sufficiency boundaries estimated by condition (with and without Bonferroni correction). (6) BRS (Chiu & Xu, 2023; R package brs, using the Python implementation through reticulate): each condition was binarized at the 20th, 40th, 60th, and 80th percentiles of the training data (20 features for five conditions), with $Y \geq 0.5$ coded 1; maximum rule length 3, trained on all data, otherwise package defaults (500 iterations, 2 chains, 5,000 candidate rules, support 5%, beta prior). Selected rules were translated into product terms: lower-bound features (A at or above a quantile) became the literal A and upper-bound (negated) features ~A, with features of the same condition and direction merged. When a rule had both a lower and an upper bound for the same condition (an interval), it does not correspond to a QCA literal and was treated as a wrong term. Terms containing another term as a subterm were absorbed. Only the term structure, not the position of thresholds, was compared. Because of computation time, BRS was run on the first 50 replications of each core cell (the same data as the other methods).

**Measures.** Exact recovery (the reported set of terms equals the true structure), correctness (the solution is nonempty and all reported terms are subterms of true terms, so empty solutions count as incorrect; Baumgartner & Thiem, 2020), recall (share of true terms reported), inclusion of the irrelevant condition E, false-positive rate (share of null data sets with any reported term), balanced accuracy (agreement with true membership in new data), and bootstrap reproducibility of terms. A term that is part of a true term (e.g., A when the true term is $A \cdot B$) counts as correct in this sense, although it is not sufficient on its own; exact recovery is the stricter measure and the main criterion here. Monte Carlo standard errors are reported with the results in S5.

**Computation.** R 4.6.1, Windows, parallel computation on 19 cores (PSOCK). All blocks took about 11 hours. Settings, random seeds, and package versions are recorded in run_info.txt. The final run of all analyses (Windows 11, R 4.6.1, 19 PSOCK workers, each simulation block in its own R process) used a compiled C version of the threshold search of Step 2 (R/03b_scan_c.R; the log shows “C scan: ON”), with the R version as a fallback. All analyses are run in order by run_all.R in the folder sufqca_replication/. The search uses no random numbers, and the two versions gave identical results in all checks (4,000 threshold searches, 60 full fits, and 10 simulation tasks; tools/check_fast_equal.R). The raw output of all simulation blocks in this run was identical to that of the earlier production run, apart from recorded computing times.

## S5 Full Simulation Results

Table S5.0 shows the leakage of consistency discussed in Section 2. Results of the core design are in Tables S5.1 to S5.1d (Table S5.1d compares BRS), sample size in Tables S5.2 and S5.2b and Figures S2 and S3, measurement error in Table S5.3 and Figure S4, correlation and the data-generating process in Tables S5.4 to S5.4c, extension scenarios in Tables S5.5 and S5.5b, panels in Table S5.6 and Figure S5, sensitivity to q in Tables S5.7 and S5.7b, and bootstrap selection and reproducibility in Tables S5.8 and S5.9. Sections S5.10 to S5.13 report additional analyses (S5.13: Tables S5.13a to S5.13d). Values cited in the main text are in Tables S5.1 (main Table 2), S5.1c, S5.2, S5.2b, S5.4, S5.4c, S5.5, S5.6, S5.7b, S5.9, and S5.13a to S5.13d. Values are means; standard errors are Monte Carlo standard errors; the false-positive rate is the share of null data sets in which any term was reported.

**Table S5.0**

*Leakage of Consistency: Contribution of Cases Belonging to a Row to the Denominator of Its Consistency (Section 2.2)*

paper/leakage.R, S5_leakage.csv (the same 64 cells as core, 200 replications each).

| Distribution | No error | Reliability 0.8 |
| --- | --- | --- |
| Normal | 12.0% | 12.0% |
| Skewed | 12.1% | 10.8% |
| Uniform | 15.1% | 13.7% |
| Bimodal | 18.1% | 14.5% |

fsQCA consistency of rows in the true structure (no error): mean 0.86 with a central true boundary and 0.69 with an off-center true boundary.

**Table S5.1**

*Core Comparison (4 Distributions × N 300/1,000 × Error 0/0.5 × True Boundary 0/0.5; S1, S2, Null)*

| Method | Exact recovery (no error; SE) | Exact recovery (error; SE) | Correctness | Recall of true terms | Includes irrelevant condition | Balanced accuracy | False-positive rate (N = 300) | False-positive rate (N = 1,000) |
|---|---|---|---|---|---|---|---|---|
| SuF-QCA (q = 0.10) | 0.767 (0.005) | 0.426 (0.006) | 0.869 | 0.801 | 0.060 | 0.821 | 0.025 | 0.002 |
| SuF-QCA (q = 0.10, Step 4) | 0.501 (0.006) | 0.315 (0.006) | 0.712 | 0.655 | 0.047 | 0.807 | 0.025 | 0.002 |
| SuF-QCA (q = 0.05) | 0.769 (0.005) | 0.379 (0.006) | 0.848 | 0.781 | 0.073 | 0.801 | 0.023 | 0.001 |
| SuF-QCA (q = 0.05, Step 4) | 0.342 (0.006) | 0.231 (0.005) | 0.577 | 0.569 | 0.059 | 0.776 | 0.023 | 0.001 |
| SuF-QCA (q = 0.10, no test) | 0.747 (0.005) | 0.449 (0.006) | 0.812 | 0.826 | 0.115 | 0.821 | 0.261 | 0.002 |
| fsQCA | 0.249 (0.005) | 0.098 (0.004) | 0.241 | 0.249 | 0.259 | 0.663 | 0.044 | 0.001 |
| fsQCA (crossover at true boundary) | 0.356 (0.006) | 0.098 (0.004) | 0.291 | 0.304 | 0.284 | 0.712 | 0.046 | 0.001 |
| csQCA | 0.271 (0.006) | 0.008 (0.001) | 0.152 | 0.184 | 0.607 | 0.682 | 0.273 | 0.001 |
| CM-csQCA | 0.611 (0.006) | 0.034 (0.002) | 0.348 | 0.436 | 0.554 | 0.819 | 0.777 | 0.118 |
| SCA (by condition) | 0.000 (0.000) | 0.000 (0.000) | 0.628 | 0.250 | 0.029 | 0.636 | 0.141 | 0.104 |
| SCA (Bonferroni) | 0.000 (0.000) | 0.000 (0.000) | 0.592 | 0.250 | 0.005 | 0.635 | 0.022 | 0.017 |

**Table S5.1b**

*Exact Recovery by Distribution (Core)*

| Method | Error σx | Bimodal | Normal | Skewed | Uniform |
|---|---|---|---|---|---|
| SuF-QCA (q = 0.10) | 0 | 0.985 | 0.817 | 0.353 | 0.912 |
| SuF-QCA (q = 0.10) | 0.5 | 0.706 | 0.351 | 0.076 | 0.569 |
| fsQCA | 0 | 0.225 | 0.374 | 0.002 | 0.394 |
| fsQCA | 0.5 | 0.018 | 0.226 | 0.000 | 0.150 |
| csQCA | 0 | 0.404 | 0.323 | 0.000 | 0.355 |
| csQCA | 0.5 | 0.031 | 0.000 | 0.000 | 0.003 |
| CM-csQCA | 0 | 0.795 | 0.634 | 0.255 | 0.759 |
| CM-csQCA | 0.5 | 0.104 | 0.004 | 0.003 | 0.027 |
| SCA (by condition) | 0 | 0.000 | 0.000 | 0.000 | 0.000 |
| SCA (by condition) | 0.5 | 0.000 | 0.000 | 0.000 | 0.000 |

**Table S5.1c**

*Exact Recovery by Position of the True Threshold (Core)*

| Method | Error $\sigma x$ | Central true boundary | Off-center true boundary |
| --- | --- | --- | --- |
| SuF-QCA (q = 0.10) | 0 | 0.917 | 0.617 |
| SuF-QCA (q = 0.10) | 0.5 | 0.588 | 0.263 |
| fsQCA | 0 | 0.497 | 0.000 |
| fsQCA | 0.5 | 0.197 | 0.000 |
| csQCA | 0 | 0.541 | 0.000 |
| csQCA | 0.5 | 0.017 | 0.000 |
| CM-csQCA | 0 | 0.710 | 0.512 |
| CM-csQCA | 0.5 | 0.060 | 0.009 |
| SCA (by condition) | 0 | 0.000 | 0.000 |
| SCA (by condition) | 0.5 | 0.000 | 0.000 |

**Table S5.1d**

*Paired Comparison With BRS (Core Design, Replications 1 to 50, 4,800 Data Sets)*

| Method | Exact recovery (no error) | Exact recovery (error) | Correctness | Balanced accuracy | False-positive rate (N = 300) | False-positive rate (N = 1,000) |
| --- | --- | --- | --- | --- | --- | --- |
| SuF-QCA (q = 0.10) | .774 | .428 | .872 | .821 | .016 | .000 |
| SuF-QCA (q = 0.10, Step 4) | .512 | .323 | .720 | .807 | .016 | .000 |
| SuF-QCA (q = 0.10, no test) | .754 | .453 | .816 | .822 | .268 | .000 |
| fsQCA | .251 | .093 | .242 | .663 | .043 | .000 |
| CM-csQCA | .614 | .038 | .351 | .820 | .781 | .130 |
| BRS (binarized at 20th/40th/60th/80th percentiles) | .547 | .085 | .341 | .827 | 1.000 | 1.000 |

*Note.* Values for SuF-QCA and the other methods were re-aggregated from replications 1 to 50 of the main run (200 replications per cell) with the same evaluation functions as Table S5.1. BRS was applied to the same data generated with the same seeds (paper/brs_core.R; 4,800 tasks, no errors). Table S5.12 uses the same data sets with a separate random stream for the permutations, so its SuF-QCA values with the test differ slightly. BRS reaches a balanced accuracy similar to SuF-QCA but recovers the term structure less well, especially with measurement error. Because BRS has no step that tests for chance rules, it reported rules in every null data set. Exact recovery by distribution (mean over error levels) was .366, .386, .364, and .148 for BRS (bimodal, normal, uniform, skewed) and .869, .590, .724, and .221 for SuF-QCA. In 17.6% of BRS solutions, a rule contained an interval with a lower and an upper bound on the same condition, which is not a QCA literal. Seeds were confirmed to match across all 4,800 data sets. Files: paper_outputs/headline_core_brs.csv and raw_core_brs.csv.

## Table S5.2

*Exact Recovery by Sample Size (Normal Distribution; Columns Are N)*

| Method | Threshold position | Error $\sigma x$ | 100 | 300 | 1000 | 2000 |
|---|---|---|---|---|---|---|
| SuF-QCA (q = 0.10) | 0 | 0 | 0.670 | 0.993 | 1.000 | 1.000 |
| SuF-QCA (q = 0.10) | 0 | 0.5 | 0.128 | 0.410 | 0.645 | 0.698 |
| SuF-QCA (q = 0.10) | 0.5 | 0 | 0.228 | 0.450 | 0.825 | 0.983 |
| SuF-QCA (q = 0.10) | 0.5 | 0.5 | 0.015 | 0.087 | 0.263 | 0.357 |
| fsQCA | 0 | 0 | 0.297 | 0.655 | 0.840 | 0.973 |
| fsQCA | 0 | 0.5 | 0.095 | 0.340 | 0.562 | 0.623 |
| fsQCA | 0.5 | 0 | 0.000 | 0.000 | 0.000 | 0.000 |
| fsQCA | 0.5 | 0.5 | 0.000 | 0.000 | 0.000 | 0.000 |
| csQCA | 0 | 0 | 0.133 | 0.427 | 0.865 | 0.993 |
| csQCA | 0 | 0.5 | 0.000 | 0.000 | 0.000 | 0.000 |
| csQCA | 0.5 | 0 | 0.000 | 0.000 | 0.000 | 0.000 |
| csQCA | 0.5 | 0.5 | 0.000 | 0.000 | 0.000 | 0.000 |
| CM-csQCA | 0 | 0 | 0.357 | 0.505 | 0.855 | 0.953 |
| CM-csQCA | 0 | 0.5 | 0.012 | 0.002 | 0.007 | 0.007 |
| CM-csQCA | 0.5 | 0 | 0.180 | 0.390 | 0.785 | 0.953 |
| CM-csQCA | 0.5 | 0.5 | 0.005 | 0.002 | 0.002 | 0.002 |
| SCA (by condition) | 0 | 0 | 0.000 | 0.000 | 0.000 | 0.000 |
| SCA (by condition) | 0 | 0.5 | 0.000 | 0.000 | 0.000 | 0.000 |
| SCA (by condition) | 0.5 | 0 | 0.000 | 0.000 | 0.000 | 0.000 |
| SCA (by condition) | 0.5 | 0.5 | 0.000 | 0.000 | 0.000 | 0.000 |

## Table S5.2b

*False-Positive Rate by Sample Size (Normal Distribution; Columns Are N)*

| Method | Threshold position | 100 | 300 | 1000 | 2000 |
|---|---|---|---|---|---|
| SuF-QCA (q = 0.10) | 0 | 0.018 | 0.042 | 0.002 | 0.000 |
| SuF-QCA (q = 0.10) | 0.5 | 0.012 | 0.020 | 0.000 | 0.000 |
| fsQCA | 0 | 0.580 | 0.258 | 0.007 | 0.000 |
| fsQCA | 0.5 | 0.002 | 0.000 | 0.000 | 0.000 |
| csQCA | 0 | 0.948 | 0.545 | 0.002 | 0.000 |
| csQCA | 0.5 | 0.618 | 0.092 | 0.000 | 0.000 |
| CM-csQCA | 0 | 0.998 | 0.890 | 0.165 | 0.010 |
| CM-csQCA | 0.5 | 0.958 | 0.730 | 0.115 | 0.005 |
| SCA (by condition) | 0 | 0.307 | 0.235 | 0.150 | 0.117 |
| SCA (by condition) | 0.5 | 0.220 | 0.150 | 0.102 | 0.072 |

**Figure S2**

*Exact Recovery by Sample Size (Normal Distribution)*

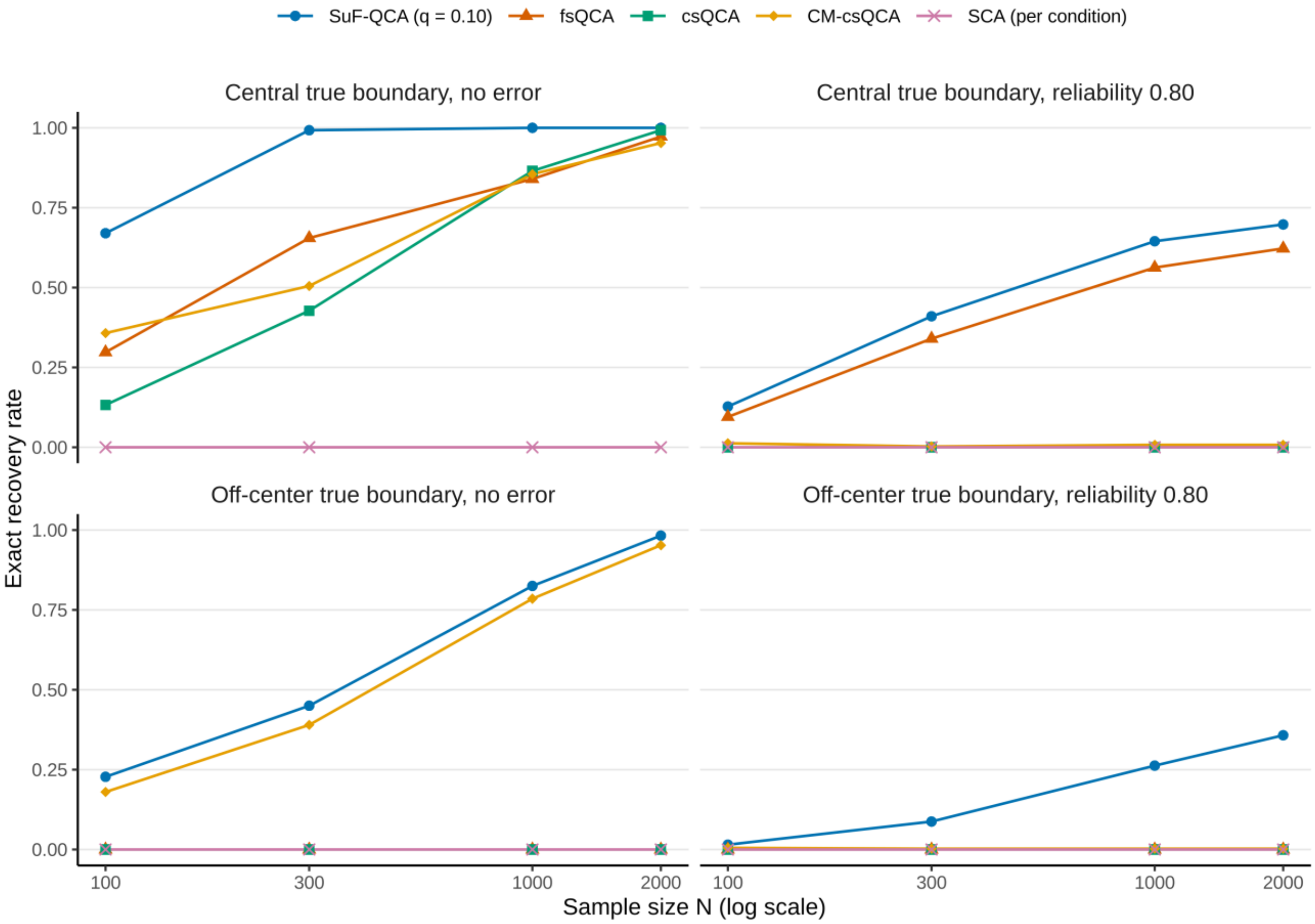

*Note.* 200 replications per cell. With error: reliability 0.80 (error SD 0.5). Source: Table S5.2.

**Figure S3**

*False-Positive Rate by Sample Size (Normal Distribution, Null Data)*

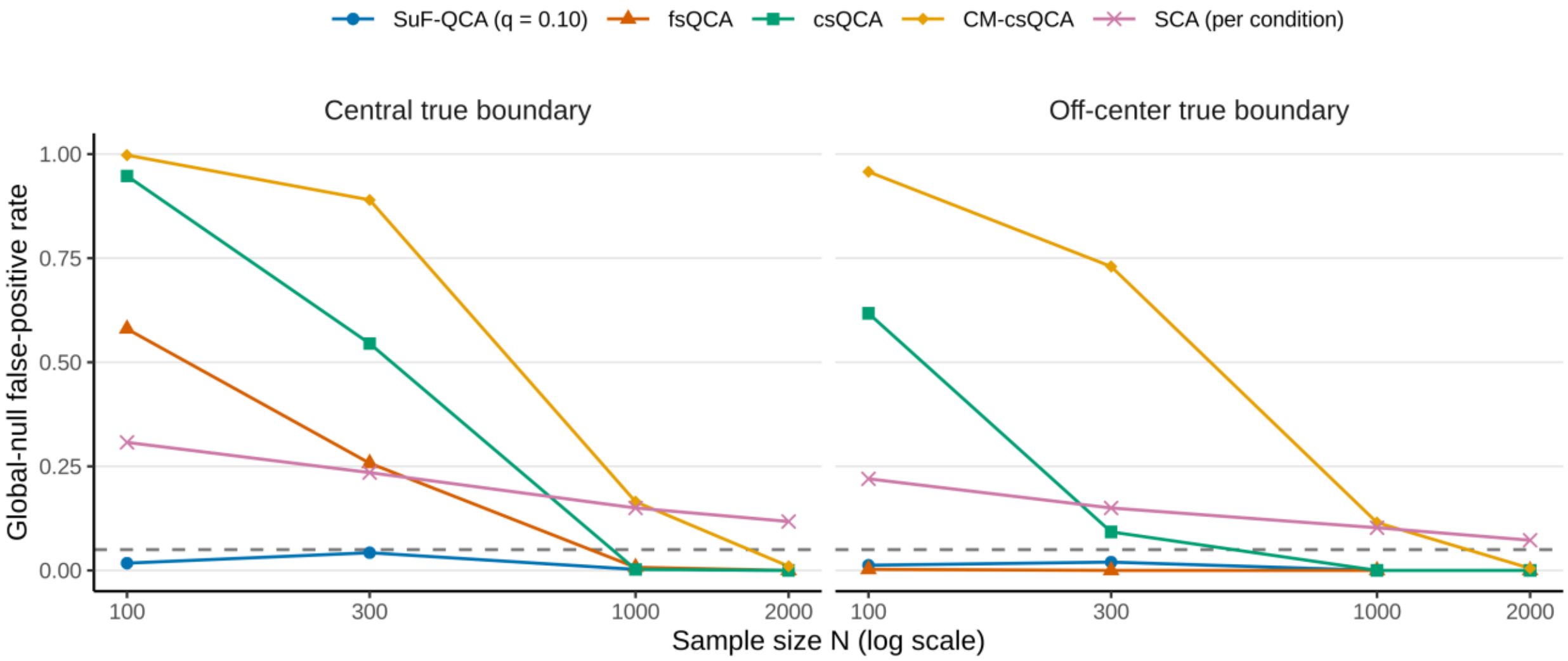

*Note.* The dashed line is the nominal level .05. 200 replications per cell. Source: Table S5.2b.

**Table S5.3**

*Exact Recovery by Measurement Error (Normal and Skewed, N = 500, True Boundary 0.5; Reliability 1, 0.94, 0.80, 0.64, 0.50)*

| Method | $\sigma x = 0$ | $\sigma x = 0.25$ | $\sigma x = 0.5$ | $\sigma x = 0.75$ | $\sigma x = 1$ | False-positive rate |
| --- | --- | --- | --- | --- | --- | --- |
| SuF-QCA (q = 0.10) | 0.235 | 0.196 | 0.094 | 0.046 | 0.018 | 0.008 |
| SuF-QCA (q = 0.05) | 0.349 | 0.240 | 0.060 | 0.011 | 0.001 | 0.000 |
| fsQCA | 0.000 | 0.000 | 0.000 | 0.000 | 0.000 | 0.000 |
| csQCA | 0.000 | 0.000 | 0.000 | 0.000 | 0.000 | 0.002 |
| CM-csQCA | 0.301 | 0.058 | 0.004 | 0.000 | 0.000 | 0.341 |
| SCA (by condition) | 0.000 | 0.000 | 0.000 | 0.000 | 0.000 | 0.168 |

**Figure S4**

*Exact Recovery by Measurement Error*

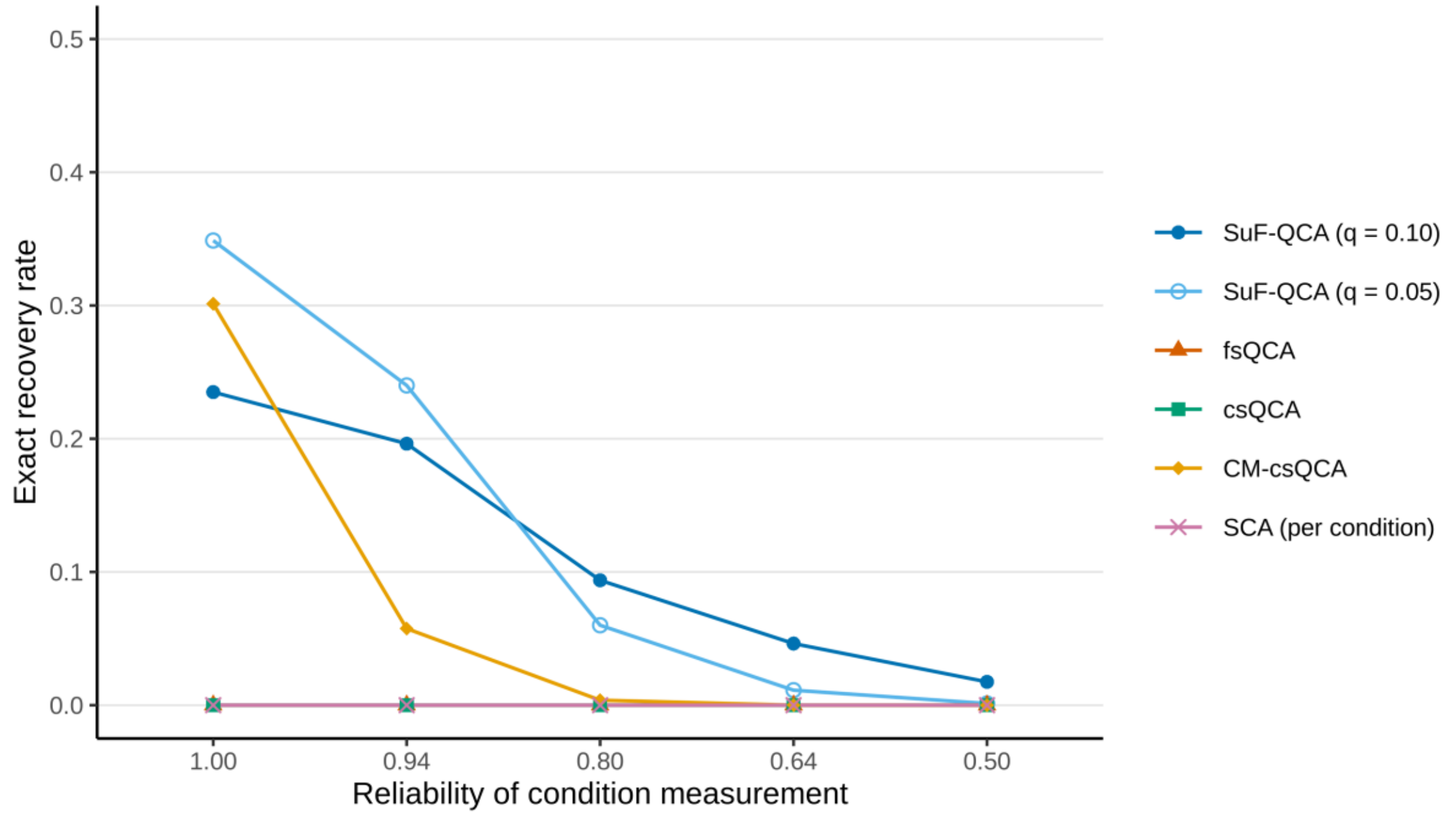

*Note.* Normal and skewed distributions, N = 500, off-center true boundary. 200 replications per cell. Source: Table S5.3.

**Table S5.4**

*Exact Recovery by Correlation and Data-Generating Process (N = 500, Normal; Averaged Over Error and Threshold Position; Slope 1 = Graded)*

| Slope | Correlation | SuF-QCA (q = 0.10) | fsQCA | csQCA | CM-csQCA | SCA (by condition) |
| --- | --- | --- | --- | --- | --- | --- |
| 4 | 0 | 0.551 | 0.288 | 0.172 | 0.361 | 0.000 |
| 4 | 0.3 | 0.478 | 0.112 | 0.107 | 0.334 | 0.000 |
| 4 | 0.55 | 0.331 | 0.006 | 0.074 | 0.294 | 0.000 |
| 4 | 0.7 | 0.203 | 0.001 | 0.063 | 0.224 | 0.000 |
| 2 | 0 | 0.514 | 0.389 | 0.058 | 0.166 | 0.000 |
| 2 | 0.3 | 0.439 | 0.209 | 0.038 | 0.151 | 0.000 |
| 2 | 0.55 | 0.290 | 0.064 | 0.014 | 0.109 | 0.000 |
| 2 | 0.7 | 0.142 | 0.016 | 0.009 | 0.070 | 0.000 |
| 1 | 0 | 0.372 | 0.412 | 0.001 | 0.014 | 0.000 |
| 1 | 0.3 | 0.273 | 0.273 | 0.001 | 0.016 | 0.000 |
| 1 | 0.55 | 0.135 | 0.152 | 0.000 | 0.013 | 0.000 |
| 1 | 0.7 | 0.046 | 0.063 | 0.000 | 0.004 | 0.000 |

**Table S5.4b**

*Correctness by Correlation and Data-Generating Process*

| Slope | Correlation | SuF-QCA (q = 0.10) | fsQCA | csQCA | CM-csQCA | SCA (by condition) |
|---|---|---|---|---|---|---|
| 4 | 0 | 0.805 | 0.299 | 0.176 | 0.393 | 0.637 |
| 4 | 0.3 | 0.782 | 0.151 | 0.111 | 0.378 | 0.554 |
| 4 | 0.55 | 0.713 | 0.032 | 0.082 | 0.363 | 0.208 |
| 4 | 0.7 | 0.598 | 0.012 | 0.082 | 0.302 | 0.047 |
| 2 | 0 | 0.804 | 0.399 | 0.064 | 0.191 | 0.666 |
| 2 | 0.3 | 0.783 | 0.239 | 0.049 | 0.196 | 0.558 |
| 2 | 0.55 | 0.729 | 0.106 | 0.025 | 0.171 | 0.171 |
| 2 | 0.7 | 0.574 | 0.049 | 0.021 | 0.153 | 0.028 |
| 1 | 0 | 0.779 | 0.453 | 0.006 | 0.028 | 0.789 |
| 1 | 0.3 | 0.760 | 0.287 | 0.006 | 0.036 | 0.449 |
| 1 | 0.55 | 0.697 | 0.177 | 0.002 | 0.048 | 0.048 |
| 1 | 0.7 | 0.597 | 0.104 | 0.002 | 0.045 | 0.008 |

**Table S5.4c**

*False-Positive Rate by Correlation and Data-Generating Process (N = 500)*

| Slope | Correlation | SuF-QCA (q = 0.10) | SuF-QCA (q = 0.10, no test) | fsQCA | csQCA | CM-csQCA | SCA (by condition) |
|---|---|---|---|---|---|---|---|
| 4 | 0 | 0.009 | 0.151 | 0.042 | 0.072 | 0.583 | 0.163 |
| 4 | 0.3 | 0.021 | 0.163 | 0.054 | 0.150 | 0.609 | 0.169 |
| 4 | 0.55 | 0.020 | 0.189 | 0.064 | 0.271 | 0.569 | 0.152 |
| 4 | 0.7 | 0.029 | 0.222 | 0.062 | 0.359 | 0.579 | 0.140 |
| 2 | 0 | 0.014 | 0.176 | 0.209 | 0.080 | 0.539 | 0.198 |
| 2 | 0.3 | 0.021 | 0.184 | 0.212 | 0.169 | 0.574 | 0.150 |
| 2 | 0.55 | 0.020 | 0.191 | 0.266 | 0.311 | 0.624 | 0.141 |
| 2 | 0.7 | 0.021 | 0.207 | 0.274 | 0.356 | 0.601 | 0.139 |
| 1 | 0 | 0.024 | 0.186 | 0.351 | 0.070 | 0.578 | 0.265 |
| 1 | 0.3 | 0.016 | 0.179 | 0.372 | 0.144 | 0.614 | 0.276 |
| 1 | 0.55 | 0.020 | 0.210 | 0.411 | 0.325 | 0.611 | 0.241 |
| 1 | 0.7 | 0.018 | 0.216 | 0.388 | 0.394 | 0.618 | 0.252 |

**Table S5.5**

*Exact Recovery in Extension Scenarios (N = 500, Normal, True Boundary 0.5; Mean Over Error 0/0.5)*

| Scenario | SuF-QCA (q = 0.10) | SuF-QCA (q = 0.10, Step 4) | fsQCA | csQCA | CM-csQCA | SCA (by condition) |
|---|---|---|---|---|---|---|
| Base | 0.312 | 0.246 | 0.000 | 0.000 | 0.334 | 0.000 |
| Graded process | 0.254 | 0.226 | 0.000 | 0.000 | 0.068 | 0.000 |
| Thresholds differ by condition | 0.555 | 0.292 | 0.030 | 0.000 | 0.370 | 0.000 |
| 6 conditions | 0.286 | 0.239 | 0.000 | 0.000 | 0.250 | 0.000 |
| 8 conditions | 0.184 | 0.185 | 0.000 | 0.000 | 0.099 | 0.000 |
| 5-point Likert | 0.200 | 0.210 | 0.000 | 0.032 | 0.050 | 0.000 |
| 7-point Likert | 0.259 | 0.270 | 0.000 | 0.000 | 0.029 | 0.000 |
| Limited diversity | 0.234 | 0.222 | 0.000 | 0.000 | 0.285 | 0.000 |
| Correlation 0.3 | 0.300 | 0.206 | 0.000 | 0.000 | 0.296 | 0.000 |
| Correlation 0.6 | 0.106 | 0.079 | 0.000 | 0.000 | 0.210 | 0.000 |
| S3 (directions differ across terms) | 0.015 | 0.028 | 0.000 | 0.000 | 0.278 | 0.000 |
| Outcome noise 0.2 | 0.290 | 0.233 | 0.000 | 0.000 | 0.094 | 0.000 |

*Note.* With Likert scales, the median used as the fsQCA crossover is itself an observed value, so many cases have a membership of exactly 0.5 (about 84% of cases with 5-point and 72% with 7-point scales have 0.5 on at least one condition). Cases with membership 0.5 belong to no truth table row (as in the QCA package), and the fsQCA values include this treatment. With the off-center thresholds of this setting, however, fsQCA’s exact recovery is 0% to 3% even with continuous conditions, so the conclusion of the comparison does not change.

**Table S5.5b**

*False-Positive Rate in Extension Scenarios*

| Scenario | SuF-QCA (q = 0.10) | fsQCA | csQCA | CM-csQCA | SCA (by condition) |
|---|---|---|---|---|---|
| Base | 0.018 | 0.000 | 0.005 | 0.470 | 0.102 |
| Graded process | 0.018 | 0.000 | 0.012 | 0.532 | 0.152 |
| Thresholds differ by condition | 0.045 | 0.035 | 0.128 | 0.657 | 0.152 |
| 6 conditions | 0.018 | 0.000 | 0.255 | 0.713 | 0.180 |
| 8 conditions | 0.015 | 0.000 | 0.228 | 0.540 | 0.188 |
| 5-point Likert | 0.000 | 0.000 | 0.048 | 0.295 | 0.000 |
| 7-point Likert | 0.000 | 0.000 | 0.065 | 0.323 | 0.000 |
| Limited diversity | 0.015 | 0.000 | 0.005 | 0.455 | 0.120 |
| Correlation 0.3 | 0.005 | 0.000 | 0.012 | 0.520 | 0.140 |
| Correlation 0.6 | 0.015 | 0.000 | 0.065 | 0.500 | 0.107 |
| Outcome noise 0.2 | 0.015 | 0.000 | 0.012 | 0.495 | 0.105 |

**Table S5.6**

*Panel Structure (60 Units × 10 Periods; Ordinary, Within-Year, and Unit-Level Permutation)*

| Method | Exact recovery (ICC 0) | Exact recovery (ICC 0.5) | Exact recovery (ICC 0.8) | False-positive rate (ICC 0) | False-positive rate (ICC 0.5) | False-positive rate (ICC 0.8) |
|---|---|---|---|---|---|---|
| SuF-QCA (ordinary permutation) | 0.705 | 0.686 | 0.532 | 0.015 | 0.042 | 0.365 |
| SuF-QCA (within-year permutation) | 0.709 | 0.692 | 0.534 | 0.012 | 0.045 | 0.357 |
| SuF-QCA (unit-level permutation) | 0.427 | 0.434 | 0.393 | 0.018 | 0.025 | 0.050 |
| fsQCA | 0.002 | 0.031 | 0.034 | 0.000 | 0.012 | 0.048 |
| csQCA | 0.000 | 0.004 | 0.001 | 0.007 | 0.010 | 0.177 |
| CM-csQCA | 0.383 | 0.393 | 0.338 | 0.410 | 0.448 | 0.623 |
| SCA (by condition) | 0.000 | 0.000 | 0.000 | 0.163 | 0.175 | 0.323 |

**Figure S5**

*Exact Recovery (Left) and False-Positive Rate (Right) in Panels*

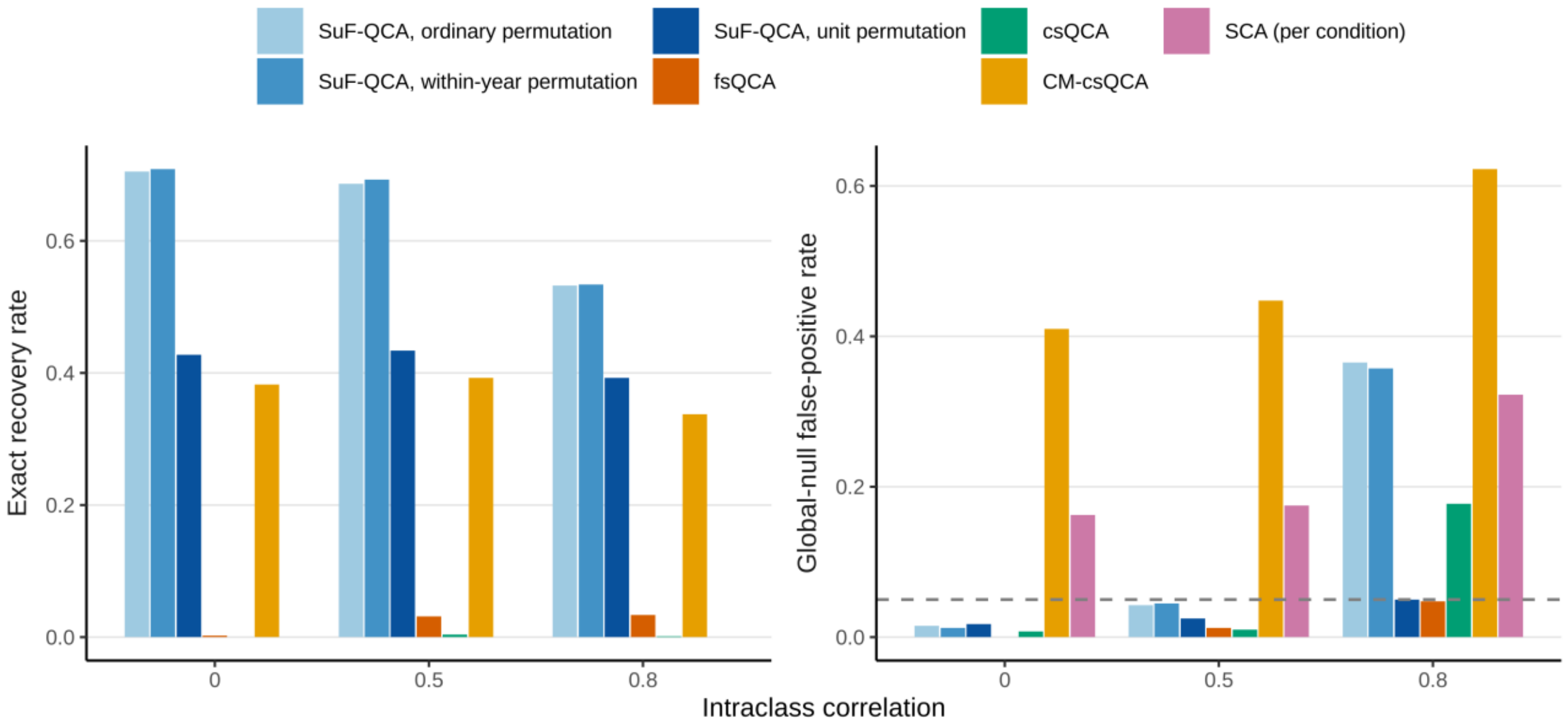

*Note.* 60 units × 10 periods. The dashed line is the nominal level .05. Source: Table S5.6.

## Table S5.7

*Sensitivity to q: Exact Recovery (Normal and Skewed, True Boundary 0.5, N 300/1,000; Columns Are q)*

| Setting | Error $\sigma x$ | 0.025 | 0.05 | 0.1 | 0.15 | 0.2 |
|---|---|---|---|---|---|---|
| No test | 0 | 0.335 | 0.339 | 0.315 | 0.259 | 0.171 |
| Step 4 ($tt_q = q$) | 0 | 0.104 | 0.039 | 0.028 | 0.019 | 0.021 |
| Step 4 ($tt_q = 2q$) | 0 | 0.166 | 0.200 | 0.263 | 0.247 | 0.212 |
| Step 4 ($tt_q = 3q$) | 0 | 0.262 | 0.301 | 0.318 | 0.244 | 0.188 |
| With test | 0 | 0.356 | 0.358 | 0.336 | 0.282 | 0.196 |
| No test | 0.5 | 0.035 | 0.073 | 0.095 | 0.108 | 0.100 |
| Step 4 ($tt_q = q$) | 0.5 | 0.025 | 0.031 | 0.023 | 0.013 | 0.005 |
| Step 4 ($tt_q = 2q$) | 0.5 | 0.026 | 0.064 | 0.082 | 0.071 | 0.080 |
| Step 4 ($tt_q = 3q$) | 0.5 | 0.026 | 0.062 | 0.076 | 0.039 | 0.037 |
| With test | 0.5 | 0.029 | 0.069 | 0.091 | 0.084 | 0.104 |

## Table S5.7b

*Sensitivity to q: False-Positive Rate (N = 300; Columns Are q)*

| Setting | 0.025 | 0.05 | 0.1 | 0.15 | 0.2 |
|---|---|---|---|---|---|
| No test | 0.034 | 0.034 | 0.034 | 0.042 | 0.324 |
| Step 4 ($tt_q = q$) | 0.012 | 0.012 | 0.015 | 0.012 | 0.025 |
| Step 4 ($tt_q = 2q$) | 0.012 | 0.012 | 0.015 | 0.012 | 0.025 |
| Step 4 ($tt_q = 3q$) | 0.012 | 0.012 | 0.015 | 0.012 | 0.025 |
| With test | 0.012 | 0.012 | 0.015 | 0.012 | 0.025 |

## Table S5.8

*Term Selection by Bootstrap (Step 5)*

| Method | Exact recovery (no error) | Exact recovery (error) | Correctness | False-positive rate (N = 300) |
|---|---|---|---|---|
| SuF-QCA (q = 0.10) | 0.631 | 0.201 | 0.776 | 0.020 |
| SuF-QCA (terms selected in ≥ 50% of 30 bootstrap resamples) | 0.696 | 0.201 | 0.879 | 0.007 |

## Table S5.9

*Bootstrap Reproducibility of Terms (20 Resamples; Means Over Nonempty Solutions)*

| Method | Term reproducibility (no error) | Term reproducibility (error) | Empty solutions | Exact recovery |
|---|---|---|---|---|
| SuF-QCA (q = 0.10) | 0.837 | 0.812 | 0.047 | 0.224 |
| SuF-QCA (q = 0.10, Step 4) | 0.630 | 0.702 | 0.049 | 0.176 |
| SuF-QCA (q = 0.10, no test) | 0.824 | 0.798 | 0.044 | 0.212 |
| fsQCA | 0.256 | 0.224 | 0.967 | 0.000 |
| csQCA | 0.343 | 0.349 | 0.619 | 0.000 |
| CM-csQCA | 0.373 | 0.121 | 0.066 | 0.150 |
| SCA (by condition) | 0.918 | 0.909 | 0.206 | 0.000 |

## S5.10 Accuracy of the Thresholds and the Stopping Rule

Exact recovery measures agreement of terms, not the accuracy of threshold positions. Using the core design with the random seeds of replications 1 to 50, we compared the estimated threshold of each true term with a population threshold (Table S5.10a) and compared two stopping rules (Table S5.10b). The population threshold was obtained by applying the sample definition (ranks, $n_{min}$ = 2% of N, stop at the first violation) to a sample of 200,000 cases from the same data-generating process; it is the quantity that SuF-QCA estimates for the observed, error-prone conditions. This analysis, S5.11, and S5.12 were run in the same environment as the main simulation (R 4.6.1), and all methods compared within each section were applied to the same data. Reproduction: task frontier of sufqca_replication.R and paper/summarise_frontier.py.

**Table S5.10a**

*Accuracy of Thresholds for True Terms (First-Violation Rule, q = 0.10)*

| Error | N | Threshold found | Rank threshold error | Raw-scale threshold error | Jaccard | Out-of-sample exception rate | Exception rate ≤ 0.12 | Out-of-sample coverage |
|---|---|---|---|---|---|---|---|---|
| None | 300 | 94% | 0.027 | 0.08 | 0.89 | 0.098 | 73% | 0.50 |
| None | 1,000 | 96% | 0.014 | 0.04 | 0.93 | 0.099 | 80% | 0.49 |
| $\sigma = 0.5$ | 300 | 74% | 0.052 | 0.18 | 0.77 | 0.101 | 68% | 0.37 |
| $\sigma = 0.5$ | 1,000 | 80% | 0.031 | 0.11 | 0.84 | 0.100 | 75% | 0.36 |

*Note.* True terms of S1 and S2 in the core design (two per structure), averaged over 4 distributions × 2 positions of the true boundary. The threshold estimate of each true term was evaluated whether or not the term was selected. Rank threshold error is in quantile units, raw-scale error in SDs of the latent variable. The Jaccard coefficient compares the region estimated in the sample with the region defined by the population threshold. New samples have 5,000 cases. Source: paper_outputs_v2/S5_frontier_first.csv.

**Table S5.10b**

*Comparison of Stopping Rules (True Terms, Averaged Over N)*

| Rule | Measurement error | Threshold found | Raw-scale threshold error | Jaccard | Out-of-sample exception rate | Exception rate ≤ 0.12 |
|---|---|---|---|---|---|---|
| Stop at first violation (this article) | None | 95% | 0.06 | 0.91 | 0.099 | 77% |
| Stop at first violation (this article) | Yes | 77% | 0.14 | 0.80 | 0.100 | 72% |
| Largest region with exception rate ≤ q | None | 95% | 0.06 | 0.91 | 0.101 | 75% |
| Largest region with exception rate ≤ q | Yes | 80% | 0.13 | 0.82 | 0.111 | 64% |

*Note.* Each rule is compared with its own population threshold. Source: paper_outputs_v2/S5_frontier_rules.csv.

**Results.** Without measurement error, raw-scale thresholds deviated by 0.04 to 0.08 SD of the latent variable, with Jaccard coefficients of 0.89 to 0.93. With error, the deviation grew to 0.11 to 0.18 SD and the Jaccard coefficient fell to 0.77 to 0.84, and thresholds were found less often (74% to 80%). The out-of-sample exception rate averaged about 0.10 in every setting, close to q, but individual data sets often exceeded q (above 0.12 in 20% to 32%). Thresholds are estimates subject to sampling variation and should be reported with bootstrap selection rates and threshold distributions. The max-region rule found thresholds slightly more often and had slightly higher Jaccard coefficients with error, but a higher out-of-sample exception rate (0.111 vs. 0.100) and a lower share at or below 0.12 (64% vs. 72%). The first-violation rule keeps the tolerated exception share better in new data (S2.7).

## S5.11 CM-csQCA With a Permutation Test That Includes the Threshold Search

The high false-positive rate of CM-csQCA (Table S5.1) reflects the absence of a test for its cut-point search. Following the logic of the SuF-QCA max-T test, we added to CM-csQCA a permutation test that includes the cut-point search and compared it on the same data (Table S5.11).

**Table S5.11**

*Comparison With CM-csQCA Plus a Search-Inclusive Permutation Test (Core Design)*

| Method | Exact recovery (no error) | Exact recovery (error) | Correctness | False-positive rate ($N = 300$) | False-positive rate ($N = 1{,}000$) | Out-of-sample exception rate of solution |
| --- | --- | --- | --- | --- | --- | --- |
| SuF-QCA ($q = 0.10$) | 0.776 | 0.425 | 0.873 | 0.021 | 0.000 | 0.119 |
| CM-csQCA (with search-inclusive test) | 0.614 | 0.038 | 0.351 | 0.046 | 0.046 | 0.145 |
| CM-csQCA (no test) | 0.614 | 0.038 | 0.351 | 0.781 | 0.130 | — |

*Note.* Same data as the core design (same replications as Tables S5.10a and S5.10b). The test statistic is the number of positive cases covered by the solution; for each permutation of the outcome, the cut-point search and csQCA are rerun to form the null distribution ($B = 100$), and the whole solution is accepted or rejected by the corrected p value. The out-of-sample exception rate is the share of new cases in the union of the reported terms that do not show the outcome (data sets with empty solutions excluded). Source: paper_outputs_v2/S5_cm_perm.csv.

**Results.** With the test, CM-csQCA’s false-positive rate fell from 78.1% to 4.6% at $N = 300$ and from 13.0% to 4.6% at $N = 1{,}000$, close to SuF-QCA (2.1%, 0%). In data with a true structure, however, the test passed nearly all solutions, so exact recovery (61.4% without and 3.8% with error) and correctness (.351) were unchanged; the corresponding values for SuF-QCA were 77.6%, 42.5%, and .873. The out-of-sample exception rate was 0.145 against 0.119 for SuF-QCA. Control of chance findings comes from the test, but the difference in structure recovery arises from SuF-QCA’s design of estimating thresholds term by term.

## S5.12 Threshold Estimation Versus the Test: fsQCA With a Permutation Test

To separate the contribution of threshold estimation from that of the permutation test, we crossed the two in a $2 \times 2$ comparison on the core design (Table S5.12; 50 replications; all four methods applied to the same data). fsQCA with a permutation test builds on Braumoeller (2015), who tests truth table rows against permuted outcomes, but extends the test to the whole procedure: for each of $B = 100$ permutations of the outcome, the whole fsQCA procedure (percentile anchors, truth table, minimization) is rerun, and the solution is kept only if its statistic exceeds the critical value under the corrected p-value rule. The statistic is the number of positive cases covered by the solution minus its expectation under independence (covered cases × share of positives). We used this excess rather than the plain count used in S5.11 because fsQCA sometimes returns a tautological solution (all cases covered) in permuted data, which would inflate the null distribution of the plain count.

**Table S5.12**

*Threshold Estimation × Permutation Test (Core Design, 50 Replications)*

| Method | Estimates thresholds | Tested | Exact recovery (no error) | Exact recovery (error) | Correct | False-positive rate (N = 300) | False-positive rate (N = 1,000) | Balanced accuracy |
|---|---|---|---|---|---|---|---|---|
| fsQCA | No | No | 0.251 | 0.093 | 0.242 | 0.043 | 0.000 | 0.663 |
| fsQCA + test | No | Yes | 0.251 | 0.093 | 0.242 | 0.004 | 0.000 | 0.663 |
| SuF-QCA, no test | Yes | No | 0.754 | 0.453 | 0.816 | 0.268 | 0.000 | 0.822 |
| SuF-QCA | Yes | Yes | 0.774 | 0.427 | 0.873 | 0.020 | 0.000 | 0.821 |

*Note.* Source: paper_outputs_v2/S5_fsqca_perm.csv; task fsperm of sufqca_replication.R and paper/summarise_fsperm.py. The data sets are those of replications 1 to 50 of the core design (same seeds as Table S5.1d), but the permutations are drawn from a separate random stream (seed + 2); the results without a test are therefore identical to Table S5.1d, and those with the test differ slightly (SuF-QCA false-positive rate at $N = 300$: .020 vs. .016, i.e., 16 vs. 13 of 800 null data sets).

**Results.** The two components do different work. The test lowered false-positive rates for both procedures (fsQCA 4.3% to 0.4%; SuF-QCA 26.8% to 2.0% at $N = 300$) but left the structure that each recovers almost unchanged: for fsQCA, the test rejected no solution in data with a true structure, so exact recovery stayed at 25.1% and 9.3%. Moving from fsQCA to SuF-QCA raised exact recovery (25.1% to 75.4% without error and 9.3% to 45.3% with error) and balanced accuracy (.663 to .822), but without the test it also produced many chance terms in small samples. Only the combination achieved both high recovery and low false-positive rates. With the test, SuF-QCA recovered slightly fewer structures with measurement error (42.7% vs. 45.3%) but was more often correct (.873 vs. .816), because the test removes extra terms. Because fsQCA and SuF-QCA are tested with different statistics, the comparison separates the contribution of threshold estimation only approximately.

## S5.13 Rank Alignment Within Terms and q = 0.20

Two further questions were examined after the main run, on the author’s computer (blocks ext3_tau0, ext3_align, and core_q20 of task sim; 200 replications per cell; 0 errors). Tables S5.13a to S5.13d report the results.

**Structure S3 by boundary configuration.** $S3 = A·B·{\sim}C + {\sim}A·D$ was recovered in only 1.5% of the data sets in the extension block (Table S5.5), where all true boundaries lay 0.5 SD above the center. The true region of $A·B·{\sim}C$ then contains cases above the 69th percentile of A and B but below the 69th percentile of C, so its literals lie at different ranks, which the common rank threshold cannot represent. We added three configurations (normal, $N = 500$): central boundaries (all 0), off-center boundaries at matching ranks with a wide region of $A·B·{\sim}C$ ($A, B, C, D = −0.5, −0.5, 0.5, 0.5$), and matching ranks with a narrow region ($0.5, 0.5, −0.5, −0.5$; about 3% of cases satisfy $A·B·{\sim}C$). $B·{\sim}C·D$ is the consensus of $A·B·{\sim}C$ and ${\sim}A·D$ on A, so it follows from the Boolean structure and is logically correct but redundant. $B·D$ does not follow from it. The correctness measure counts both as errors because neither is a subterm of a true term; Table S5.13b reports them separately.

**Table S5.13a**

*Exact Recovery of* $S3 = A·B·{\sim}C + {\sim}A·D$ *by Boundary Configuration (Normal,* $N = 500$*, 200 Replications)*

| Configuration | Error SD | SuF-QCA | SuF-QCA, Step 4 | fsQCA | fsQCA, true crossover | CM-csQCA | csQCA |
|---|---|---|---|---|---|---|---|
| Central | 0 | .970 | .940 | .005 | .000 | .585 | .440 |
| Central | 0.5 | .335 | .040 | .000 | .000 | .005 | .000 |
| Aligned, wide | 0 | 1.000 | .825 | .000 | .080 | .750 | .000 |
| Aligned, wide | 0.5 | .435 | .080 | .000 | .005 | .005 | .000 |
| Aligned, narrow | 0 | .340 | .375 | .000 | .285 | .670 | .000 |
| Aligned, narrow | 0.5 | .010 | .000 | .000 | .180 | .020 | .000 |
| Misaligned (Table S5.5) | 0 | .020 | .050 | .000 | .000 | .555 | .000 |
| Misaligned (Table S5.5) | 0.5 | .010 | .005 | .000 | .000 | .000 | .000 |

*Note.* SuF-QCA with $q = 0.10$ and the Step 3 test. Central: all true boundaries at 0. Aligned, wide: $(A, B, C, D) = (−0.5, −0.5, 0.5, 0.5)$. Aligned, narrow: $(0.5, 0.5, −0.5, −0.5)$. Misaligned: all at 0.5 (extension block). Source: paper_outputs_v2/S5_extra_S3.csv (summarise_extra.R).

**Table S5.13b**

*Terms Found and Added by SuF-QCA for S3 (Shares of Replications)*

| Configuration | Error SD | A·B·~C found | ~A·D found | B·~C·D (implied) | B·D | Other extra terms |
|---|---|---|---|---|---|---|
| Central | 0 | 1.000 | 1.000 | .030 | .000 | .000 |
| Central | 0.5 | .530 | .905 | .330 | .030 | .255 |
| Aligned, wide | 0 | 1.000 | 1.000 | .000 | .000 | .000 |
| Aligned, wide | 0.5 | .980 | .575 | .180 | .015 | .145 |
| Aligned, narrow | 0 | .340 | 1.000 | .185 | .000 | .075 |
| Aligned, narrow | 0.5 | .010 | .995 | .015 | .005 | .015 |
| Misaligned (Table S5.5) | 0 | .800 | .885 | .135 | .460 | .950 |
| Misaligned (Table S5.5) | 0.5 | .175 | .705 | .095 | .330 | .820 |

*Note.* “Other extra terms” are terms other than A·B·~C, ~A·D, and B·~C·D. Source: as Table S5.13a.

**Results.** With central boundaries or matching ranks and a wide region, SuF-QCA recovered S3 in 97% to 100% of the data sets without measurement error. A condition that appears plain in one term and negated in another is therefore not in itself the obstacle. Recovery failed when the literals of a term lay at different ranks (2%), mainly because extra terms entered (95%), including B·D (46%). It also failed when the ranks matched but the region of A·B·~C was very small (34%), mainly because that term was missed. Region size alone does not explain the off-center failure: the region of A·B·~C in the narrow configuration is smaller than in the off-center one, yet recovery was 34% against 2%. For comparison, in the same central setting (correlation block, $\rho = 0$, slope 4), S1 and S2 were recovered in 100% of the data sets without error and in 83.5% and 21.0% with error; off-center (Table S5.5), the values were 29.0% and 55.5% without error and 27.5% and 13.0% with error (paper_outputs_v2/S5_extra_S1S2.csv). With measurement error, S3 (33.5% central) therefore lies between S1 and S2. CM-csQCA recovered S3 in 56% to 75% of the data sets without error in all four configurations but almost never with error.

**Core design at q = 0.20.** The value $q = 0.20$ corresponds nominally to the .80 consistency benchmark used for fsQCA, although crisp and fuzzy consistency are computed differently. We reran SuF-QCA with $q = 0.20$ on the same data sets as Table S5.1 (same seeds). Step 4 uses $tt_q = 2q = .40$ by default, so the main comparison uses the terms of Steps 2 and 3.

**Table S5.13c**

*Core Design at q = 0.20 and q = 0.10 (Same Data Sets, 200 Replications per Cell)*

| Method | Exact recovery (no error) | Exact recovery (error) | Correctness | False-positive rate (N = 300) | False-positive rate (N = 1,000) |
| --- | --- | --- | --- | --- | --- |
| SuF-QCA (q = 0.10) | .767 | .426 | .869 | .025 | .002 |
| SuF-QCA (q = 0.10, Step 4) | .501 | .315 | .712 | .025 | .002 |
| SuF-QCA (q = 0.10, no test) | .747 | .449 | .812 | .261 | .002 |
| SuF-QCA (q = 0.20) | .662 | .506 | .892 | .026 | .016 |
| SuF-QCA (q = 0.20, Step 4) | .557 | .422 | .852 | .026 | .016 |
| SuF-QCA (q = 0.20, no test) | .628 | .489 | .800 | .741 | .048 |
| fsQCA (consistency .80) | .249 | .098 | .241 | .044 | .001 |

**Table S5.13d**

*Exact Recovery in the Core Design by Position of the True Boundary*

| Method | Central, no error | Central, error | Off-center, no error | Off-center, error |
| --- | --- | --- | --- | --- |
| SuF-QCA (q = 0.10) | .917 | .588 | .617 | .263 |
| SuF-QCA (q = 0.20) | .821 | .648 | .502 | .364 |
| SuF-QCA (q = 0.20, Step 4) | .624 | .510 | .489 | .333 |
| fsQCA (consistency .80) | .497 | .197 | .000 | .000 |

*Note.* Central and off-center: $\tau = 0$ and 0.5. Source: paper_outputs_v2/S5_extra_q20.csv (summarise_extra.R).

**Results.** At the nominally equal benchmark, SuF-QCA still recovered the structure far more often than fsQCA, including with central boundaries (82.1% vs. 49.7% without error). Compared with $q = 0.10$, recovery without error fell (76.7% to 66.2%), recovery with error rose (42.6% to 50.6%), and the false-positive rate at $N = 1,000$ rose from 0.2% to 1.6% (fsQCA 0.1%). Without the test, $q = 0.20$ reported terms in 74.1% of null data sets at $N = 300$. We keep $q = 0.10$ as the default and report $q = 0.20$ as a sensitivity analysis.

# S6 Validation of the Step 0 Diagnostic

**Design.** We examined how the three warnings of Step 0 and the share of bootstrap resamples in which the best term is the same (best-term stability) relate to recovery. An easy setting (no measurement error, slope 4) and a hard setting (error SD 0.5, slope 2) were crossed with correlations of 0, 0.30, 0.55, and 0.70 and structures S1 and S2, with 200 replications each: 3,200 data sets ($N = 500$, normal distribution, central threshold). Estimation used the settings of the main simulation ($q = 0.10$, $B = 200$, B_seq = 100; task diag of sufqca_replication.R, 17 minutes on 19 cores). The limited-diversity warning appeared only in 5.5% of the easy setting with correlation 0.70 and is not discussed further. Table S6.1 shows warning rates and exact recovery by setting and correlation.

**Table S6.1**

*Warning Rates and Exact Recovery by Setting and Correlation*

| Setting | Correlation | Exact recovery | Correlation warning | Substitution warning | Best-term stability (mean) |
|---|---|---|---|---|---|
| Easy | 0 | 1.000 | 0.000 | 0.203 | 0.872 |
| Easy | 0.30 | 1.000 | 0.000 | 0.008 | 0.992 |
| Easy | 0.55 | 0.960 | 1.000 | 0.118 | 0.998 |
| Easy | 0.70 | 0.680 | 1.000 | 0.483 | 0.981 |
| Hard | 0 | 0.463 | 0.000 | 0.400 | 0.767 |
| Hard | 0.30 | 0.323 | 0.000 | 0.270 | 0.813 |
| Hard | 0.55 | 0.075 | 0.122 | 0.395 | 0.744 |
| Hard | 0.70 | 0.015 | 1.000 | 0.748 | 0.582 |

*Note.* In the hard setting with correlation 0.55, the correlation warning appears in only 12% of data sets because measurement error attenuates the observed correlation.

**Correlation warning.** Exact recovery was 100% (easy) and 29.6% (hard) without the warning and 82.0% and 2.0% with it, so the warning flags hard data. In a logistic regression controlling for setting and correlation level, however, the warning coefficient was not significant (0.21, $p = .62$): the warning reflects the strength of the correlation itself and adds no predictive information beyond it.

**Substitution warning.** In terms of exact recovery alone, the substitution warning did not predict failure (hard setting: 18.4% without, 26.1% with the warning). The form of failure, however, differed markedly (Table S6.2). Without the warning, most failures were omissions that reported only some of the true terms; with the warning, terms outside the true structure (not subterms of true terms) were reported more often. By correlation level, correctness in the hard setting was .975 versus .725 at 0, .908 versus .611 at 0.30, .773 versus .456 at 0.55, and .594 versus .301 at 0.70 (without vs. with warning). The substitution warning indicates not whether recovery fails but whether wrong terms are likely to be reported.

**Table S6.2**

*Substitution Warning and Form of Failure (Shares Within Each Setting)*

| Setting | Substitution warning | Exact recovery | Omission (terms correct but incomplete) | Terms outside the true structure | Number of reported terms (mean) |
|---|---|---|---|---|---|
| Easy | No | 0.914 | 0.083 | 0.003 | 1.98 |
| Easy | Yes | 0.895 | 0.065 | 0.040 | 2.03 |
| Hard | No | 0.184 | 0.669 | 0.147 | 1.41 |
| Hard | Yes | 0.261 | 0.214 | 0.526 | 2.10 |

**Best-term stability.** Data with low stability reported terms outside the true structure more often but had higher exact recovery (hard setting, correlation 0: .722 at stability $\leq 0.7$, .286 above), presumably because with two true terms the best term tends to alternate across resamples. Stability is therefore not used to predict recovery but reported as a description of how far the data fail to settle on a best term.

**Summary.** Step 0 is not a test that predicts failure. Before the analysis, the correlation warning flags data in which recovery is hard, and the substitution warning flags data in which wrong terms are likely. The main text recommends narrowing conditions on theoretical grounds or disclosing substitutable terms with their selection rates when warnings appear (Section 5.5). The sensitivity of the cutoffs (correlation 0.5, 70% of $k^*$, Jaccard 0.5) is left for future work.

## S7 Details of the GEM Analysis

**S7.1 Data.** From the country-level data of the GEM Adult Population Survey (2007 to 2022), we extracted the shares (%) of adults perceiving opportunities (O), perceiving capabilities (C), reporting fear of failure (F), and intending to start a business (I), and the rate of total early-stage entrepreneurial activity (TEA). Variable names differ by year (lowercase in 2007 and 2008, capitalized from 2009, with a two-digit year suffix) and were harmonized with a mapping table (data/gem/gem_variable_map.csv). Country codes that changed (270 → 264, 1809 → 809, 1876 → 876) were merged, and regional records (Azores, Shenzhen) were removed. The main sample covers 2007 to 2017 (108 countries, 639 country-years; Beynon et al., 2020, report 638) and the holdout 2018 to 2022. From 2021, the O, C, and F items changed to the top two categories of a 5-point agreement scale, so the second holdout period (2021 to 2022) includes a change of scale. The GEM raw data are not redistributed; the script for downloading and preparing them is analysis/gem/R/01_build_panel.R.

**S7.2 Replication of Beynon et al. (2020).** Each variable was calibrated directly with anchors at its 5th, 50th, and 95th percentiles, and the truth table was analyzed with a frequency cutoff of 10 and a consistency cutoff of 0.912 (analysis/gem/R/02_fsqca_replication.R). For low TEA, the four published terms were reproduced from the same set of rows. For high TEA, two rows corresponding to ~O·C·I had consistencies of 0.920 and 0.916, just above 0.912, and whether they pass determines the form of the solution. In a country-level bootstrap, the published set of rows passed in about 10% of resamples (rep_truthtable_empirical_R.csv, rep_boot_rowpass_R.csv). This result is used in Section 2 as an example of conclusions driven by rows near the threshold. The four published terms for low TEA equal the complex solution; the parsimonious solution has two equally parsimonious models (~O·~C + ~O·~I + ~C·~I + F·~I and ~O·~C + ~C·~F + ~O·~I + F·~I), the first of which matches the published solution. As in the fsQCA software, calibration sets log odds of ±3 at the anchors (memberships 0.953 and 0.047). Three of the 639 country-years have a membership of exactly 0.5 on some condition (value equal to the median) and belong to no truth table row.

**S7.3 Step 0 output.** Reproduced with analysis/gem/R/04_diagnose_gem.R (output analysis/gem/R_out/diagnose_gem_R_log.txt). Rank correlations were 0.69 for C and I, 0.54 for O and C, 0.50 for O and I, and −0.32 to −0.43 between F and the other conditions. Of the 16 rows of the median-split truth table, 6% had fewer than 7 cases, so no limited-diversity warning was issued (Table S7.0).

**Table S7.0**

*Step 0 Diagnostic for the GEM Data (q = 0.10)*

| | Correlation warning | Limited diversity | Substitution warning | Best-term stability (200 country-level bootstrap resamples) |
|---|---|---|---|---|
| High TEA | Yes (C·I 0.69, O·C 0.54, O·I 0.50) | No (6%) | Yes (O·I and C·I, O·I and O·C, C·I and O·C; Jaccard 0.62 to 0.68) | O·C·I 0.43, O·I 0.18, O·~F·I 0.12, C·I 0.09, C 0.06 |
| Low TEA | Yes (same) | No (6%) | No | ~I 0.80, ~C·~I 0.16, ~O·~I 0.03 |

*Note.* The substitution warning is issued when a pair of terms has k* of at least 70% of the best term’s k* and a region Jaccard coefficient of at least 0.5. For high TEA, k* was 238 for O·I, 177 for C·I, and 172 for O·C.

**S7.4 Full SuF-QCA output.** Table S7.1 shows results for high and low TEA at q = 0.10 and 0.05 (analysis/gem/R/03_floor_gem.R). The outcome level is the median TEA (9.6%). Terms were selected with country-level permutation (S7.5). At q = 0.05, the result for high TEA changed to C·I, whereas ~I remained for low TEA (threshold 12.0%). Results for other outcome levels are in Table S7.1b.

**Table S7.1**

*SuF-QCA Results for the GEM Data*

| Setting | Selected terms (Steps 2 and 3) | Threshold (raw scale) | k* | Exception rate | Coverage | Critical value (independent / country) | Country bootstrap | Sampling-error injection |
|---|---|---|---|---|---|---|---|---|
| High TEA, q = 0.10 | O·I | O ≥ 39.5%, I ≥ 18.8% | 238 | 0.097 | 0.67 | 13 / 31 | 0.37 | 0.56 |
| Low TEA, q = 0.10 | ~I | I ≤ 15.4% | 237 | 0.097 | 0.67 | 13 / 44 | 0.99 | 1.00 |
| High TEA, q = 0.05 | C·I | C ≥ 62.2%, I ≥ 33.7% | 98 | 0.04 | 0.29 | 0 / 22 | 0.28 | 0.88 |
| Low TEA, q = 0.05 | ~I | I ≤ 12.0% | 176 | 0.045 | 0.53 | 0 / 29 | 0.96 | 0.90 |

**Sensitivity to the outcome level.** SuF-QCA needs no anchors for the conditions, but the outcome level $y_c$ is still a choice. We therefore repeated Steps 1 to 3 with $y_c$ at the 40th and 60th percentiles of TEA (q = 0.10, country-level permutation, B = 200; script yc_sensitivity_gem.R in the replication files). Table S7.1b shows the results. For low TEA, ~I was selected at all three levels, and its threshold moved with $y_c$ (I ≤ 11.4%, 15.4%, and 20.1%). For high TEA, O·I was selected at the 40th and 50th percentiles, and C·I at the 60th, the same substitution as at q = 0.05. The critical values differ slightly from Table S7.1 because the permutations were drawn anew.

**Table S7.1b**

*SuF-QCA Results for Three Outcome Levels $y_c$ (GEM 2007 to 2017, $q = 0.10$)*

| $y_c$ (TEA percentile) | Outcome | Selected term | Threshold (raw scale) | Cases in region | Exception rate | Coverage | Critical value |
|---|---|---|---|---|---|---|---|
| 40th (8.3%) | High TEA | O·I | O ≥ 34.4%, I ≥ 14.5% | 318 | 0.097 | 0.75 | 53 |
| 40th (8.3%) | Low TEA | ~I | I ≤ 11.4% | 162 | 0.099 | 0.57 | 28 |
| 50th (9.6%) | High TEA | O·I | O ≥ 39.5%, I ≥ 18.8% | 238 | 0.097 | 0.67 | 35 |
| 50th (9.6%) | Low TEA | ~I | I ≤ 15.4% | 237 | 0.097 | 0.67 | 42 |
| 60th (11.5%) | High TEA | C·I | C ≥ 61.2%, I ≥ 32.2% | 114 | 0.088 | 0.41 | 24 |
| 60th (11.5%) | Low TEA | ~I | I ≤ 20.1% | 317 | 0.098 | 0.75 | 67 |

*Note.* Percentiles computed with R’s default quantile (type 7): 8.27%, 9.58%, and 11.45%. The 50th percentile is the main analysis. Country-level permutation at Step 3 and in the sequential cover.

**S7.5 Country-level inference.** Terms were selected with country-level permutation both in the max-T test of Step 3 and at every stage of the sequential cover (suf_qca with cluster = country). Independent permutation and permutation within years were run only for comparison. The robustness analysis (S7.6) reuses the country-level critical value of the original data, and its sequential cover again uses country-level permutation (suf_robust with perm_cluster = TRUE); the effect of reusing the critical value was checked against redoing the test in each resample (Table S7.2). Because the number of observed years differs across countries, the country-level permutation swaps entire TEA series between countries with the same number of observations. The order of years is kept, so within-country serial dependence remains in the null distribution. The permutation assumes that TEA series are exchangeable across countries. GEM is an unbalanced panel, however: countries with the same number of years need not cover the same calendar years, so swapped series do not always correspond in time, and common year shocks are not part of this null distribution. The critical value was 31 for high and 44 for low TEA, against 13 under independent permutation and 14 to 15 under permutation within years; all three schemes selected the same terms at $q = 0.10$. At $q = 0.05$, independent and within-year permutation also selected O·C·~F for high TEA (critical value 0), but country-level permutation did not (Table S7.1). In an earlier version, in which terms were selected with independent permutation and then checked against the country-level critical value, the terms at $q = 0.10$ were the same, and the bootstrap rates were 0.45 (O·I) and 1.00 (~I).

**S7.6 Robustness.** The following analyses all reuse the critical value of the original data and describe how often terms are selected across resamples; they are not tests in each resample. We used a country-level bootstrap (200 resamples), injection of Adult Population Survey sampling error (standard errors of shares computed for about 2,000 respondents per country with a design effect of 1.5, normal error added; 200 runs), and reliability-based error injection. ~I remained in 99% of bootstrap resamples and 100% of sampling-error runs but fell to 0.54 and 0.22 with error equivalent to reliabilities of 0.9 and 0.8, being replaced mostly by ~C·~I (0.36 and 0.66), which contains ~I. Because actual sampling error is about one percentage point, far smaller than error equivalent to a reliability of 0.8, the sampling-error injection is the main result. O·I was selected in 37% of bootstrap resamples and in 56% of sampling-error runs (0.46 and 0.26 with reliabilities of 0.9 and 0.8).

**Bootstrap distribution of thresholds.** For resamples in which a term was selected, its raw-scale threshold was recorded (read back with the ranks of each resample). For ~I (selected in 198 of 200), the threshold of I had a median of 15.4%, an IQR of 14.9% to 16.6%, and a range of 11.5% to 20.1%. For O·I (73 resamples), the median was 38.6% for O (IQR 37.7% to 39.4%) and 18.5% for I (16.8% to 18.8%). The thresholds in the original data (I ≤ 15.4%; O ≥ 39.5% and I ≥ 18.8%) lie within the IQRs, except that of O, which lies slightly above (39.5% vs. 39.4%; 77th percentile of the 73 resamples in which O·I was selected).

**Comparison with redoing the test in each resample.** To assess the approximation of reusing the critical value, we selected terms in three ways on the same 200 country-level resamples (Table S7.2): (a) approximation, using the country-level critical value of the original data (as above; recomputed in this script with its own random numbers, 35 for high and 47 for low TEA) with country-level permutation in the sequential cover; (b) redoing the whole test with independent permutation ($B = 200$) in each resample; and (c) redoing the whole test with country-level permutation ($B = 200$) in each resample. A country drawn more than once was treated as separate countries. q was 0.10. The median critical values in the resamples were 13 for (b) (both outcomes) and 35 (high TEA) and 50 (low TEA) for (c). Procedures (a) and (c) gave almost the same selection rates (~I 100% in both; O·I 33.5% and 34.0%), so the rates in the main text hardly depend on the approximation. Independent permutation (b) selected additional terms with small k* more often (e.g., ~O for low TEA: 1.0% under (a) and (c), 20.5% under (b)), because its lower critical values also accept them in the sequential cover. These resamples were drawn separately from those of the robustness analysis above, so the approximate O·I rate (33.5%) differs from the value there (37%). Reproduction: task gem_retest of sufqca_replication.R (output analysis/gem/R_out/boot_retest.csv).

**Table S7.2**

*Selection Rates in the Country-Level Bootstrap: Reusing the Critical Value Versus Redoing the Test in Each Resample ($q = 0.10$, 200 Resamples)*

| Outcome | Term | (a) Reuse original country-level critical value | (b) Redo independent permutation | (c) Redo country-level permutation |
|---|---|---|---|---|
| High TEA | O·I | 0.335 | 0.405 | 0.340 |
| High TEA | C | 0.225 | 0.265 | 0.225 |
| High TEA | I | 0.165 | 0.215 | 0.165 |
| High TEA | C·I | 0.105 | 0.210 | 0.105 |
| High TEA | O·~F·I | 0.060 | 0.125 | 0.065 |
| High TEA | O·C | 0.040 | 0.125 | 0.040 |
| High TEA | O·C·~F | 0.035 | 0.135 | 0.040 |
| Low TEA | ~I | 1.000 | 1.000 | 1.000 |
| Low TEA | ~O | 0.010 | 0.210 | 0.010 |
| Low TEA | ~C | 0.000 | 0.110 | 0.000 |
| Low TEA | ~O·~C·F | 0.000 | 0.110 | 0.000 |

*Note.* Terms with a rate of at least 10% under any procedure are shown.

**S7.7 Holdout.** All settings ($q$, $y_c$, maximum term length, permutation scheme, stopping rule) were fixed on the training period and not changed after inspecting the holdout years. Applying the ranks and thresholds of the training period (2007 to 2017) directly, the exception rate in the region of O·I was 0.145 for 2018 to 2020 and 0.137 for 2021 to 2022, and that of ~I was 0.079 and 0.214. Because ~I does not use O, C, or F, whose scales changed, the deterioration in the second period is not explained by the change of scale. Section 5.4 reports this as a possible shift of the threshold over time, that is, a limit of generalization.

# S8 Second Example: Productivity of Garment Teams

**Data.** We used Productivity Prediction of Garment Employees from the UCI Machine Learning Repository (Imran et al., 2020; CC BY 4.0): records of the sewing department of a garment factory, 691 team-days of 12 teams. The conditions are incentive (INC, Bangladeshi taka), overtime (OT, minutes), standard minute value (SMV, minutes; task complexity), team size (SIZE), and work in progress (WIP). Only sewing records were used (finishing records lack work in progress). The outcome is actual productivity, with the median of 0.751 or more defining high productivity and less defining low productivity.

**Unit of inference.** Because there are many observations per team, the permutation test permuted within teams (strata = team) and the bootstrap resampled teams. Because teams have different numbers of observations, series swapping between units (cluster) was not used.

**Step 0.** SMV and team size had a rank correlation of 0.69, triggering a correlation warning (more complex tasks are assigned to larger teams). Of the 32 rows of the median-split truth table, 25% had fewer than 7 cases, and no limited-diversity warning was issued. No substitution warning was issued. The best term was the same in 88% of bootstrap resamples for high productivity (INC) and 86% for low productivity (~INC).

**Results (q = 0.10).** See main Table 4. INC (incentive of at least 56) was sufficient for high productivity, with $k^* = 212$, consistency 0.90, coverage 0.55, and $p = .002$. The within-team critical value was 24, and the term remained in all team-level bootstrap resamples and in all error-injection runs with reliabilities of 0.9 and 0.8. As for GEM, the bootstrap and error injection reuse the within-team critical value of the original data, with within-team permutation also in their sequential cover (a team drawn twice forms separate strata), and describe selection frequencies; they are not tests in each resample. Within-team permutation assumes that productivity is exchangeable across days within a team and ignores common daily shocks such as factory-wide workload. ~INC (incentive of at most 37) was sufficient for low productivity, with $k^* = 239$, consistency 0.93, and coverage 0.65 (within-team critical value 24, bootstrap 87%, error injection 44% and 60% with reliabilities of 0.9 and 0.8). In team-level bootstrap resamples in which the term was selected, the incentive threshold had a median of 56 (IQR 50 to 60, range 46 to 65) for INC and 37 (IQR 35 to 37, range 30 to 49) for ~INC. Under the earlier (uncorrected) acceptance rule, the test treating observations as independent also selected OT·~SMV·WIP ($k^* = 19$), which did not reach the within-team critical value and remained in only 12% of bootstrap resamples; under the corrected rule it is not selected even by the independent test.

**Comparison with fsQCA.** fsQCA with anchors at the 5th, 50th, and 95th percentiles and consistency .80 returned INC for high and ~INC for low productivity.

**Interpretation.** Incentives are partly paid when productivity reaches a target, so the data contain reverse causation from outcome to condition. The example shows how to estimate and report thresholds and use unit-level inference; it should not be read causally.

**Reproduction.** Task garment of sufqca_replication.R (–garment_csv pointing to the UCI CSV). The data are garments_worker_productivity.csv from the official UCI zip, whose md5 matched the file used in the analysis (f164e0b4ebb8bc7513c47b97bca215af).

## S9 Running SuF-QCA in R

**One file.** The implementation and the code that reproduces all results in this article are combined in one R script, sufqca_replication.R. The core computation runs in base R and needs no external package (ggplot2 is used only for figures, haven for reading the GEM source files, QCA and SCAtools for the cross-check, and brs with a Python environment for the BRS comparison). The script will be deposited in a public repository upon journal publication.

**Use as functions.** Sourcing the file in an R console defines the functions without starting any computation.

```r
source("sufqca_replication.R")
```

**Main functions.** All functions start with suf_ (Table S9.0).

**Table S9.0**

*Main Functions*

| Function | Step | Content |
| --- | --- | --- |
| suf_diagnose(X, Y, q, yc, cluster) | Step 0 | Warnings for correlation, limited diversity, and substitute terms; frequency of the best term |
| suf_qca(X, Y, q, yc, B, alpha, strata, cluster) | Steps 1 to 4 | Threshold estimation, max-T permutation test, term selection, truth table and Boolean minimization |
| suf_robust(X, Y, fit, B_boot, cluster) | Step 5 | Selection frequencies under the bootstrap and error injection; distribution of thresholds in resamples where the term is selected |
| suf_thresholds(fit, robust) | Reporting | Raw-scale thresholds of the selected terms (with median and IQR when robust is given) |
| suf_predict(fit, Xnew) | Prediction | Whether each selected term holds in new data |

**Minimal example.**

```r
dg  <- suf_diagnose(X, Y, q = 0.10, yc = median(Y))      # Step 0
fit <- suf_qca(X, Y, q = 0.10, yc = median(Y), B = 200)  # Steps 1 to 4
print(fit)                                                # terms, k*, consistency, coverage, p
rb  <- suf_robust(X, Y, fit, B_boot = 200)               # Step 5
suf_thresholds(fit, robust = rb)                          # raw thresholds and their resampling distribution
```

For panels, give suf_qca either strata (permutation within strata) or cluster (permutation of whole unit series; units must have equal numbers of observations), and give suf_diagnose and suf_robust cluster (unit-level bootstrap). To analyze a low outcome, reverse the sign of Y and yc.

**Reproducing the results.** Run a named task from a terminal (on Windows, use the full path of Rscript.exe). Table S9.1 lists the tasks.

```
Rscript sufqca_replication.R <task> [--option value ...]
```

**Table S9.1**

*Reproduction Tasks*

| Task | Results reproduced | Approximate time |
| --- | --- | --- |
| check | Small run of every component | About 1 minute |
| properties | Numerical checks of the properties (Table S2.1) | A few minutes |
| sim | Ten simulation blocks (Section 4, S4, S5) and three added blocks for S5.13 (ext3_tau0, ext3_align, core_q20; summarised by summarise_extra.R); –cores sets the number of workers | About 300 core-hours (16 hours or more on 19 cores with 200 replications) |
| tables | Main-text tables and S5 tables from the sim output | About 1 minute |
| figures | All figures of the article and this supplement (Figures 1-4, S1-S6) with ggplot2, as PDF and 600-dpi PNG | Under 1 minute |
| leakage | Consistency leakage (Section 2, Table S5.0) | A few minutes |
| diag | Validation of the Step 0 diagnostic (S6, 3,200 data sets) | About 20 minutes on 19 cores |
| brs | Comparison with BRS (Section 4.2, Table S5.1d) | About 6 hours on 19 cores with 50 replications |
| crosscheck | Comparison with the QCA package and SCAtools (S3) | A few minutes |
| frontier | Threshold accuracy, stopping rules, and CM-csQCA with a permutation test (S5.10, S5.11, S2.7) | About 2 hours on 4 cores |

| Task | Results reproduced | Approximate time |
| --- | --- | --- |
| fsperm | Threshold estimation × permutation test, including fsQCA with a permutation test (S5.12) | About 1 hour on 4 cores |
| gem_build | Country-year panel from the GEM source files | Seconds |
| gem_fsqca | Replication of the fsQCA of Beynon et al. (2020) (Section 2, S7.2) | Seconds |
| gem_step0 | Step 0 diagnostic for GEM (Section 5.2, Table S7.0) and package versions | Seconds |
| gem_suf | SuF-QCA estimation, country-level inference, robustness, and holdout for GEM (Sections 5.3 and 5.4, S7.4 to S7.7) | About 15 minutes on 1 core |
| gem_retest | Re-running the test in each country-level bootstrap resample (S7.6, Table S7.2) | About 15 minutes on 3 cores |
| garment | Garment-team example (Section 5.6, Table 4, S8) | A few minutes |
| all | properties, sim, tables, leakage, and diag together | Same as sim |

All random seeds are fixed, and results are identical across parallel back ends (PSOCK on Windows, fork on macOS and Linux, or none). The GEM source data (Adult Population Survey, national level) are not redistributed: users download the 2007 to 2022 files from the GEM website and build the panel with gem_build. The garment data are available from the UCI Machine Learning Repository (CC BY 4.0).

**Verification.** The values in S5.13 come from three blocks run on the author’s computer after the final run (same R version, 19 workers, 0 errors); core_q20 uses the seeds of the core block, so its data sets equal those of Table S5.1. The values in S5.10 to S5.12 and Table S7.2 come from the final run of all tasks on the author’s computer (S4), with two exceptions. The BRS comparison (Table S5.1d) was not rerun; it uses the earlier run on the author’s computer on the same simulated data, with the SuF-QCA rows re-aggregated from the final output. The garment example (S8) was recomputed after the final run, when its robustness check was switched to within-team permutation, with the combined script (R 4.3.3); the garment output inside the final-run archive is superseded. With the combined script we ran check, properties, tables (rebuilt from the production output), leakage, diag (reduced version), gem_build, gem_fsqca, gem_step0, gem_suf, and garment, and confirmed that they return the values reported in the article and this supplement. The panel built by gem_build matched the analysis panel on all variables (maximum difference $10^{-13}$) and in row order. The gem_step0 output was identical to that on the author’s computer. When run with the earlier acceptance rule (perm_rule = “legacy”), garment reproduced exactly the results obtained with that rule. The values reported here were recomputed with the corrected rule (the selected terms, thresholds, and $k^*$ did not change; critical values and resampling frequencies changed slightly). For GEM, the values were also recomputed with country-level permutation as the main test (S7.5); gem_suf and gem_retest in the combined script reproduced the logs of the separate analysis scripts.

**Reporting raw-scale thresholds.** suf_thresholds(fit) returns, for each selected term, the raw-scale threshold of each literal: for a plain literal, the smallest observed value in the sufficiency region (X ≥ threshold); for a negated literal, the largest (X ≤ threshold). The readback reproduces the sufficiency region exactly, also with ties. suf_thresholds(fit, robust = suf_robust(…)) adds the median and IQR of the thresholds in bootstrap resamples in which the term was selected. On the garment data it returned the thresholds in main Table 4 (incentive $\geq 56$ and $\leq 37$).

## S9.2 Reporting Checklist

Table S9.2 lists, step by step, the information third parties need to evaluate and reproduce a SuF-QCA analysis (main Section 5.5).

**Table S9.2**

*Checklist for Reporting SuF-QCA Results*

| Step | Items to report |
| --- | --- |
| Preparation | Definition of the outcome and its dichotomization; measurement and direction of the conditions; why theoretical anchors were unavailable |
| Step 0 | Whether correlation, limited-diversity, or substitution warnings were issued, and how they were handled (fewer conditions, disclosure of substitute terms, etc.) |
| Steps 1 and 2 | Tolerated exception share q and its rationale (correspondence with consistency $1 - q$); minimum number of cases $n_{min}$ |
| Step 3 | Number and unit of permutations (independent, unit, or stratum); significance level; critical value |
| Selected terms | Raw-scale thresholds, $k^*$, exception share, coverage, p value |
| Step 4 (optional) | Truth-table criterion and solution type; differences from the Step 2 and 3 terms |
| Step 5 | Unit and number of bootstrap resamples; error-injection levels; selection frequency of each term; distribution (median and IQR) of raw-scale thresholds in resamples where the term was selected |
| Sensitivity and comparison | Results for other values of q; settings and correspondence of results when fsQCA is also used |
| Reproduction | Random seeds, software versions, sources of data and code |

## S9.3 Example Workflow and Decision Flow

For the GEM example (main Section 5), the whole workflow takes four calls in R:

```r
# Step 0: diagnose
suf_diagnose(X, tea, q = 0.10, yc = median(tea),
             cluster = country)
# Steps 1-4: estimate, test (B = 200), minimize
fit <- suf_qca(X, tea, q = 0.10, yc = median(tea),
               B = 200, cluster = country)
# Step 5: country-level bootstrap and permutation
rb <- suf_robust(X, tea, fit, B_boot = 200,
                 cluster = country, perm_cluster = TRUE)
# Raw-scale thresholds, bootstrap median and IQR
suf_thresholds(fit, robust = rb)
```

Figure S6 shows the decisions on threshold estimation that main Section 5.5 adds to the QCA research design.

**Figure S6**

*Deciding Whether and How to Use SuF-QCA*

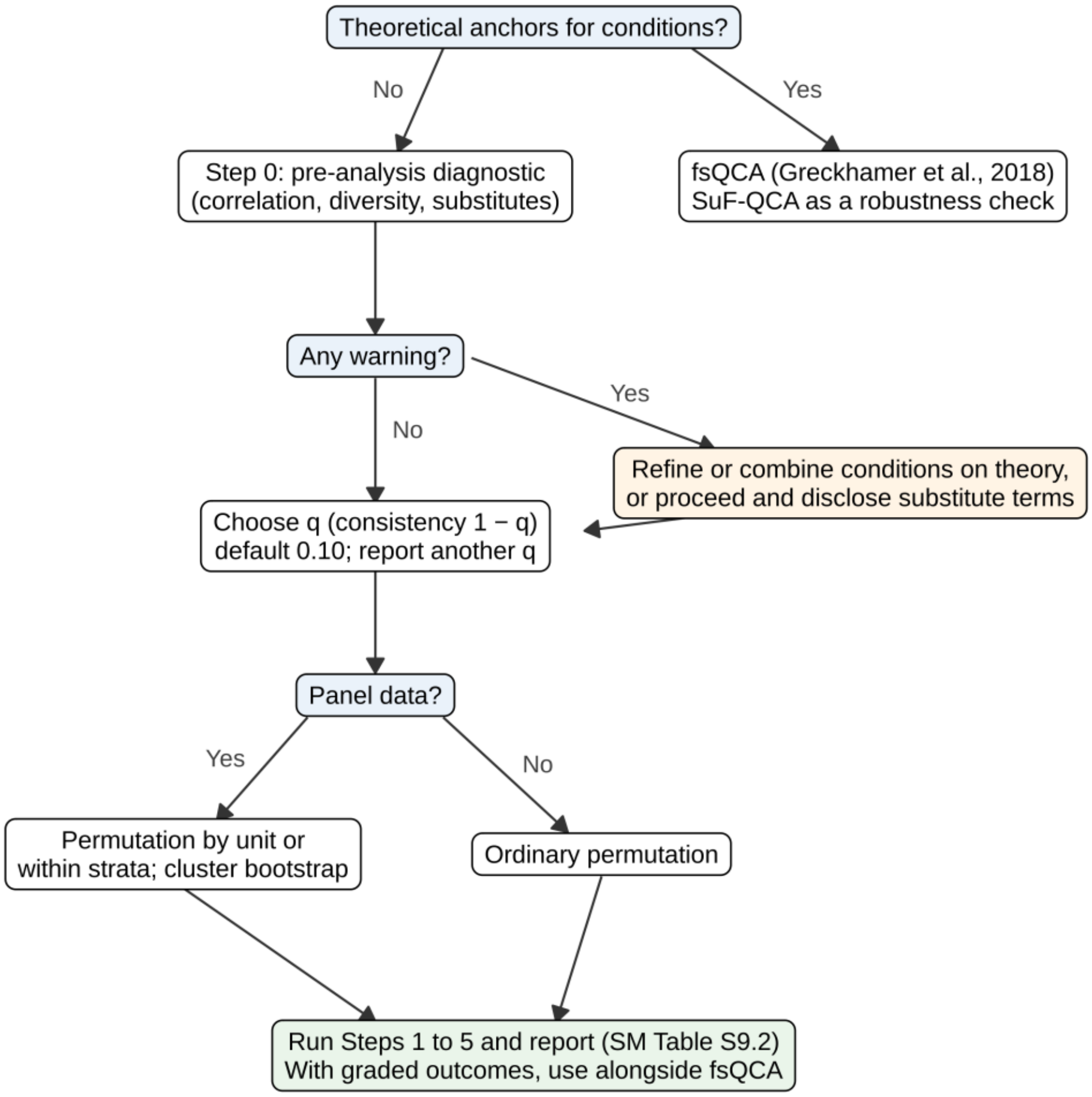

# S10 Challenges and Prior Work in Detail

Main Section 2 treats the challenges and prior work briefly. This section gives the explanations and figures omitted there, together with a table of typical research settings in which the challenges arise.

## S10.1 Challenges for Researchers Using QCA With Continuous Data

We organize the challenges faced by researchers who apply QCA to large-N data with continuous conditions into six, along the stages of analysis (C1 to C6). None is an error of a particular study; all follow from fixing boundaries and thresholds before the analysis and from the nature of organizational data. For each, we indicate its practical size using our simulations (Section 4, S4, S5) and the GEM reanalysis (Section 5, S7).

### S10.1.1 Where to Place the Boundary (C1)

fsQCA sets three anchors per condition (full nonmembership, crossover, and full membership) and converts raw data into membership scores. As Greckhamer et al. (2018) recommend, anchors should preferably rest on theory and substantive knowledge. Yet many employee-survey scales and country-level indicators have no theoretical benchmark for what counts as high. Researchers then fall back on the sample distribution, for example percentiles, which Greckhamer et al. (2018) treat as a last resort.

The crossover is then placed near the center of the sample. This matters little when the true boundary that drives the outcome lies near the center, but when it does not, cases are systematically assigned to the wrong truth table rows. In our simulations, with the true boundary at the mean of the distribution, fsQCA with anchors at the 5th, 50th, and 95th percentiles recovered the exact set of true terms in 49.7% of replications. When the true boundary moved half a standard deviation above the mean, this rate fell to 0% at every sample size ($N = 100$ to 2,000). Because the location of the boundary is unknown before the analysis, researchers cannot check the size of this effect in their own data.

### S10.1.2 Where to Place the Consistency Threshold (C2)

Assigning an outcome to each truth table row requires a consistency cutoff (often called a consistency threshold). Greckhamer et al. (2018) treat consistency of .80 or higher as a nearly established benchmark for sufficiency and give guidance on PRI and frequency cutoffs. These benchmarks are important floors for analytic quality. With continuous data, however, many rows tend to have consistency close to the threshold, and small changes in the threshold or the sample can change which rows are judged sufficient.

The GEM reanalysis is an example. Beynon et al. (2020) applied fsQCA to GEM country-level data for 2007 to 2017 (108 countries, 638 country-years; 639 in our rebuild) and reported solutions for high entrepreneurial activity (TEA). Rebuilding the truth table with the same procedure, we found that whether capability perception and entrepreneurial intention (C·I) entered the high-TEA solution depended on whether two rows with consistency 0.920 and 0.916 exceeded the threshold of 0.912. In a country-level bootstrap (500 resamples, anchors recomputed each time), the same set of rows as in the published solution exceeded the threshold in only 10% of resamples. This does not detract from the original analysis, which followed standard procedures. It shows that, with continuous data and a fixed threshold, the form of the solution can depend on rows that sit just above the threshold.

### S10.1.3 Measurement Error (C3)

Conditions measured with survey scales inevitably contain measurement error. When error moves a case to the other side of an anchor, the row assignment and row consistency change (Cooper & Glaesser, 2016; Hug, 2013). In our simulations, error corresponding to a reliability of 0.80 reduced the exact recovery rate of fsQCA from 24.9% to 9.8%. Even in the setting most favorable to fsQCA, with a central true boundary, it fell from 49.7% to 19.7%. At reliability levels common in organizational research, QCA conclusions can thus depend heavily on measurement error.

### S10.1.4 Leakage of Degree Information (C4)

fsQCA consistency for a row is computed from every case with membership in that configuration. Cases not assigned to the row therefore enter the denominator through their partial membership. Rutten (2026) pointed out the inconsistency between the binary assignment to truth table rows at 0.5 and the computation of consistency over all cases. In our simulations with a five-condition truth table, cases belonging to a row contributed only 12% to 18% of that row’s consistency denominator without measurement error (depending on the distribution of the conditions). As a result, fsQCA consistency fell even for rows in the true structure: it averaged 0.86 with a central true boundary but 0.69 with an off-center one, short of the conventional .80 (no measurement error; S5).

This leakage can understate the sufficiency of a single condition or a short term. For low TEA in GEM, low entrepreneurial intention (~I) alone had consistency 0.866 and did not reach the consistency cutoff. Consequently, ~I did not appear on its own in the solution but was split into several terms that all contain it: ~O·~I, ~C·~I, and F·~I. In Section 5, SuF-QCA reports ~I as a single term. This is consistent with leakage, although the boundary and the benchmark of SuF-QCA also differ from those of fsQCA.

### S10.1.5 Chance Solutions (C5)

The more one searches thresholds and terms in the data, the more likely some term looks sufficient even when conditions and outcome are unrelated. Braumoeller (2015) showed that QCA results can arise by chance and proposed permutation tests. Glaesser (2026) showed that when an outcome is common, consistency tends to be high for a wide range of conditions, whether or not they are related to the outcome. The problem is largest in small samples and when thresholds are selected from the data. In our simulations on data in which conditions and outcome were unrelated ($N = 100$), the share of replications reporting any term (the global-null false-positive rate; because all null hypotheses are true, it estimates the family-wise error rate) was 58% for fsQCA and 95% for csQCA. CM-csQCA, which chooses for each condition the cut point that minimizes truth table contradictions before running csQCA (a simple data-driven baseline used for comparison in this article), reached 78% even at $N = 300$. If boundaries are estimated from data, chance must be calibrated with the search included.

### S10.1.6 Correlated Conditions and Limited Diversity (C6)

Conditions in organizational research are often correlated. Strong correlation skews the observed configurations, increases logical remainders (limited diversity), and produces competing terms with similar explanatory power. In fsQCA this can appear as swapping between rows with similar consistency or as multiple minimal solutions (Baumgartner & Thiem, 2017). The challenge is common to all QCA variants, SuF-QCA included. In our simulations, as the correlation between conditions rose from 0 to 0.70, the exact recovery rate fell from 28.8% to 0.1% for fsQCA and from 55.1% to 20.3% for SuF-QCA. In GEM, capability perception and entrepreneurial intention had a rank correlation of 0.69, and the term explaining high TEA alternated between opportunity perception and intention ($O \cdot I$) and $C \cdot I$. Because no analytic method can remove correlation itself, the practical response is to check it before the analysis and to disclose substitute terms.

### S10.1.7 A Challenge Common to Organizational Research

These challenges are not confined to one field. As Table S10.1 shows, continuous conditions without theoretical anchors are used in strategy, organizational behavior and human resource management, international business, entrepreneurship, and operations. Organizational research also has two further features: scales with many tied values, such as Likert scales, and panels that observe the same units repeatedly, such as firm-years and country-years. In panels, treating observations as independent understates chance, so the unit of inference must be stated (Sections 4 and 5).

**Table S10.1**

*Typical Settings in Which QCA Is Used With Continuous Conditions*

| Field | Typical conditions and outcome | Nature of the continuous data | Related challenges | Example |
| --- | --- | --- | --- | --- |
| Strategy and corporate governance | Governance mechanisms such as board composition, ownership, and compensation → firm performance | Ratios, skewed distributions | C1, C2, C5 | Misangyi and Acharya (2014): S&P 1500 firms |
| Organizational behavior and HRM | Employee-survey scales (e.g., job characteristics) → innovative behavior | Likert scales, measurement error | C1, C3, C4 | Cangialosi et al. (2023): two-wave survey of manufacturing employees |
| International business and institutions | Country-level institutional indicators → FDI inflows | Country-year indicators, correlated conditions | C2, C6 | Pajunen (2008): 47 countries |
| Entrepreneurship | Country-level indicators such as GEM → entrepreneurial activity | Country-year panel, correlated conditions | C2, C4, C6 | Beynon et al. (2020): the example in Section 5 |
| Operations | Resource and strategy indicators → profitability; team indicators → productivity | Continuous values, large N, repeated firm-years or team-days | C1, C5 | Hughes et al. (2018): U.S. manufacturing firms; Section 5.6 |

## S10.2 Prior Work

### S10.2.1 Five Lines of Research

At least five lines of research have taken up the challenges in Section 2.

**Robustness checks.** Skaaning (2011) showed the need to check how csQCA and fsQCA results change when calibration anchors, consistency cutoffs, and frequency cutoffs vary. Cooper and Glaesser (2016) proposed measurement-error simulation, threshold variation, and bootstrap checks for large-N fsQCA. Oana and Schneider (2024) organized these into a systematic protocol, implemented in R, that reports results robust to all choices as a robust core. These procedures show how stable conclusions are over the range of choices the researcher supplies. However, the checks come after the analysis, and the boundaries themselves are still set by the researcher in advance.

**Threshold sweeps.** Threshold-Sweep QCA (ThS-QCA; Toyoda, 2026) treats calibration anchors and consistency cutoffs as a dimension of analysis rather than as fixed preprocessing inputs. It moves these settings over a predefined grid and describes the mapping from settings to sufficiency solutions, showing at which settings solutions change. In this framework, threshold dependence is methodological information rather than a defect. The purpose of a sweep is to describe the whole space of settings; it is not meant to select particular settings as optimal or to recommend a calibration method. Estimating where sufficiency begins, and testing that estimate, are therefore questions outside this framework.

**Data-driven cut points.** Noting that large-N QCA cannot rely heavily on case knowledge, Huang (2025) proposed mlQCA, which uses gradient boosting (XGBoost) to search for conditions and calibration cut points that increase solution coverage. It exploits the similarity between tree splits and the examination of sufficiency in QCA, and comes in two versions: one relying heavily on automation and one that emphasizes dialogue with theory and leaves the degree of automation to the researcher. In choosing boundaries from data, this work shares our concern. The difference lies in the criterion. mlQCA chooses cut points that increase coverage, whereas SuF-QCA first fixes the tolerated exception share q, takes as its estimand the boundary of the region in which sufficiency holds under q, and controls chance findings with a permutation test that includes the search.

**Statistical tests.** Braumoeller (2015) built null distributions of consistency by permuting the correspondence between conditions and outcome and tested whether results arise by chance. Rohlfing (2018) discussed the power of such tests and the problem of false negatives. These studies opened the way to treating chance in QCA results as a problem of inference. However, their tests target consistency after anchors and cutoffs are given and do not address the bias created by searching thresholds in the data.

**Sufficiency and necessity in degree.** Necessary condition analysis (NCA; Dul, 2016) estimates, from the boundary of the empty space in a scatter plot, the level at which a condition becomes necessary for an outcome. Sufficient condition analysis (SCA; Chan, 2026) applies the same idea to sufficiency and estimates, from the lower boundary of the data (the floor), the level of a condition above which the outcome is guaranteed. In estimating boundaries from data, these methods are closest to our question. Both, however, treat one condition at a time and do not address combinations or equifinality. The developer of SCA lists its connection with configurations as an open question (Chan, 2026, Chapter 18). Because SuF-QCA reduces to SCA for a single condition (S2.4), it is consistent with SCA and can be seen as extending it to combinations. Measuring sufficiency by a floor is not itself new in this article.

In addition, Rutten (2026) proposed calibration with linguistic degree expressions to address the loss of degree information from fuzzy sets in the consistency computation. In machine learning, methods such as the patient rule induction method (PRIM; Friedman & Fisher, 1999) search the data for regions with high outcome values. These share our concern with finding boundaries or regions in data but are not connected to the logical remainders and Boolean minimization of QCA.

### S10.2.2 The Two Closest Methods

Beyond these lines, QCA users might consider two methods instead of SuF-QCA: fuzzy-set coincidence analysis (fsCNA; Baumgartner & Ambühl, 2020) and Bayesian rule sets (BRS; Chiu & Xu, 2023). Main Table 1 compares the three methods.

fsCNA searches calibrated membership scores for causal structures based on INUS conditions. Like QCA, it handles conjunction and equifinality, and it addresses model ambiguity by enumerating multiple models. BRS discretizes condition values into intervals in advance to form binary features and selects a set of rules that predict the outcome, regularized by Bayesian priors. It is intended as an alternative to QCA for large, noisy data.

Rather than competing, the three methods address different stages of analysis. fsCNA improves the search after calibration, and BRS improves the selection of predictive rules outside the QCA framework. SuF-QCA adds estimation and testing tools, within the QCA framework, to the calibration stage, that is, to the question of where to place boundaries. For this reason we did not include fsCNA in the simulations: because fsCNA presupposes calibrated input, a comparison with SuF-QCA would end up comparing calibration methods. BRS requires discretizing continuous values in advance and evaluates rules by predictive accuracy, but it is close to SuF-QCA in choosing boundaries from data. We therefore compared it in the core design only, giving it features dichotomized at the 20th, 40th, 60th, and 80th percentiles of each condition and translating the selected rules into QCA product terms (Section 4, S5).

## References Cited Only in the Supplementary Material

All other references are listed in the main article.